\documentclass[a4paper,11pt]{article}
\usepackage{jheppub} 
\usepackage{graphicx}
\usepackage{comment}
\usepackage[T1]{fontenc}
\usepackage{lmodern}
\usepackage{xcolor}

\title{Open-charm hadron production and collective-flow signatures in Pb+Pb collisions at $\sqrt{s_{NN}}=$ 2.76 TeV and 5.02 TeV within the HYDJET++ model}

\author[a]{Sunidhi Saxena,}
\author[a]{Rajiv Gupta,}
\author[a]{and Ajay Kumar}

\affiliation[a]{Department of Physics, Institute of Science,
Banaras Hindu University (BHU),\\
Varanasi, 221005, India}

\emailAdd{ajay.phy@bhu.ac.in}

\abstract{
We investigate open-charm hadron production and collective flow signatures in Pb+Pb collisions at center-of-mass energies of 2.76 and 5.02 TeV within the HYDJET++ framework, which includes thermal production through statistical hadronization and hard production from PYTHIA 6. This work extends our previous study at RHIC energies to the LHC regime to investigate the effects of the hotter and denser QGP over a broader kinematic range. We first study the transverse-momentum spectra and their centrality dependence to investigate system-size sensitivity, followed by nuclear modification factors to characterize medium-induced energy loss, particle-yield ratios to probe charm-hadronization effects, and anisotropic flow coefficients to explore the collective dynamics of charm quarks. In addition, the study provides the first detailed predictions for the production and elliptic flow of $\Lambda_c^{+}$ and $\Sigma_c^{++}$, the triangular flow of $D^{*+}$, $D^{+}$, $\Lambda_c^{+}$, and $\Sigma_c^{++}$, and the quadrangular flow of $D^{0}$, $D^{*+}$, $D^{+}$, $\Lambda_c^{+}$, and $\Sigma_c^{++}$. These predictions provide insight into in-medium interactions, initial-state fluctuations, and nonlinear hydrodynamic effects on charm-quark dynamics. We further examine approximate number-of-constituent-quark scaling of the flow observables. A dedicated tuning of the heavy-flavor freeze-out and production parameters is performed, assuming early thermal freeze-out of heavy hadrons relative to light hadrons. Further, the study considers established feature of QGP evolution that chemical freeze-out occurs before thermal freeze-out. Model calculations are compared with measurements from the ALICE and CMS collaborations. The model provides a reasonable description of the measured observables at 2.76 TeV and 5.02 TeV, particularly in the low-$p_{T}$ region ($p_{T}\lesssim 6$ GeV/$c$). The observed fluctuations in the intermediate- and high-$p_{T}$ regions reflect known limitations in the treatment of charm-quark hadronization and medium-induced energy loss. Compared with other theoretical approaches, HYDJET++ reproduces trends of heavy-flavor suppression and anisotropic flow. These results demonstrate that the HYDJET++ framework captures several important features of open-charm hadron production and collective behavior in heavy-ion collisions, while providing testable predictions for future heavy-flavor measurements.

}

\begin{document}
\maketitle
\flushbottom

\section{Introduction}
\label{sec:intro}

A comprehensive understanding of strongly interacting matter in its various forms remains an active area of research. In this context, Quantum Chromodynamics (QCD) calculations on the lattice predict an exotic state of matter that exists at extremely high temperatures and energy densities \cite{Karsch:2006xs, Busza:2018rrf}. Under these conditions, a transition from hadronic degrees of freedom to a deconfined state occurs. This deconfined state of quarks and gluons, defined by a very small shear-viscosity-to-entropy density ratio, is known as Quark-Gluon Plasma (QGP) \cite{Busza:2018rrf}. The QGP medium can be created in the laboratory by the collisions of heavy nuclei at ultra-relativistic energies at facilities such as the Relativistic Heavy Ion Collider (RHIC) \cite{BRAHMS:2004adc} and the Large Hadron Collider (LHC) \cite{Muller:2012zq}. The QGP medium exists only for a short duration of about 10 fm/c at RHIC and LHC \cite{Sharma:2021vvu}; therefore, its properties can be described through the study of the production of light particles, photons, dileptons, heavy hadrons, and so on. 

Out of all these final state particles, the study of heavy hadrons becomes important because heavy quarks (charm and bottom) are predominantly produced in initial hard partonic scatterings involving large momentum transfer \cite{Lin:1994xma}. Their large masses arise from their coupling to the Higgs field \cite{Zhu:2006er}. Consequently, they remain massive even under conditions of chiral symmetry restoration in the QGP medium. In addition, the production timescale of heavy quarks ($\Delta t \approx$ 0.1 fm/c for charm quarks and $\Delta t \approx$ 0.01 fm/c for bottom quarks) \cite{ALICE:2015vxz} is very short compared to the formation time of the QGP medium ($\approx 0.3$ fm/c \cite{ALICE:2015vxz, Liu:2012ax}). After production, they travel through the dense QGP medium and interact with its constituents through elastic and inelastic collisions \cite{Braaten:1991we, Saraswat:2015ena, Baier:1996sk, Gyulassy:1990ye}. These interactions result in collisional and radiative energy loss and allow them to participate in the collective expansion of the medium \cite{Beraudo:2014boa}. Therefore, heavy hadrons serve as effective probes of the entire evolution of the QGP, from its initial formation and subsequent expansion to its final hadronization stage.

The energy loss can be observed through changes in the transverse momentum of open-charm hadrons and can be further quantified using the nuclear modification factor. The nuclear modification factor is described as follows: 
\begin{equation}
 R_{AA}(p_{T})=\frac{1}{\langle T_{AA} \rangle}\frac{dN_{AA}/dp_{T}}{d\sigma_{pp}/dp_{T}},
\end{equation}
where
\begin{equation}
    \langle T_{AA} \rangle = \frac{\langle N_{coll}\rangle}{\sigma_{in}}.
\end{equation}

Here, $\langle T_{AA} \rangle$ is the average nuclear overlap function,
$\langle N_{coll}\rangle$ is the average number of binary nucleon-nucleon collisions, and $\sigma_{in}$ is the inelastic nucleon-nucleon cross section.
The quantity $dN_{AA}/dp_{T}$ denotes the differential yield in nucleus-nucleus ($A+A$) collisions, whereas $d\sigma_{pp}/dp_{T}$ represents the differential production cross section in p+p collisions.

In addition, the collective behavior of heavy quarks can be investigated through measurements of their anisotropic flow \cite{Beraudo:2014boa, Ollitrault:1992bk, Qin:2010pf}. In non-central heavy-ion collisions, the overlap region of the two nuclei acquires an approximately lenticular-shaped geometry in the plane transverse to the beam direction \cite{Voloshin:2008dg}. This spatial asymmetry is referred to as the initial geometric anisotropy of the system. The spatial anisotropy of the overlap region generates anisotropic pressure gradients, which are larger along the reaction plane than in the perpendicular direction. As a result, more particles are emitted along the reaction plane, converting the initial spatial anisotropy into a momentum-space anisotropy. The resulting momentum anisotropy is quantified through Fourier expansion coefficients ($v_{n}$) of the particle distribution in the azimuthal angle \cite{Voloshin:1994mz} and defined as 

\begin{equation}
    v_{n} = \langle cos[n(\phi - \Psi_{n})]\rangle.
\end{equation}

Here, $\phi$ denotes the azimuthal angle of the emitted particle and $\Psi_{n}$ is the symmetry-plane angle associated with the $\textit{n}^{th}$ harmonic. The elliptic flow coefficient ($v_{2}$) has the largest contribution to the anisotropy of the medium \cite{ALICE:2018rtz}. The flow coefficient $v_{2}$ \cite{Voloshin:2008dg} is a sensitive probe of the degree of heavy-quark coupling to the medium, viscosity of the medium, and complexity of its equation of state (EOS). The triangular flow coefficient ($v_{3}$) \cite{Voloshin:2008dg}, which primarily originates from event-by-event fluctuations in the initial geometry, provides additional constraints on the medium viscosity and initial-state fluctuations. The quadrangular flow coefficient ($v_{4}$) \cite{Kolb:2003zi} receives contributions from both the initial geometry and nonlinear coupling effects, and therefore provides complementary information on the collective dynamics of the medium. Higher-order flow harmonics ($n>4$) are increasingly sensitive to fluctuations and possess larger experimental uncertainties. Therefore, the present study focuses on harmonics up to the fourth order.

The ALICE and CMS Collaborations have reported extensive measurements of open-charm hadron production and collective flow in Pb+Pb collisions at LHC energies. The first experimental study of $D$-meson production at mid-rapidity in Pb+Pb collisions at $\sqrt{s_{NN}}$ = 2.76 TeV showed that $R_{AA}$ in the 0--20 \% most central collisions reaches values of approximately 0.2-0.3 \cite{ALICE:2012ab}. A subsequent measurement of $D$ meson production extended the kinematic coverage up to 36 GeV/c \cite{ALICE:2015vxz}. The $R_{AA}$ indicates a suppression by a factor of about 5-6 for $p_{T} \lesssim 10~\mathrm{GeV}/c$, while at higher $p_{T}$ the suppression is reduced to about a factor of 2-3, indicating substantial in-medium energy loss of charm quarks. At the higher collision energy of $\sqrt{s_{NN}} = 5.02$ TeV, measurements of prompt $D$-meson production were reported using the 2015 ALICE dataset \cite{ALICE:2018lyv}. 
The production of $D^{0}$, $D^{+}$, and $D^{*+}$ (including their anti-particles) was reported \cite{ALICE:2021rxa}. Their $p_{T}$-differential yield and corresponding $R_{AA}$ were measured with smaller statistical and systematic uncertainties than in the previous ALICE measurement \cite{ALICE:2018lyv}. In addition, $\Lambda_{c}^{+}$ production was reported by both the ALICE \cite{ALICE:2021bib, ALICE:2018hbc} and CMS collaborations \cite{CMS:2023frs} in Pb+Pb collisions at $\sqrt{s_{NN}}$ = 5.02 TeV. The $\Lambda_{c}^{+}/D^{0}$ ratio was found to be enhanced relative to that in p+p collisions in the $p_{T}$ range of 4 $<p_{T}<$ 8 GeV/c \cite{ALICE:2021bib}, suggesting the importance of hadronization mechanisms in the dense medium. For $p_{T}>$ 10 GeV/c, the $\Lambda_{c}^{+}$ production yield was found to be suppressed while the ratio $\Lambda_{c}^{+}/D^{0}$ approaches the value measured in p+p collisions, indicating a reduced influence of coalescence processes \cite{CMS:2023frs}.

The experimental study of the $v_{2}$ coefficient was performed for $D^{0}$, $D^{*+}$, and $D^{+}$ mesons in the Pb+Pb collisions at both $\sqrt{s_{NN}}$ = 2.76 TeV \cite{ALICE:2013olq, ALICE:2014qvj} and 5.02 TeV \cite{ALICE:2017pbx} using the ALICE datasets. In the $p_{T}$ range of 2 $<p_{T}<$ 6 GeV/c, the $v_{2}$ was found to be positive and comparable in magnitude to that of light hadrons \cite{ALICE:2013olq, ALICE:2017pbx}, indicating significant interactions of charm quarks with the expanding medium. The measured $v_{2}$ decreases from mid-central to central collisions, reflecting the centrality dependence of the initial geometric anisotropy \cite{ALICE:2014qvj}. Measurements by the CMS collaboration have also reported both $v_{2}$ and $v_{3}$ of $D^{0}$ mesons in Pb+Pb collisions at $\sqrt{s_{NN}}$ = 5.02 TeV \cite{CMS:2020bnz}. The $v_{2}$ exhibits clear centrality dependence, while $v_{3}$ shows a comparatively weaker centrality dependence, highlighting the role of event-by-event fluctuations in the medium evolution \cite{CMS:2020bnz}. 

Various theoretical models have been used to describe open charm-hadron production and anisotropic flow in Pb+Pb collisions at $\sqrt{s_{NN}}=$ 2.76 TeV and 5.02 TeV. These include the Djordjevic \cite{Djordjevic:2014tka}, WHDG \cite{Wicks:2005gt, Horowitz:2011gd, Horowitz:2011wm}, Vitev \cite{Sharma:2009hn}, CUJET3.0 \cite{Xu:2014tda, Xu:2015bbz}, TAMU elastic \cite{He:2014cla}, MC@sHQ+EPOS \cite{Nahrgang:2013xaa}, POWLANG \cite{Alberico:2011zy, Beraudo:2014boa}, BAMPS \cite{Uphoff:2011ad, Fochler:2011en, Uphoff:2012gb}, PHSD \cite{Song:2015ykw}, UrQMD \cite{Lang:2012nqy, Lang:2012vv}, LIDO \cite{Ke:2018jem}, Cao-Qin-Bass \cite{Cao:2013ita}, and HYDJET++ \cite{Lokhtin:2008xi} models, which have achieved varying degrees of success in describing the experimental measurements. 
 \begin{table}[htbp]
\centering
\resizebox{\textwidth}{!}{
\begin{tabular}{l|cc|cc}
\hline
\textbf{Collision Energy} &
\multicolumn{2}{c|}{\textbf{2.76 TeV}} &
\multicolumn{2}{c}{\textbf{5.02 TeV}} \\
\cline{1-5}
\textbf{Parameters} &
\textbf{Default} & \textbf{Present Study} &
\textbf{Default} & \textbf{Present Study} \\
\hline

Chemical freeze-out temperature ($T_{ch}$) (MeV) & 165 & 165 & 165 & 165 \\
Thermal freeze-out temperature ($T_{th}$) (MeV) & 105 & \textbf{125} & 105 & \textbf{125} \\
Maximal longitudinal flow rapidity ($Y_{l}^{max}$) & 4.5 & \textbf{4.3} & 4.5 & \textbf{4.3} \\
Maximal transverse flow rapidity ($Y_{T}^{max}$) & 1.265 & \textbf{0.865} & 1.35 & \textbf{1.05} \\
Momentum azimuthal anisotropy parameter ($\delta$) & 0.1 & 0.1 & 0.1 & 0.1 \\
Spatial azimuthal anisotropy parameter ($\epsilon$) & 0.05 & 0.05 & 0.05 & 0.05 \\
Elliptic flow fluctuations ($\epsilon_{2}$) & 0.34 & 0.34 & 0.34 & 0.34 \\
Triangular flow fluctuations ($\epsilon_{3}$) & 0.52 & 0.52 & 0.52 & 0.52 \\
Flag to specify $\delta$ and $\epsilon$ values & 1 & 1 & 1 & 1 \\
Flag to switch on/off hadron decays & 1 & 1 & 1 & 1 \\
Flag to include thermal charm production & 1 & 1 & 1 & 1 \\
Flag to include jet (J)/jet quenching (JQ) and hydro (H) & 2 & 2 & 2 & 2 \\
Flag to switch on/off nuclear shadowing & 1 & 1 & 1 & 1 \\
Minimal $p_{T}$ ($p_{T}^{min}$) (GeV/c) & 8.2 & 8.2 & 10.0 & 10.0 \\
Initial QGP temperature ($T_{0}$) (GeV) & 1 & 1 & 1.1 & 1.1 \\
Proper QGP formation time ($\tau_{0}$) (fm/c) & 0.1 & 0.1 & 0.1 & 0.1 \\
Number of active quark flavours ($N_{f}$) & 0 & \textbf{3} & 0 & \textbf{3} \\
Flag to fix type of partonic energy loss & 0 & 0 & 0 & 0 \\

\hline
\end{tabular}
}
\caption{The default HYDJET++ parameters \cite{Lokhtin:2008xi} and the values used in the present study for Pb+Pb collisions at $\sqrt{s_{NN}}=2.76$ TeV and $\sqrt{s_{NN}}=5.02$ TeV. Boldface entries denote parameters tuned in this work.}
\label{tab:test}
\end{table}

A simultaneous description of open-charm hadron production and collective behavior remains challenging. Since the HYDJET++ model allows the contributions from soft and hard processes to be studied separately, it provides a framework for studying open-charm production in detail \cite{Lokhtin:2008xi}. The HYDJET++ model has previously provided a reasonable description of light hadron production \cite{Devi:2023wih, Devi:2024uis} at both RHIC and LHC energies. In addition, the model has been used to investigate open-charm hadron production and their collective behavior \cite{Saxena:2025sys, Saxena:2026fkz} in Au+Au collisions at RHIC ($\sqrt{s_{NN}}=200$ GeV), where an earlier thermal freeze-out of open-charm hadrons relative to light hadrons and an earlier chemical freeze-out of heavy hadrons than their thermal freeze-out ($T_{\mathrm{th}}<T_{\mathrm{ch}}$) were considered. In contrast, previous HYDJET++ studies of Pb+Pb collisions at $\sqrt{s_{NN}}=2.76$ TeV assumed the same thermal freeze-out conditions for heavy and light hadrons. In addition,  $T_{\mathrm{th}}=T_{\mathrm{ch}}$ were considered \cite{Lokhtin:2016xnl, Lokhtin:2017rvj}. However, the availability of recent high-precision measurements from the ALICE \cite{ALICE:2015vxz, ALICE:2021rxa} and CMS collaborations \cite{CMS:2023frs} at $\sqrt{s_{NN}}=2.76$ and 5.02 TeV motivates a re-evaluation of the heavy-hadron freeze-out treatment at LHC energies \cite{Saxena:2025sys, Saxena:2026fkz}. Extending the study to LHC energies provides an opportunity to investigate open-charm hadron production and the collective behavior of charm quarks under the different medium conditions achieved at higher collision energies. Furthermore, experimental measurements of the $p_T$-differential yields of open-charm baryons ($\Lambda_c^{+}$ and $\Sigma_c^{++}$ at 2.76 TeV and $\Sigma_c^{++}$ at 5.02 TeV) remain limited. Similarly, the elliptic flow of $\Lambda_c^{+}$ and $\Sigma_c^{++}$, the triangular flow of $D^{+}$, $D^{*+}$, $\Lambda_c^{+}$, and $\Sigma_c^{++}$, and the quadrangular flow of $D^{0}$, $D^{+}$, $D^{*+}$, $\Lambda_c^{+}$, and $\Sigma_c^{++}$, along with their centrality dependence, remain experimentally unexplored. These observables provide information about the interaction of charm quarks with the medium, their collective behavior, the mechanisms of hadronization, the role of initial-state fluctuations, and non-linear hydrodynamic effects. Thus, their systematic investigation across different open-charm hadron species can provide insight into these mechanisms and guidance for future experimental measurements.

This study assumes freeze-out conditions similar to those adopted in our previous RHIC study \cite{Saxena:2025sys, Saxena:2026fkz}. It provides a detailed investigation of the $p_T$-differential yields, nuclear modification factors, particle-yield ratios, and anisotropic flow coefficients of $D^{0}$, $D^{+}$, and $D^{*+}$ mesons and $\Lambda_{c}$ baryons, including their antiparticles, in Pb+Pb collisions at $\sqrt{s_{NN}}=$ 2.76 and 5.02 TeV. The tuned model parameters are validated through comparisons with available experimental data. In addition, the performance of the HYDJET++ model is assessed through comparisons with other theoretical models. Predictions are further presented for the $p_T$-differential yields of heavy baryons, $\Lambda_{c}^{+}$ and $\Sigma_{c}^{++}$, as well as for the centrality and transverse-momentum dependence of the elliptic ($v_{2}$), triangular ($v_{3}$), and quadrangular ($v_{4}$) flow coefficients of open-charm hadrons. The study also explores mass-ordering behavior arising from collective expansion, baryon--meson grouping patterns in the average anisotropic flow coefficients as a function of collision centrality, and indications of partonic collectivity through the investigation of number-of-constituent-quark (NCQ) scaling.

This article is organized as follows. Section \ref{sec:model} provides an overview of the HYDJET++ model, including its soft and hard components, as well as the treatment of anisotropic flow. Section \ref{sec:param} discusses the motivation for parameter tuning and presents the tuned model parameters. It also describes the PYTHIA 8 tune used for the p+p baseline simulation. Section \ref{sec:result} presents the validation of the tuned parameters through comparisons with experimental data of open charm-hadron production in Pb+Pb collisions at $\sqrt{s_{NN}}=2.76$ TeV and 5.02 TeV, and assesses the performance of the HYDJET++ model through comparisons with other theoretical approaches. In addition, Section \ref{sec:result} presents predictions for heavy baryon production, mass-ordering behavior, baryon-meson grouping patterns, and NCQ scaling. Finally, Section \ref{sec:summ} summarizes the main findings of the study and outlines future prospects.

\begin{table}[htbp]
\centering
\resizebox{\textwidth}{!}{
\begin{tabular}{l|ccc|ccc}
\hline
\textbf{Collision Energy} &
\multicolumn{3}{c|}{\textbf{2.76 TeV}} &
\multicolumn{3}{c}{\textbf{5.02 TeV}} \\
\hline

\textbf{Centrality} &
\textbf{0--10 \%} &
\textbf{10--30 \%} &
\textbf{30--50 \%} &
\textbf{0--10 \%} &
\textbf{10--30 \%} &
\textbf{30--50 \%} \\
\hline

Charm Fugacity Parameter ($\gamma_{c}$) & 8 & 7 & 6 & 8 & 7 & 6 \\

\hline
\end{tabular}
}
\caption{Charm fugacity parameter for different centrality classes used in the present study for Pb+Pb collisions at $\sqrt{s_{NN}}=2.76$ TeV and $\sqrt{s_{NN}}=5.02$ TeV.}
\label{tab:gammaC}
\end{table}

\section{The HYDJET++ Model Description}
\label{sec:model}

HYDJET++ \cite{Lokhtin:2008xi} is a Monte Carlo event generator designed for relativistic heavy-ion collisions. It describes collective flow, resonance decays, nuclear shadowing, and energy loss within the QGP medium. The detailed description and mathematical formulation of the model are provided in the HYDJET++ manual \cite{Lokhtin:2008xi}. An overview of the model is presented below.

\subsection{Soft Component of the Model}
The soft component of the HYDJET++ model is simulated using the FASTMC event generator \cite{Amelin:2006qe, Amelin:2007ic}. This model uses a parameterization of relativistic hydrodynamics by considering constant freeze-out conditions. Therefore, the state is modeled on the hypersurfaces of thermal and chemical freeze-out. The Lorentz-invariant distribution function is used to describe the four-momentum of hadrons with respect to the rest frame of the dense fluid \cite{Lokhtin:2016xnl}. The mean multiplicity of hadrons in Minkowski space is defined within the thermal volume approximation \cite{Lokhtin:2016xnl, Akkelin:2005ms}. The probability of finding hadrons within the grand-canonical ensemble is defined by a Poisson distribution around the mean multiplicity of hadrons. The HYDJET++ model assumes different chemical and thermal freeze-out temperatures ($T_{ch}$ and $T_{th}$). Further, the spatial distribution and collective expansion of the medium determine the four-velocity field and emission coordinates of the produced hadrons. At relativistic energies, the four-velocity of the fluid can be determined in terms of longitudinal and transverse flow rapidities \cite{Lokhtin:2008xi}. The boost of the four-momentum for a hadron is generated with respect to the center-of-mass frame of the event. The resonances and decays are defined using the SHARE particle data table \cite{Torrieri:2004zz}. Finally, the hadronization at low-$p_{T}$ is described using the statistical hadronization approach \cite{Andronic:2003zv, Andronic:2006ky}. This approach neglects the microscopic coalescence mechanism. 

\begin{table}[htbp]
\centering
\resizebox{\textwidth}{!}{
\begin{tabular}{l|ccc|ccc}
\hline
\textbf{Collision Energy} &
\multicolumn{3}{c|}{\textbf{2.76 TeV}} &
\multicolumn{3}{c}{\textbf{5.02 TeV}} \\
\hline

\textbf{Centrality} &
\textbf{0--10 \%} &
\textbf{10--30 \%} &
\textbf{30--50 \%} &
\textbf{0--10 \%} &
\textbf{10--30 \%} &
\textbf{30--50 \%} \\
\hline

$\langle N_{coll} \rangle$ & 1407 & 683.6 & 216.8 & 1537 & 746.4 & 237.8 \\
$\langle N_{part} \rangle$ & 343.8 & 204.9 & 90.72 & 345.6 & 207.3 & 92.87 \\
$\sigma_{in}$ & 62.04 & 62.04 & 62.04 & 67.89 & 67.89 & 67.89 \\

\hline
\end{tabular}
}
\caption{The average number of binary nucleon-nucleon collisions ($\langle N_{coll}\rangle$), the average number of participants ($\langle N_{part}\rangle$),
and the inelastic nucleon-nucleon cross section ($\sigma_{in}$) obtained from the HYDJET++ simulation framework for Pb+Pb collisions at $\sqrt{s_{NN}}=2.76$ TeV and $\sqrt{s_{NN}}=5.02$ TeV.}
\label{tab:Ncoll_Npart}
\end{table}

\subsection{Hard Component of the Model}
The hard component is inherited from the previous HYDJET model \cite{Lokhtin:2005px} and describes the multiple scatterings of hard partons in the medium. The rescattering of hard partons within the QGP medium causes energy loss through gluon radiation and collisional processes. The simulation of initial multi-parton production, including energy loss, is based on the PYQUEN (PYTHIA + QUENCHING) energy-loss model \cite{Lokhtin:2005px}. The PYQUEN model involves the initial parton production from the event generator of hard nucleon-nucleon (NN) collisions, PYTHIA 6 \cite{Sjostrand:2006za}. Further, the simulation of rescattering-by-rescattering with subsequent radiative and collisional energy losses is incorporated by the modification of jet events from PYTHIA 6. These modifications are embedded using the information of production vertices at a particular impact parameter achieved from the Glauber model \cite{Loizides:2017ack}. The number of multi-jets in the PYQUEN model follows a binomial distribution. In the presence of shadowing, the mean number of jets (including heavy quarks) in a nucleus-nucleus collision at an impact parameter is defined by the product of the mean number of NN sub-collisions and the integral of the differential cross section for individual hard scatterings in NN collisions with minimum transfer of transverse momentum $p_{T}^{min}$ \cite{Lokhtin:2016xnl}. Partons originating from scattering processes with transferred transverse momentum less than $p_{T}^{min}$ are considered to be thermalized, and the corresponding hadronization products are included in the soft component of the HYDJET++ model. The $p_{T}^{min}$ is one of the input parameters in this model, which primarily depends on the type of collision system and the center-of-mass energy of the collision system \cite{Lokhtin:2016xnl}. 

Further, the parton path algorithm is employed to describe the motion of partons undergoing multiple scattering within the dense medium \cite{Lokhtin:2014vda}. This algorithm incorporates interference effects through the path-length dependence of the medium-induced energy loss in an expanding medium. Collisional energy loss arising from elastic scatterings is evaluated in the high-momentum-transfer approximation \cite{Lokhtin:2008xi, Lokhtin:2005px, Braaten:1991jj}. The inelastic scattering causes radiative energy loss, which is based on the BDMS framework \cite{Baier:1999ds, Baier:2001qw}. For the case of heavy quarks, the radiative energy loss is defined with the dead-cone approximation \cite{Lokhtin:2016xnl}. The QGP medium is assumed to be boost invariant along the longitudinal direction. A hypersurface is defined with constant proper time upon which all partons are assumed to be produced. In this model, the viscosity and expansion of the fluid in the transverse direction are excluded by incorporating Bjorken scaling for a particular fireball temperature and energy density \cite{Lokhtin:2008xi}. The formation time of the QGP ($\tau_{0}$), the initial temperature of the QGP ($T_{0}$), and the number of active flavours ($N_{f}$) are additional input parameters of the model. 

In the HYDJET++ model, nuclear shadowing is incorporated through a modification of the initial parton production rates. This correction results in a reduced cross-section of total jet production, which shows the modification of both initial and final momentum spectra of partons \cite{Lokhtin:2008xi}. The whole idea of nuclear shadowing is taken from the Glauber-Gribov theory \cite{Gribov:1968jf}.  The hadronization at high-$p_{T}$ is based on the Lund string model \cite{Andersson:1997xwk}. 

\begin{figure}[htbp]
\centering
\includegraphics[width=\textwidth]{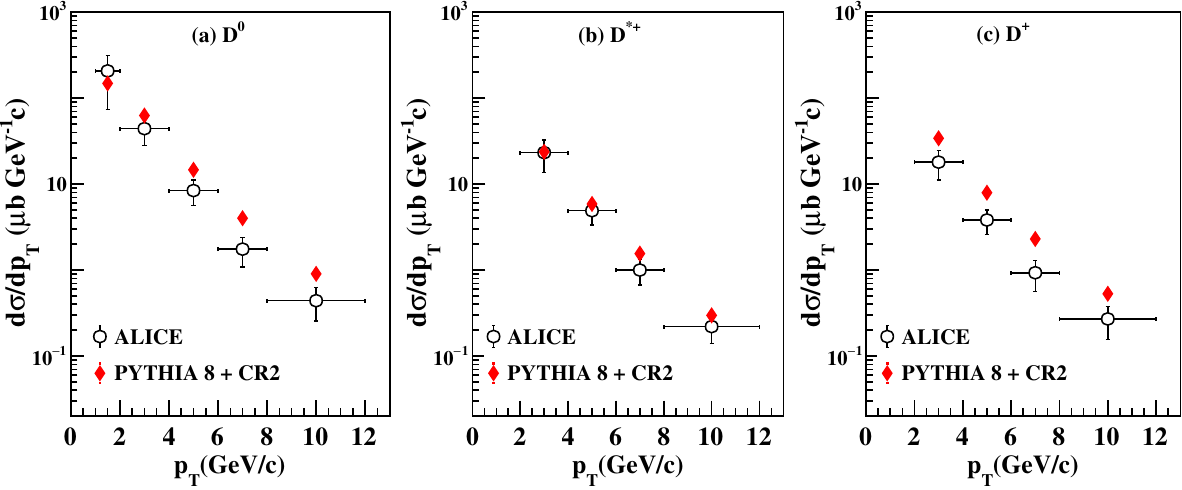}
\caption{The transverse momentum ($p_{T}$) spectra of (a) $D^{0}$, (b) $D^{*+}$, and (c) $D^{+}$ mesons in p+p collision at $\sqrt{s}=2.76$ TeV. Open markers represent ALICE data \cite{ALICE:2012inj}, while filled markers represent the PYTHIA 8 results obtained with CR Mode 2 \cite{Christiansen:2015yqa}.}
\label{fig:pp2p76}
\end{figure}

\begin{figure}[htbp]
\centering
\includegraphics[width=\textwidth]{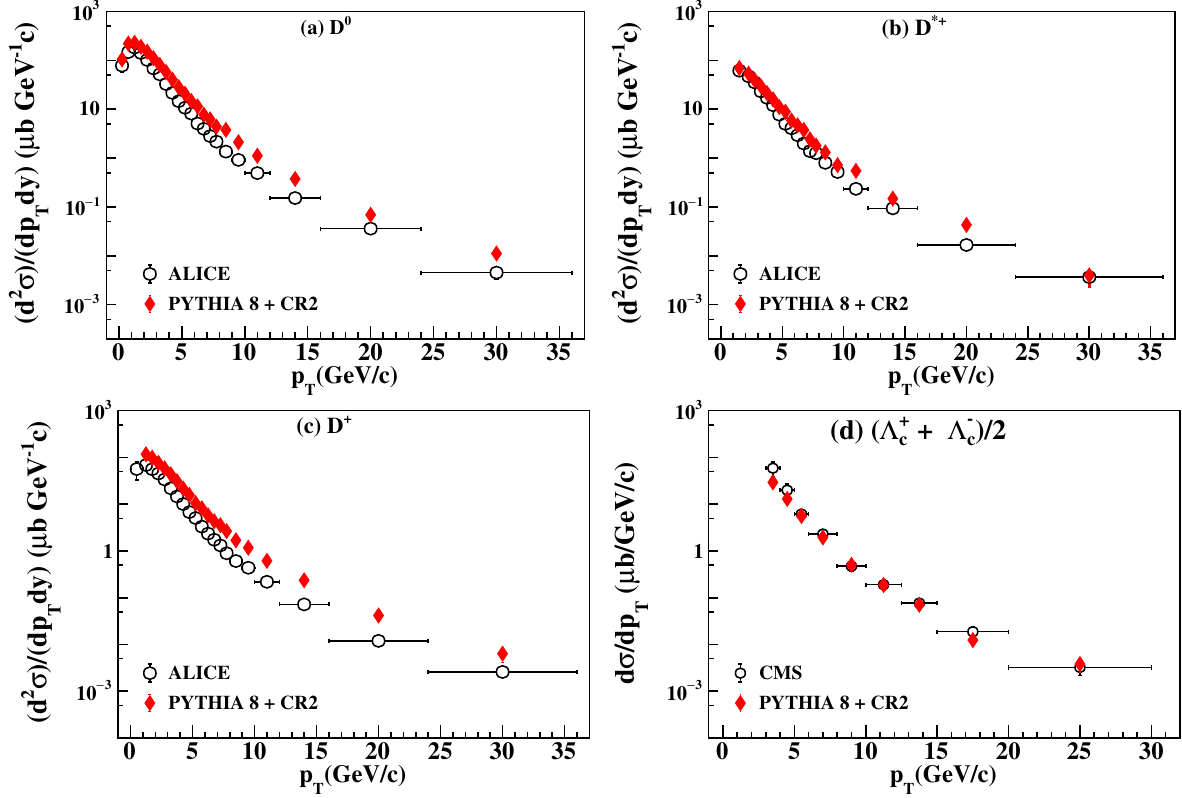}
\caption{The transverse momentum ($p_{T}$) spectra of (a) $D^{0}$, (b) $D^{*+}$, (c) $D^{+}$ mesons, and (d) $\Lambda_{c}$ baryons in p+p collision at $\sqrt{s}=5.02$ TeV. Open markers represent data from the ALICE \cite{ALICE:2019nxm} and CMS experiments \cite{CMS:2023frs}, while filled markers represent the PYTHIA 8 results obtained with CR Mode 2 \cite{Christiansen:2015yqa}.}
\label{fig:pp5p02}
\end{figure}
\subsection{Modeling of Anisotropic Flow}

In the HYDJET++ model, the anisotropic flow arises from the spatial eccentricity of the overlap region of the colliding heavy ions and is modeled using a hydro-inspired parameterization \cite{Wiedemann:1997cr}. The higher-order flow harmonics are simulated using a parameterized freeze-out hypersurface, thereby avoiding computationally intensive hydrodynamic calculations \cite{Lokhtin:2008xi}. The initial anisotropy of the overlap region gives rise to momentum anisotropy of the final emitted hadrons. The elliptic flow ($v_{2}$) corresponds to the second-order Fourier coefficient of the azimuthal hadron distribution and is simulated using the impact-parameter-dependent spatial and momentum anisotropy parameters ($\epsilon(b)$ and $\delta(b)$) \cite{Lokhtin:2008xi, Bravina:2013xla}. These coefficients can either be tuned separately for different centrality classes or defined using the initial anisotropy of nuclear geometry, which depends on nuclear radius. Since the initial ellipticity depends on the impact parameter, the latter approach introduces a centrality dependence into the flow parameterization.

The higher-order Fourier coefficients arise from the non-elliptic shape of the initial overlap zone of colliding nuclei, which can be parameterized through the initial triangular coefficient ($\epsilon_{03}(b)$) \cite{Bravina:2013xla}. It is simulated within the HYDJET++ model as the natural modulation of the freeze-out hypersurface without affecting the parameterization of the elliptic flow coefficient. Further, the maximum transverse flow rapidity of the thermally expanding medium also allows the modulation of triangular and quadrangular flow coefficients ($v_{3}$ and $v_{4}$) \cite{Bravina:2013xla}.

\section{Model Parameters}
\label{sec:param}

\subsection{Parameters of HYDJET++ model}

 We discuss parameters that are tuned to describe open charm-hadron production. The production of specific particles depends on these parameters, namely chemical freeze-out temperature ($T_{ch}$), kinetic freeze-out temperature ($T_{th}$), longitudinal and transverse flow rapidities ($Y_{l}^{max}$ and $Y_{T}^{max}$).  The default parameters of the HYDJET++ model for the production of light hadrons in Pb+Pb collisions at $\sqrt{s_{NN}}= 2.76$ TeV and $\sqrt{s_{NN}}= 5.02$ TeV are listed in Table \ref{tab:test} \cite{Lokhtin:2008xi}. Since heavy hadrons attain thermal freeze-out earlier than light hadrons \cite{Lokhtin:2017rvj}, systematic tuning of parameters is performed for the improved description of their momentum spectra. Heavy hadrons require longer times to achieve chemical equilibrium within the dense medium due to their larger masses and are therefore less likely to reach full chemical equilibrium during the lifetime of the dense medium \cite{Andronic:2006ky}. To account for the deviation of the charm abundance from its chemical-equilibrium value, the statistical hadronization approach \cite{Andronic:2006ky} is employed, which introduces a charm enhancement or fugacity parameter ($\gamma_{c}$). In addition, this approach assumes that open charm hadrons hadronize at the same $T_{ch}$ used for light hadrons in the default HYDJET++ model. Further, $T_{th}$ is considered less than $T_{ch}$, as thermal freeze-out occurs after chemical freeze-out of hadrons \cite{Lokhtin:2005px}. To account for the earlier thermal freeze-out of open charm hadrons, larger values of $T_{th}$ and smaller collective flow rapidities ($Y_{l}^{max}$ and $Y_{T}^{max}$) are adopted compared with those used for light hadrons \cite{Bugaev:2001sj}. The approach of systematic tuning is such that at fixed $T_{ch}$, the $T_{th}$ is increased in steps of 5 MeV, while flow rapidities are simultaneously decreased in steps of 0.1 to provide a better description of transverse momentum spectra. Further, total charm conservation is ensured using $\gamma_{c}$ \cite{Andronic:2003zv, Andronic:2006ky}. Its value depends on the collision centrality, as discussed in Ref. \cite{Saxena:2025sys}. The centrality-dependent values of $\gamma_{c}$ for both LHC energies are summarized in Table \ref{tab:gammaC}. The remaining parameters of the model are largely affected by the collision system and energy; therefore, their default values for inclusive hadron production are used. All tuned parameter values are listed in Table \ref{tab:test} for Pb+Pb collisions at center-of-mass energies of 2.76 TeV and 5.02 TeV.

Furthermore, the average number of participants ($\langle N_{part}\rangle$), the average number of binary nucleon-nucleon collisions ($\langle N_{coll}\rangle$), and the total inelastic cross-section of nucleon-nucleon collisions ($\sigma_{in}$) obtained from the HYDJET++ model are listed in Table \ref{tab:Ncoll_Npart} for all centrality classes at both LHC energies (2.76 TeV and 5.02 TeV). The validation of the tuned parameters is presented in Section \ref{vald}.

\begin{figure}[htbp]
\centering
\includegraphics[width=\textwidth]{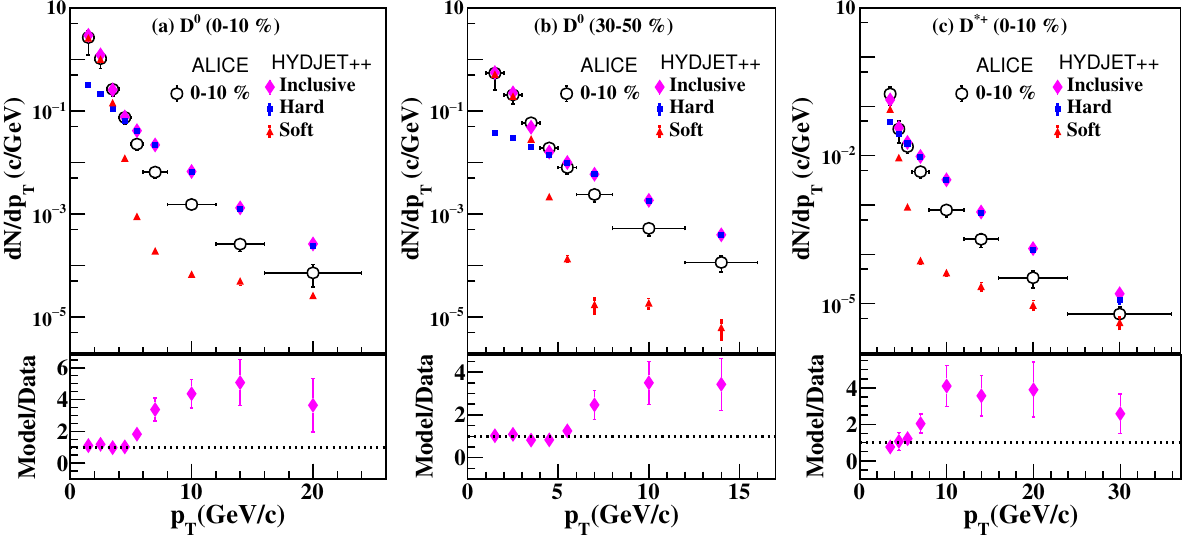}
\vspace{0.3cm}
\includegraphics[width=\textwidth]{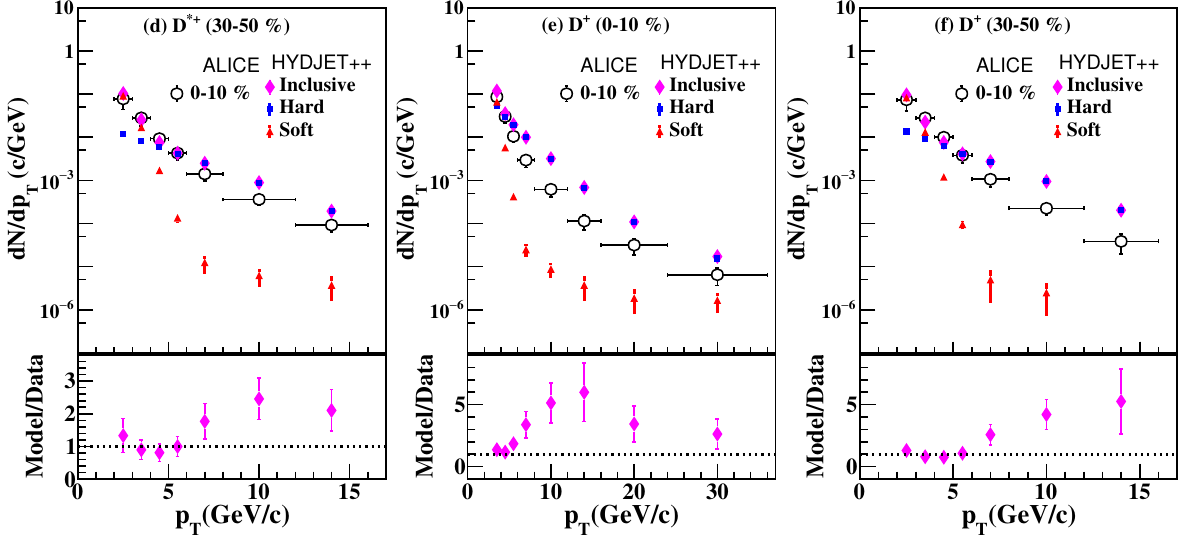}
\caption{$p_{T}$ spectra of (a) $D^{0}$ (0--10 \%), (b) $D^{0}$ (30--50 \%), (c) $D^{*+}$ (0--10 \%), (d) $D^{*+}$ (30--50 \%), (e) $D^{+}$ (0--10 \%), and (f) $D^{+}$ (30--50 \%) at midrapidity ($|y|<0.5$) in Pb+Pb collisions at $\sqrt{s_{NN}}=2.76$ TeV. Open markers represent measurements from the ALICE collaboration \cite{ALICE:2015vxz}. Closed markers denote the jet, hydro, and hydro+jet contributions predicted by the HYDJET++ model.}
\label{fig:pp_spectra_2p76}
\end{figure}

\begin{figure}[htbp]
\centering

\includegraphics[width=\textwidth]{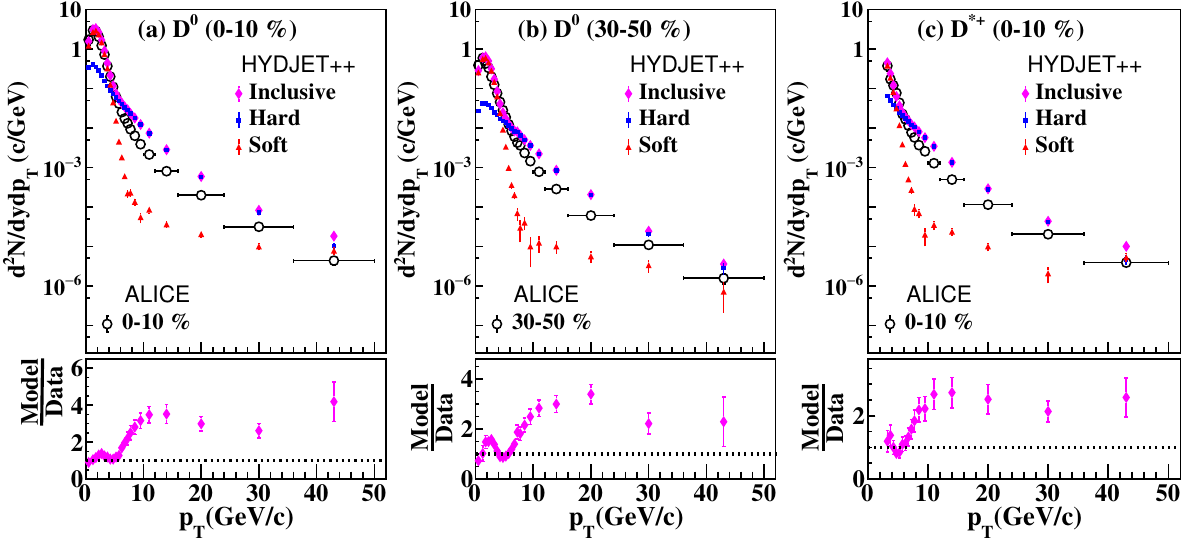}

\vspace{0.1cm}

\includegraphics[width=\textwidth]{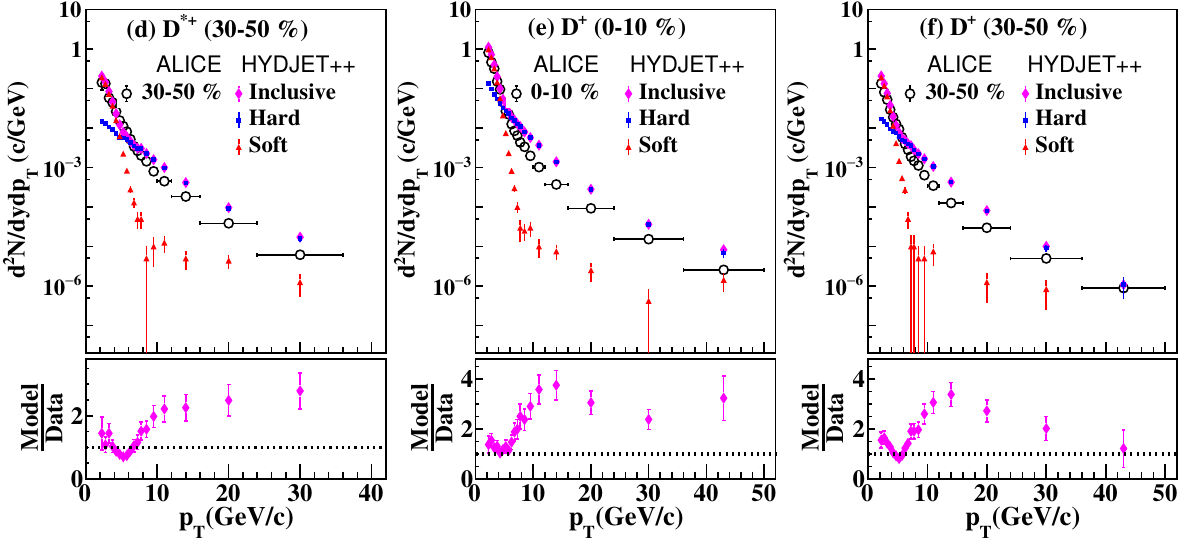}

\vspace{0.1cm}

\includegraphics[width=\textwidth]{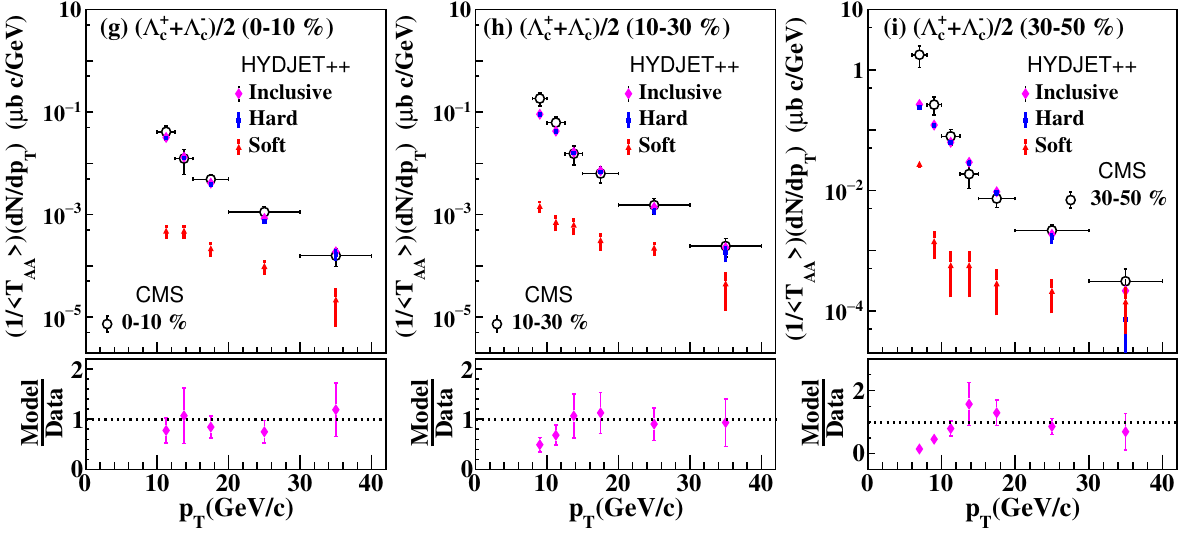}

\caption{$p_{T}$ spectra of (a) $D^{0}$ (0--10 \%), (b) $D^{0}$ (30--50 \%), (c) $D^{*+}$ (0--10 \%), (d) $D^{*+}$ (30--50 \%), (e) $D^{+}$ (0--10 \%), (f) $D^{+}$ (30--50 \%), (g) $(\Lambda_{c}^{+}+\Lambda_{c}^{-})/2$ (0--10 \%), (h) $(\Lambda_{c}^{+}+\Lambda_{c}^{-})/2$ (10--30 \%), and (i) $(\Lambda_{c}^{+}+\Lambda_{c}^{-})/2$ (30--50 \%) at midrapidity ($|y|<0.5$) in Pb+Pb collisions at $\sqrt{s_{NN}}=5.02$ TeV. Open markers represent measurements from the ALICE \cite{ALICE:2021rxa} and CMS collaborations \cite{CMS:2023frs}. Closed markers denote the jet, hydro, and hydro+jet contributions predicted by the HYDJET++ model.}

\label{fig:pp_spectra_5p02}
\end{figure}
\subsection{PYTHIA 8 tune used for pp reference}

PYTHIA 8 \cite{Bierlich:2022pfr} is used to simulate open charm-hadron production in p+p collisions at center-of-mass energies of $\sqrt{s}=2.76$ TeV and $\sqrt{s}=5.02$ TeV. PYTHIA version 8.304 is used in the present study \cite{Bierlich:2022pfr}. To simulate events under conditions similar to the minimum-bias selection used in the experimental measurements, the Monash 2013 tune \cite{Skands:2014pea} of PYTHIA 8 with SoftQCD:nonDiffractive = on is employed. In addition, color reconnection (CR) Mode 2 \cite{Christiansen:2015yqa} is employed, as this configuration has previously been used in experimental studies of open charm-hadron production in p+p collisions \cite{CMS:2023frs}. For each collision energy, 5 million events are generated to ensure better statistical precision over a broad kinematic range. Figures \ref{fig:pp2p76} and \ref{fig:pp5p02} show the $p_{T}$ spectra of open-charm hadrons ($D^{0}$, $D^{*+}$, $D^{+}$, and $\Lambda_{c}$) in p+p collisions at $\sqrt{s}=2.76$ TeV and $\sqrt{s}=5.02$ TeV and compared with the experimental data from the ALICE \cite{ALICE:2012inj, ALICE:2019nxm} and CMS collaborations \cite{CMS:2023frs}. The PYTHIA 8 calculations provide a qualitative description of the measured spectra for all considered hadron species. Therefore, this tune is adopted as the pp reference for the calculation of the nuclear modification factor. 

\begin{figure}[htbp]
\centering

\includegraphics[width=\textwidth]{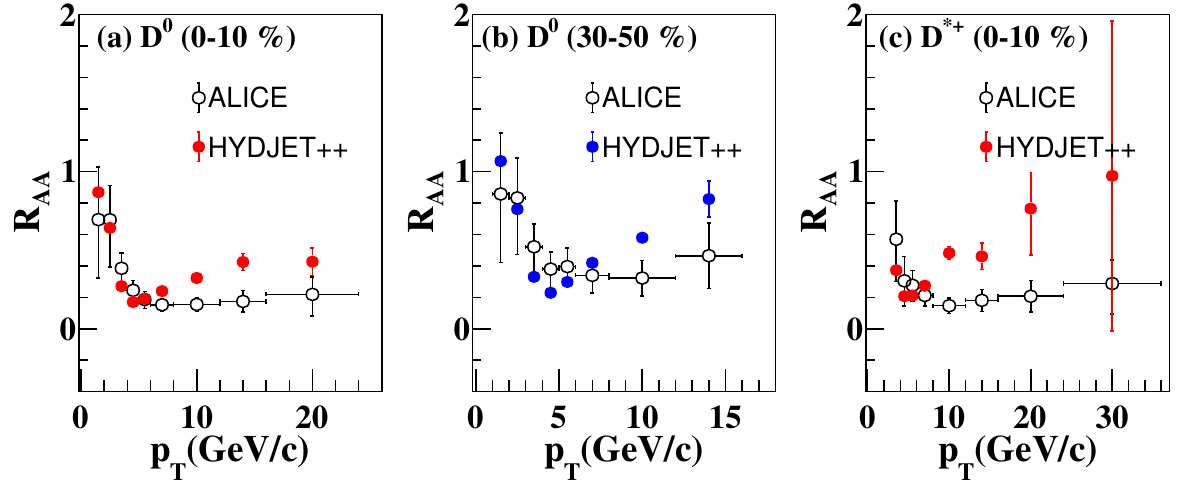}

\vspace{0.3cm}

\includegraphics[width=\textwidth]{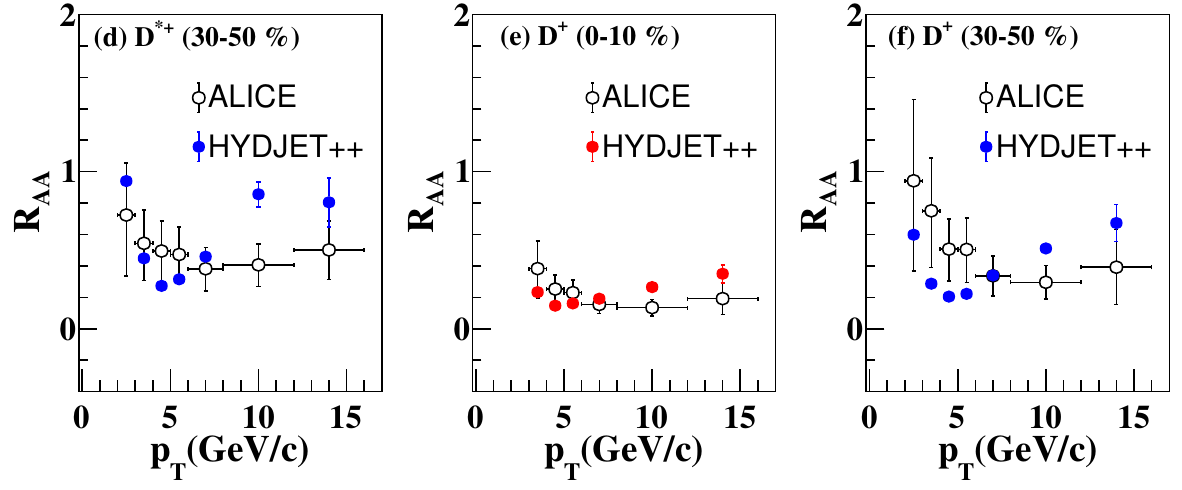}

\caption{Nuclear modification factor as a function of $p_{T}$ for (a) $D^{0}$ (0--10 \%), (b) $D^{0}$ (30--50 \%), (c) $D^{*+}$ (0--10 \%), (d) $D^{*+}$ (30--50 \%), (e) $D^{+}$ (0--10 \%), and (f) $D^{+}$ (30--50 \%) in Pb+Pb collisions at $\sqrt{s_{NN}}=2.76$ TeV. Open markers represent measurements from the ALICE Collaboration \cite{ALICE:2015vxz}, while closed markers denote the HYDJET++ predictions.}
\label{fig:RAA_2p76}
\end{figure}

\section{Results and Discussion}
\label{sec:result}

\subsection{Validation of the tuned HYDJET++ parameters}
\label{vald}

\subsubsection{\texorpdfstring{$p_{T}$}{pT}-differential yields}

Figure \ref{fig:pp_spectra_2p76} (a-f) presents $p_{T}$-differential yields of $D^{0}$, $D^{*+}$, and $D^{+}$ mesons at mid-rapidity ($|y|<$ 0.5) in Pb+Pb collisions at $\sqrt{s_{NN}}$= 2.76 TeV for 0--10 \% and 30--50 \% centrality intervals, along with the model-to-data ratios. The HYDJET++ model inclusive results (Soft + Hard) are consistent with the ALICE experimental data \cite{ALICE:2015vxz} up to $p_{T}<$ 6 GeV/c, suggesting that low-$p_{T}$ $D$-meson production receives a substantial contribution from the thermalized medium. Beyond $p_{T}$= 6 GeV/c, the model overpredicts the experimental data \cite{ALICE:2015vxz} for both centrality classes, indicating that further improvements in the treatment of charm-quark energy loss may be required. The model also reproduces the experimentally observed centrality dependence of the spectra, reflecting the larger medium size and higher energy density achieved in more central collisions. The HYDJET++ results also show the individual contribution from the soft (hydro + decays) and hard (jet) components of the model. The soft component dominates up to $p_{T}\approx$ 4 GeV/c, indicating that thermal production or decays are the primary source of open-charm hadrons in this momentum region. The hard component dominates above $p_{T}$= 4 GeV/c, indicating that higher-$p_{T}$ hadrons are produced mainly by hard-scattered partons.

Figure \ref{fig:pp_spectra_5p02} (a-f) presents $p_{T}$-differential yields of $D^{0}$, $D^{*+}$, and $D^{+}$ mesons at mid-rapidity ($|y|<$ 0.5) in Pb+Pb collisions at $\sqrt{s_{NN}}$= 5.02 TeV for 0--10 \% and 30--50 \% centrality intervals, together with the corresponding model-to-data ratios. The model provides a reasonable description of the ALICE data \cite{ALICE:2021rxa} at low transverse momentum ($p_{T}<$ 6 GeV/c) with some fluctuations, suggesting that the radial-flow effects incorporated in the model provide an adequate description of the measured spectra. The observed fluctuations may indicate the importance of hadronization mechanisms beyond fragmentation and statistical hadronization, such as coalescence. At high $p_{T}$ ($p_{T}>$ 6 GeV/c), the model overpredicts the ALICE data \cite{ALICE:2021rxa}, highlighting the possible limitations in the current description of charm-quark energy loss. Figure \ref{fig:pp_spectra_5p02} (g-i) presents $p_{T}$-differential yields of $\Lambda_{c}$ baryons for 0--10 \%, 10--30 \%, and 30--50 \% centrality classes. The model shows a reasonable match with the CMS data \cite{CMS:2023frs} at $p_{T}>$ 10 GeV/c for all centrality intervals, indicating that the energy loss of charm quarks relevant for $\Lambda_{c}$ production is reasonably described within the model. In contrast, the model underpredicts the data \cite{CMS:2023frs} below $p_{T}=$ 10 GeV/c, suggesting that additional baryon-enhancement mechanisms, such as charm-quark coalescence, may contribute to $\Lambda_{c}$ production in the low- and intermediate-$p_{T}$ region. The relative contributions of the soft and hard components exhibit behavior similar to that observed at $\sqrt{s_{NN}}=2.76$ TeV. The model also reproduces the experimentally observed centrality dependence of the spectra.

\begin{figure}[htbp]
\centering

\includegraphics[width=\textwidth]{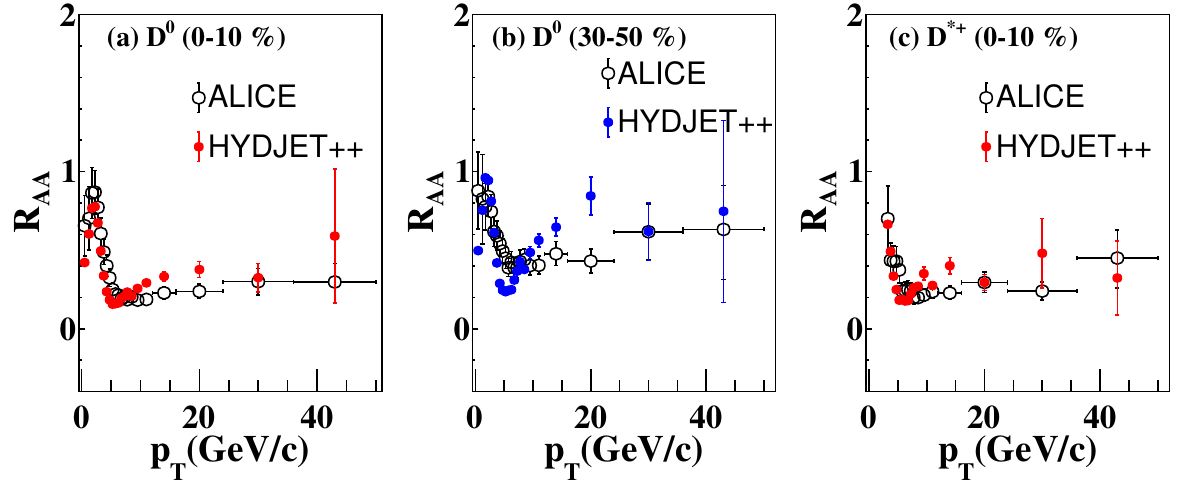}

\vspace{0.2cm}

\includegraphics[width=\textwidth]{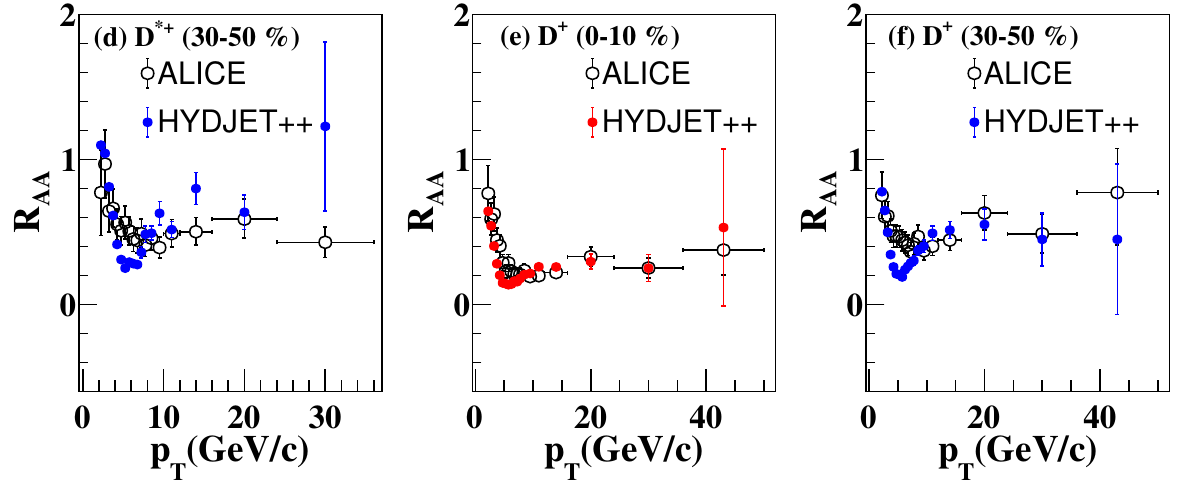}

\vspace{0.2cm}

\includegraphics[width=\textwidth]{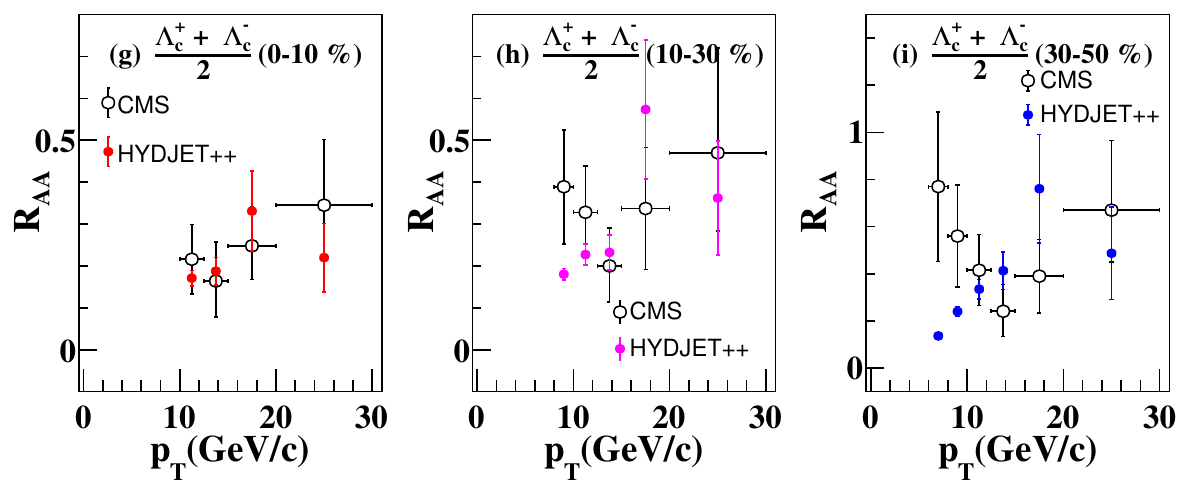}

\caption{Nuclear modification factors ($R_{AA}$) as a function of $p_{T}$ for (a) $D^{0}$ (0--10 \%), (b) $D^{0}$ (30--50 \%), (c) $D^{*+}$ (0--10 \%), (d) $D^{*+}$ (30--50 \%), (e) $D^{+}$ (0--10 \%), (f) $D^{+}$ (30--50 \%), (g) $(\Lambda_{c}^{+}+\Lambda_{c}^{-})/2$ (0--10 \%), (h) $(\Lambda_{c}^{+}+\Lambda_{c}^{-})/2$ (10--30 \%), and (i) $(\Lambda_{c}^{+}+\Lambda_{c}^{-})/2$ (30-50 \%) in Pb+Pb collisions at $\sqrt{s_{NN}}=5.02$ TeV. Open markers represent measurements from the ALICE \cite{ALICE:2021rxa} and CMS collaborations \cite{CMS:2023frs}.}
\label{fig:RAA_5p02}
\end{figure}

\subsubsection{Nuclear modification factor}

Figure \ref{fig:RAA_2p76} (a-d) shows the nuclear modification factor of $D^{0}$ and $D^{*+}$ at mid-rapidity ($|y|<$ 0.5) in Pb+Pb collisions at $\sqrt{s_{NN}}$= 2.76 TeV for 0--10 \% and 30--50 \% centrality classes. The model shows a reasonable match with the ALICE experimental data \cite{ALICE:2015vxz} up to $p_{T}\approx$ 6 GeV/c, indicating that the collisional energy loss implemented in the model provides a reasonable description of the data. Figure \ref{fig:RAA_2p76} (e and f) shows slight deviation from experimental data \cite{ALICE:2015vxz}, which may partially originate from the corresponding deviations observed in the p+p reference spectra discussed in Section \ref{sec:param}. At high $p_{T}$, the model results overpredict the experimental data \cite{ALICE:2015vxz} for all $D$-mesons, suggesting that further refinement of the radiative energy-loss treatment may be required. In the central collisions, the model exhibits strong suppression in the high-$p _ {T} $ ($p_{T}>$ 6 GeV/c) region, consistent with the experimental observations. This suppression indicates substantial medium-induced energy loss of charm quarks, with radiative processes expected to play a dominant role \cite{Li:2020umn, Hong:2025dfj}. This suppression decreases from central to mid-central collisions, indicating a larger size, higher density, and longer lifetime of the QGP fireball in central collisions. A peak appears at low $p_{T}$ for all $D$-mesons, consistent with the collective expansion of the medium and the interaction of charm quarks with the medium constituents \cite{Hong:2025dfj}.

\begin{figure}[htbp]
\centering

\includegraphics[width=\textwidth]{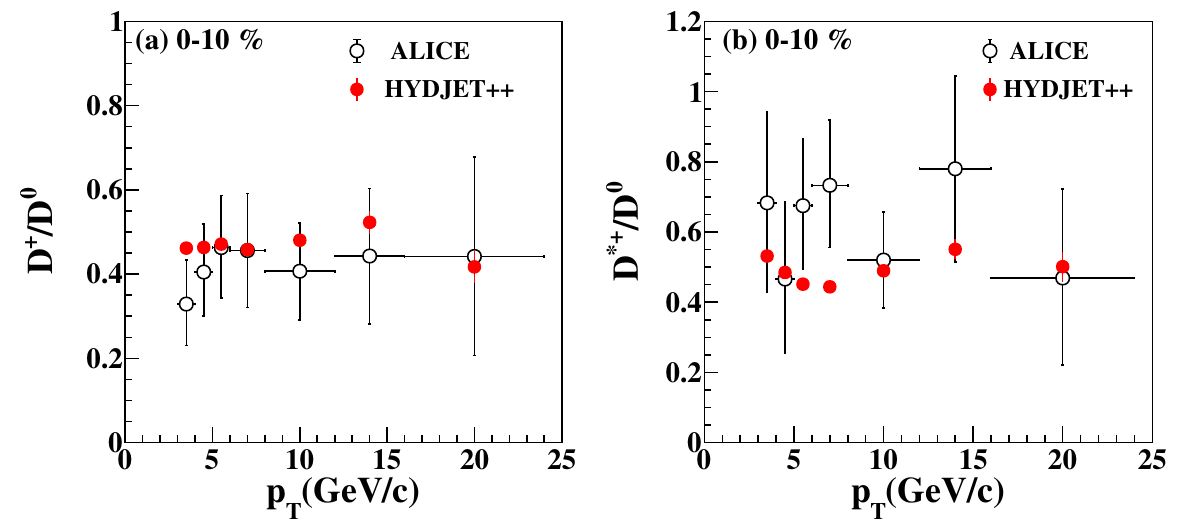}

\caption{Particle-yield ratios as a function of $p_{T}$ for (a) $D^{+}/D^{0}$ and (b) $D^{*+}/D^{0}$ in central Pb+Pb collisions at $\sqrt{s_{NN}}=2.76$ TeV. Open markers represent measurements from the ALICE Collaboration \cite{ALICE:2015vxz}.}
\label{fig:part_ratio_2p76}
\end{figure}

Figure \ref{fig:RAA_5p02} (a-f) shows the nuclear modification factor of $D^{0}$, $D^{*+}$, and $D^{+}$ at mid-rapidity ($|y|<$ 0.5) in Pb+Pb collisions at $\sqrt{s_{NN}}$= 5.02 TeV for 0--10 \% and 30--50 \% centrality classes.The model provides a reasonable description of the experimental data \cite{ALICE:2021rxa} below 10 GeV/c, with some discrepancies. This discrepancy may arise from the absence of a microscopic coalescence mechanism in the model and from deviations in the p+p reference spectra. The model overpredicts the data above 10 GeV/c in some cases. Despite the observed discrepancies, the model reproduces the overall trend of the ALICE measurements \cite{ALICE:2021rxa}, indicating that several important features of medium-induced energy-loss effects are captured. The suppression of $R_{AA}$ at high $p_{T}$ shows the system size dependence from central to mid-central collisions, consistent with the experimental observations. A peak appears at $p_{T} < $ 5 GeV/c, indicating the collective nature of charm quarks. Figure \ref{fig:RAA_5p02} (g-i) shows the nuclear modification factor of $\Lambda_{c}$ baryons for 0--10 \%, 10--30 \%, 30--50 \% centrality classes. At high $p_{T}$ ($p_{T}>$ 10 GeV/c), the model reasonably describes the measured $R_{AA}$ of $\Lambda_{c}$ baryons \cite{CMS:2023frs}, suggesting that the dominant features of charm-quark energy loss relevant for $\Lambda_{c}$ production are incorporated. 

\begin{figure}[htbp]
\centering

\includegraphics[width=\textwidth]{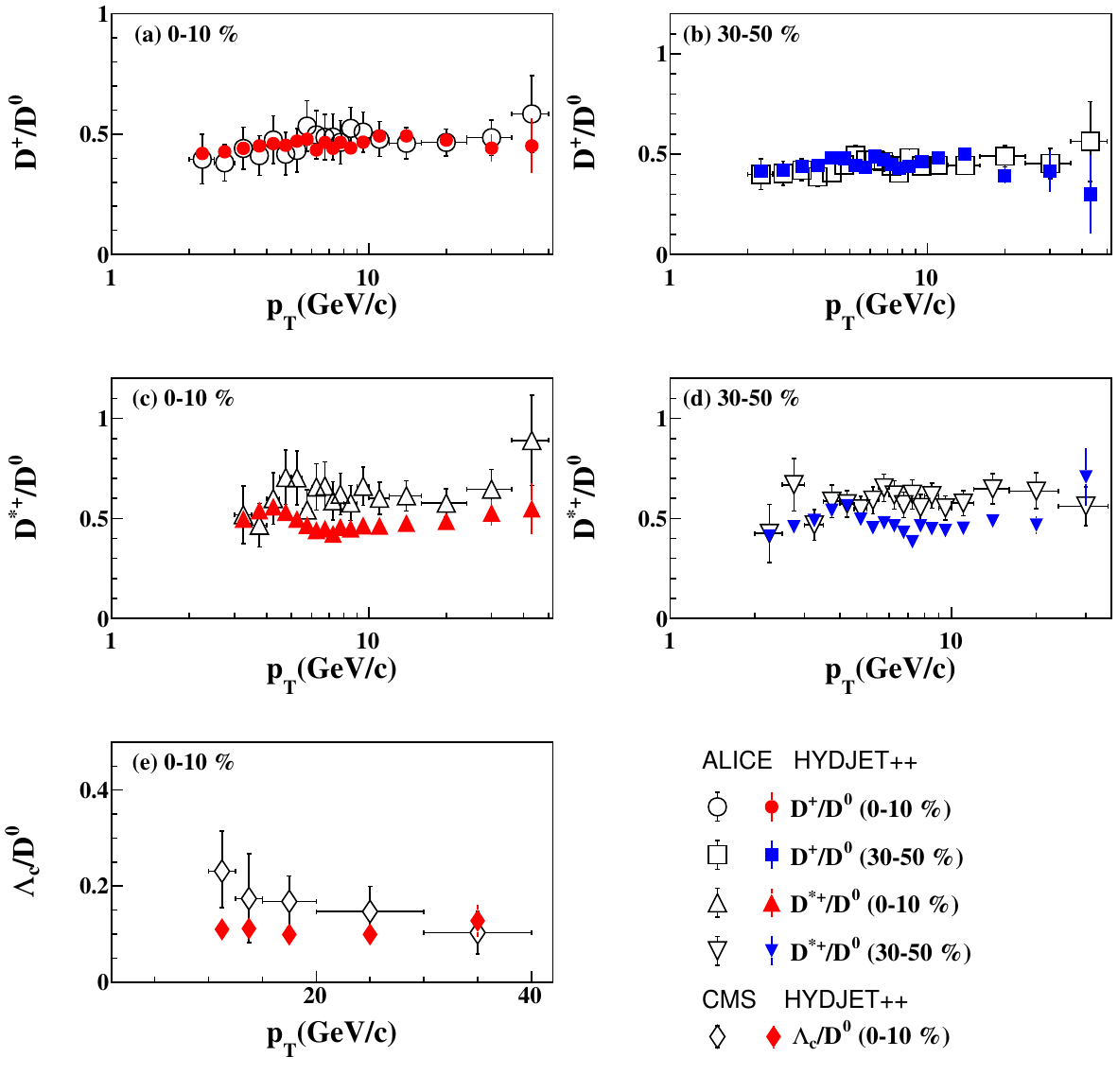}

\caption{Particle-yield ratios as a function of $p_{T}$ for (a) $D^{+}/D^{0}$ (0--10 \%), (b) $D^{+}/D^{0}$ (30--50 \%), (c) $D^{*+}/D^{0}$ (0--10 \%), (d) $D^{*+}/D^{0}$ (30--50 \%), and (e) $\Lambda_{c}/D^{0}$ (0--10 \%) in Pb+Pb collisions at $\sqrt{s_{NN}}=5.02$ TeV. Open markers represent measurements from the ALICE \cite{ALICE:2021rxa} and CMS collaborations \cite{CMS:2023frs}.}
\label{fig:part_ratio_5p02}
\end{figure}

The magnitude of the $R_{AA}$ suppression at $\sqrt{s_{NN}}=2.76$ TeV and 5.02 TeV is found to be comparable within the experimental uncertainties. Although a higher initial energy density is expected at 5.02 TeV, which tends to enhance partonic energy loss and suppress $R_{AA}$, the corresponding increase in open charm-hadron production yields partially compensates for this effect \cite{ALICE:2021rxa}. As a result, the measured and simulated $R_{AA}$ values remain similar at the two collision energies.

\subsubsection{Particle ratios}

Figure \ref{fig:part_ratio_2p76} shows the $D^{+}/D^{0}$ and $D^{*+}/D^{0}$ ratios in Pb+Pb collisions at $\sqrt{s_{NN}}=2.76$ TeV for central collisions. The model results are broadly consistent with the ALICE experimental data \cite{ALICE:2015vxz}, indicating that the relative production of the different $D$-meson species is reasonably described within the model. The weak $p_{T}$ dependence of the ratios is also consistent with the experimental observations \cite{ALICE:2015vxz}.
\begin{figure}[htbp]
\centering

\includegraphics[width=\textwidth]{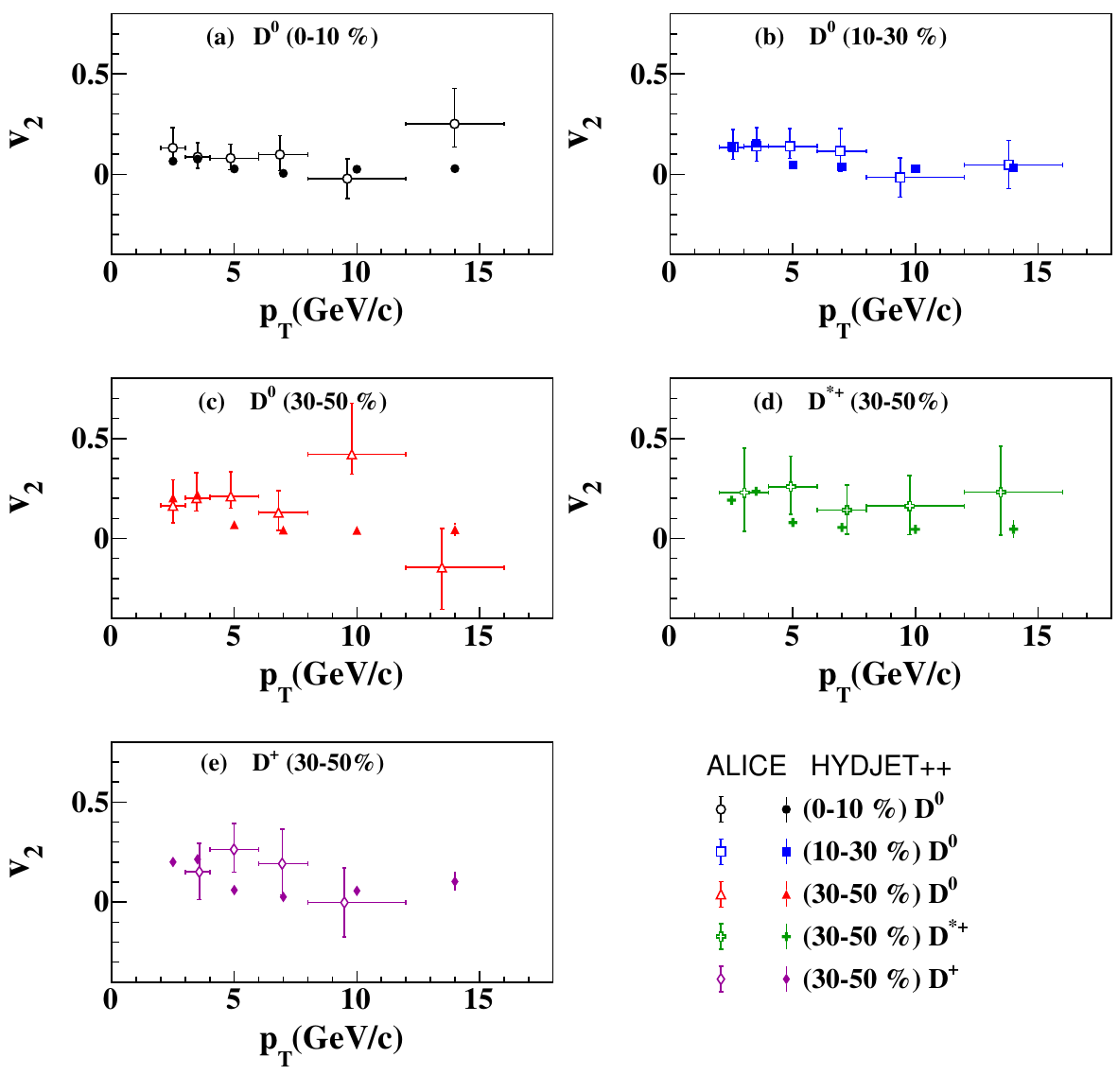}

\caption{Elliptic flow coefficients ($v_{2}$) as a function of $p_{T}$ for (a) $D^{0}$ (0--10 \%), (b) $D^{0}$ (10--30 \%), (c) $D^{0}$ (30--50 \%), (d) $D^{*+}$ (30--50 \%), and (e) $D^{+}$ (30--50 \%) in Pb+Pb collisions at $\sqrt{s_{NN}}=2.76$ TeV. Open markers represent measurements from the ALICE Collaboration \cite{ALICE:2014qvj, ALICE:2013olq}.}
\label{fig:v2_2p76}
\end{figure}

Figure \ref{fig:part_ratio_5p02} shows the $D^{+}/D^{0}$, $D^{*+}/D^{0}$, and $\Lambda_{c}/D^{0}$ ratios in Pb+Pb collisions at $\sqrt{s_{NN}}=5.02$ TeV for the 0--10 \% and 30--50 \% centrality classes. The simulated $D^{+}/D^{0}$ ratio is broadly consistent with the ALICE \cite{ALICE:2021rxa} measurements, indicating that the model reasonably reproduces the relative abundances of these charm mesons. Furthermore, the model provides a reasonable description of the $D^{*+}/D^{0}$ ratios, although some deviations are observed in certain $p_{T}$ intervals. These deviations may be attributed to limitations in the current description of relative production and hadronization mechanisms for open-charm hadrons. The $\Lambda_{c}/D^{0}$ ratio is underestimated by the model for $p_{T}<$ 12 GeV/c, which may indicate the importance of charm-quark coalescence in the production of $\Lambda_{c}$ baryons.

\begin{figure}[htbp]
\centering

\includegraphics[width=\textwidth]{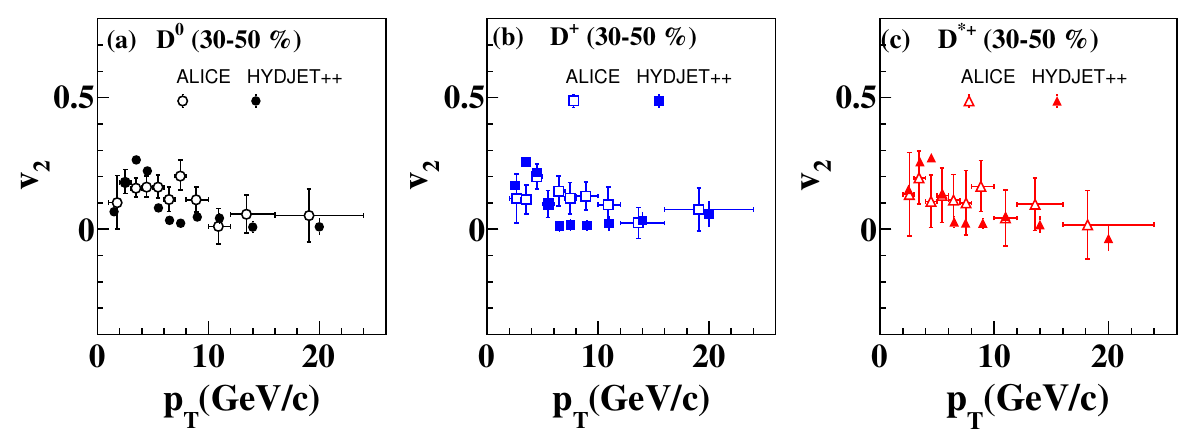}
\caption{Elliptic flow coefficients ($v_{2}$) as a function of $p_{T}$ for (a) $D^{0}$ (30--50 \%), (b) $D^{+}$ (30--50 \%), and (c) $D^{*+}$ (30--50 \%) in Pb+Pb collisions at $\sqrt{s_{NN}}=5.02$ TeV. Open markers represent measurements from the ALICE Collaboration \cite{ALICE:2017pbx}.}
\label{fig:v2_5p02_ALICE}
\end{figure}

\begin{figure}[htbp]
\includegraphics[width=\textwidth]{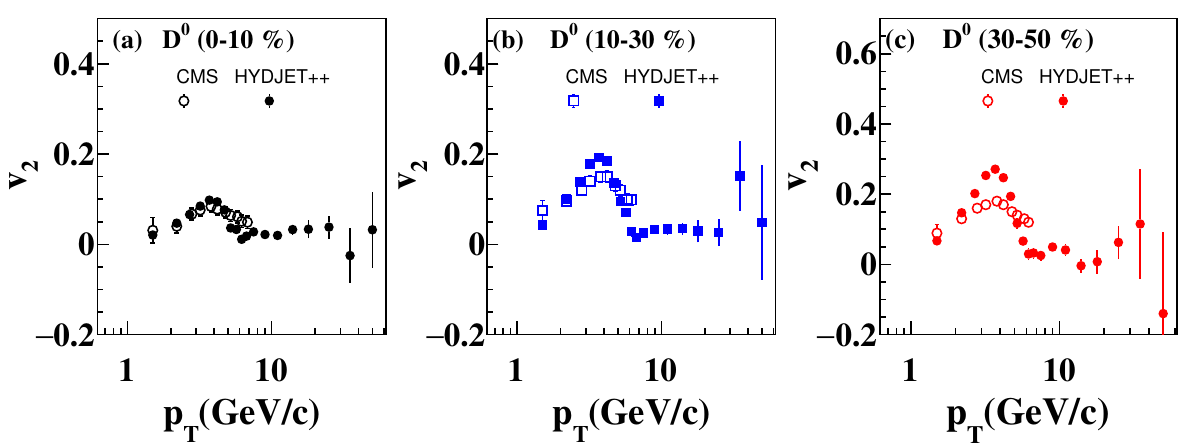}
\caption{Elliptic flow coefficients ($v_{2}$) as a function of $p_{T}$ for (a) $D^{0}$ (0--10 \%), (b) $D^{0}$ (10--30 \%), and (c) $D^{0}$ (30--50 \%) in Pb+Pb collisions at $\sqrt{s_{NN}}=5.02$ TeV. Open markers represent measurements from the CMS Collaboration \cite{CMS:2020bnz}.}
\label{fig:v2_5p02_CMS}
\end{figure}

\subsubsection{Elliptic and triangular flow coefficients}

Figure \ref{fig:v2_2p76} (a-c) show the elliptic flow coefficient ($v_{2}$) of $D^{0}$ mesons for the 0--10 \%, 10--30  \%, and 30--50 \% centrality classes, respectively, while figure \ref{fig:v2_2p76} (d, e) show the $v_{2}$ of $D^{*+}$ and $D^{+}$ mesons for the 30--50 \% centrality class in Pb+Pb collisions at $\sqrt{s_{NN}}=2.76$ TeV. The $v_{2}$ coefficient increases with increasing $p_{T}$ up to approximately 2 $<p_{T}<$ 4 GeV/c, indicating the formation of azimuthal anisotropy by interaction of charm quarks with the medium, where collisional interactions play a dominant role \cite{Li:2020umn, Hong:2025dfj}. At higher transverse momentum (4 $<p_{T}<$ 7 GeV/c), the $v_{2}$ coefficient decreases, where radiative energy-loss effects are expected to become increasingly important \cite{Li:2020umn, Hong:2025dfj}. A peak appears for all cases at 3 $<p_{T}<$ 4 GeV/c, which can be attributed to the collective expansion of the medium \cite{Hong:2025dfj}. The experimental data \cite{ALICE:2014qvj, ALICE:2013olq} exhibit a similar $p_{T}$ dependence. The model results are in reasonable agreement with the experimental data \cite{ALICE:2014qvj, ALICE:2013olq} for all centrality classes.

\begin{figure}[htbp]
\includegraphics[width=\textwidth]{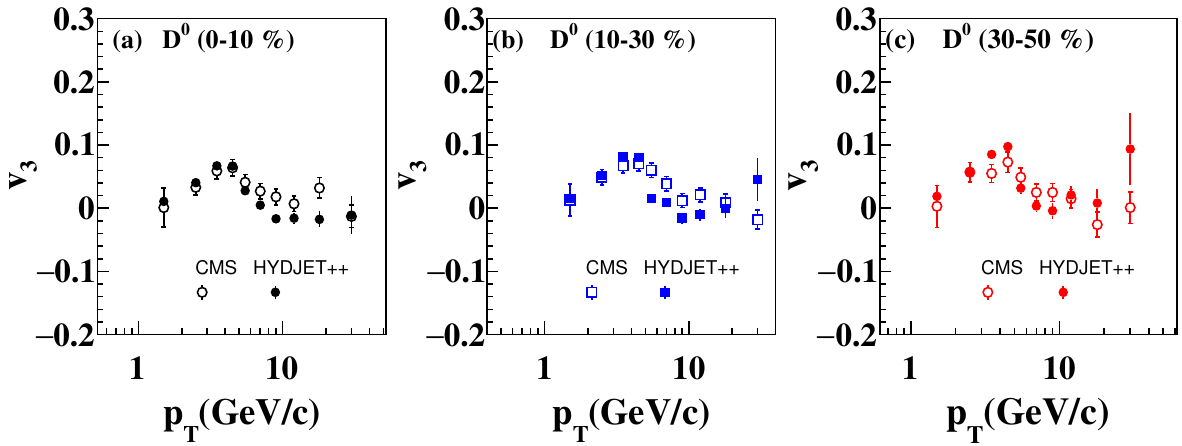}

\caption{Triangular flow coefficients ($v_{3}$) as a function of $p_{T}$ for (a) $D^{0}$ (0--10 \%), (b) $D^{0}$ (10--30 \%), and (c) $D^{0}$ (30--50 \%) in Pb+Pb collisions at $\sqrt{s_{NN}}=5.02$ TeV. Open markers represent measurements from the CMS Collaboration \cite{CMS:2020bnz}.}
\label{fig:v3_5p02_CMS}
\end{figure}

Figure \ref{fig:v2_5p02_ALICE} shows the $v_{2}$ coefficient of $D^{0}$, $D^{+}$, and $D^{*+}$ in Pb+Pb collisions at $\sqrt{s_{NN}}$= 5.02 TeV for 30--50 \% centrality. The $v_{2}$ coefficient increases with $p_T$ up to approximately 4 GeV/$c$ for $D^{0}$ and $D^{+}$ mesons, and up to 5 GeV/$c$ for $D^{*+}$ mesons. Further, the $v_{2}$ coefficient decreases with $p_{T}$ between 4 $<p_{T}<$8 GeV/c for $D^{0}$ meson, 4 $<p_{T}<$ 6 GeV/c for $D^{+}$ meson, and 5 $<p_{T}<$8 GeV/c for $D^{*+}$ meson. This $p_{T}$ dependence of $v_{2}$ is consistent with the interplay between collisional and radiative energy-loss mechanisms \cite{Li:2020umn, Hong:2025dfj}. The peak observed in all cases is attributed to collective flow effects \cite{Hong:2025dfj}. The model results are broadly consistent with the ALICE experimental data \cite{ALICE:2017pbx} and reproduce the observed trend. The observed deviations may be partially related to the absence of an explicit coalescence mechanism and to limitations in the current treatment of charm-quark energy loss.

Figures \ref{fig:v2_5p02_CMS} and \ref{fig:v3_5p02_CMS} present the $v_{2}$ and $v_{3}$ coefficients of $D^{0}$ meson in Pb+Pb collisions at $\sqrt{s_{NN}}$= 5.02 TeV for 0--10 \%, 10--30 \%, and 30--50 \% centrality classes. The $v_{2}$ and $v_{3}$ coefficients exhibit a $p_{T}$ dependence similar to that observed at $\sqrt{s_{NN}}=2.76$ TeV, indicating the effect of collective flow and medium-induced energy loss. The magnitude of $v_{2}$ increases from central to peripheral collisions, reflecting the larger initial spatial eccentricity of the overlap region in more peripheral collisions. A similar centrality dependence is also observed in the CMS measurements \cite{CMS:2020bnz}. The model result of $v_{2}$ is consistent with the CMS experimental data \cite{CMS:2020bnz} for 0--10 \% centrality. The model results show deviations from the data \cite{CMS:2020bnz} for the 10--30 \% and 30--50 \% centrality classes, which may be partially related to the use of a common set of thermal freeze-out parameters across different centralities. The model results for the $v_{3}$ coefficient are broadly consistent with the experimental data for all centrality intervals, consistent with the relatively weak centrality dependence observed experimentally. Overall, the model results for both $v_{2}$ and $v_{3}$ follow the general trend of the CMS measurements \cite{CMS:2020bnz}.

\begin{figure}[htbp]
\centering

\includegraphics[width=\textwidth]{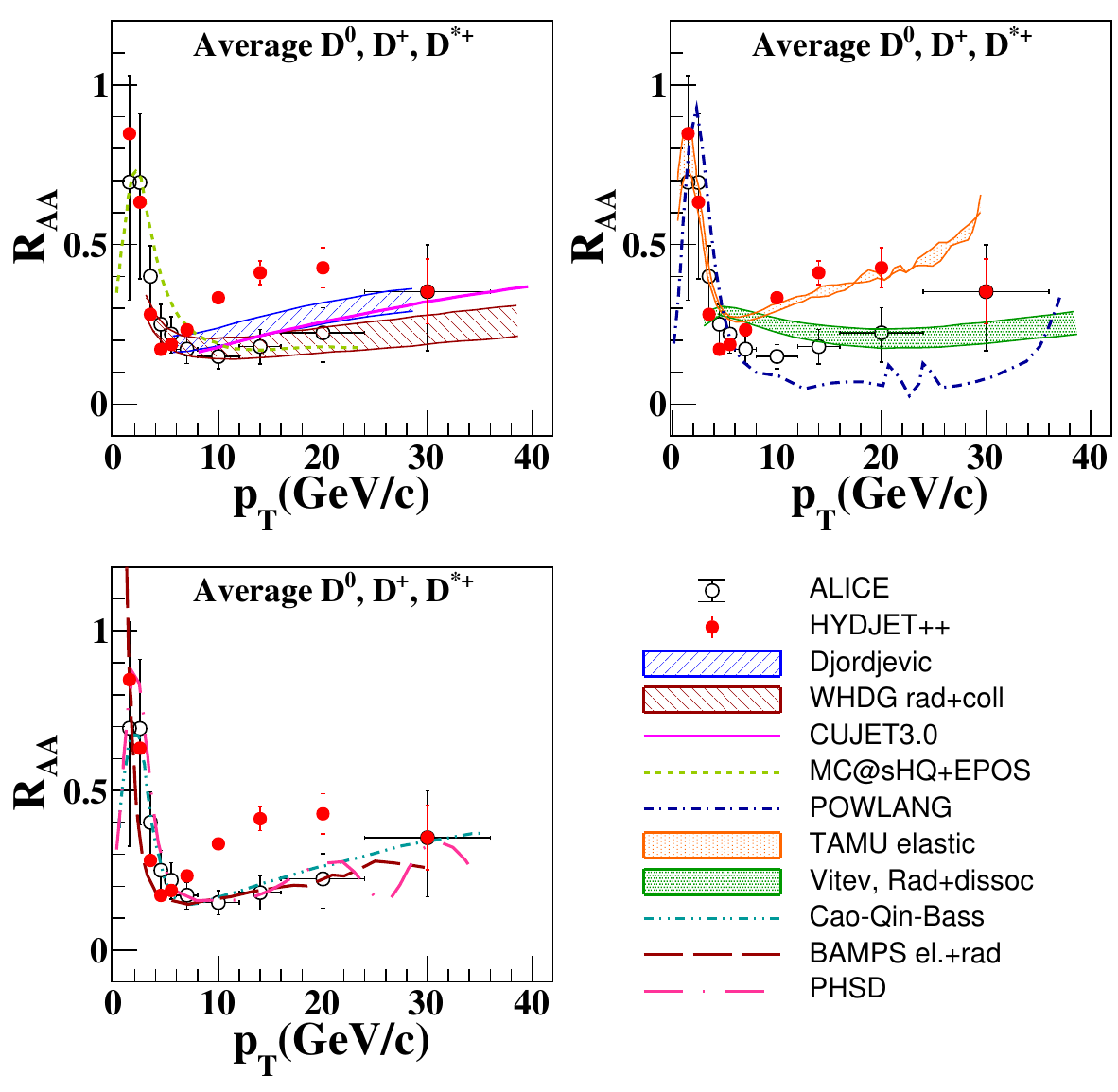}

\caption{Average nuclear modification factor ($R_{AA}$) of $D^{0}$, $D^{+}$, and $D^{*+}$ mesons in the 0--10 \% centrality class of Pb+Pb collisions at $\sqrt{s_{NN}}=2.76$ TeV. Open markers represent measurements from the ALICE Collaboration \cite{ALICE:2015vxz}, while the lines, filled bands, and closed markers denote theoretical model calculations, including the HYDJET++ predictions.}
\label{fig:comp_RAA_2p76}
\end{figure}

\begin{figure}[htbp]
\centering

\includegraphics[width=\textwidth]{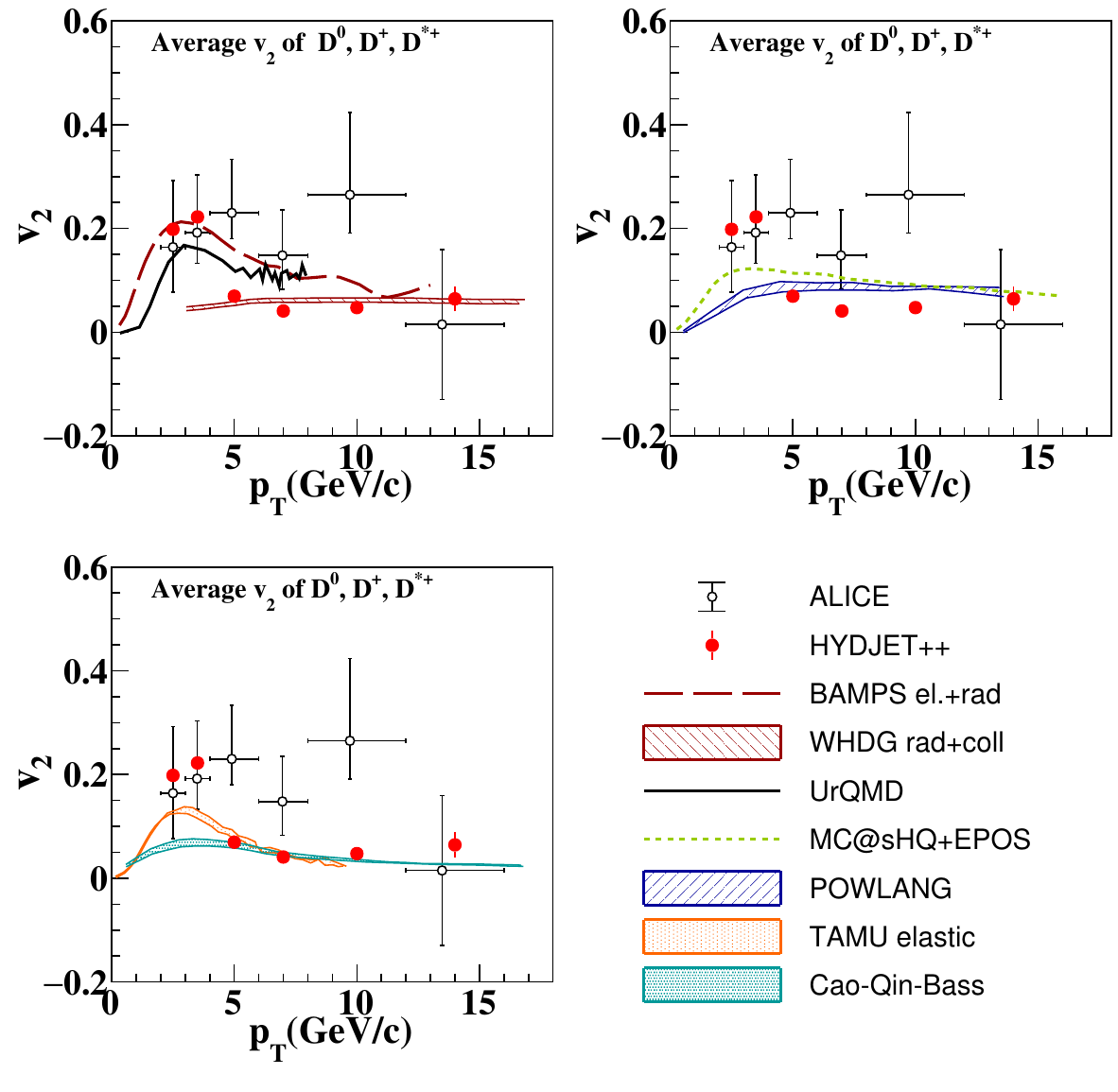}

\caption{Average elliptic flow coefficient ($v_{2}$) of $D^{0}$, $D^{+}$, and $D^{*+}$ mesons in the 30--50 \% centrality class of Pb+Pb collisions at $\sqrt{s_{NN}}=2.76$ TeV. Open markers represent measurements from the ALICE Collaboration \cite{ALICE:2014qvj}, while lines, filled bands, and closed markers denote predictions from theoretical models, including HYDJET++.}
\label{fig:comp_v2_2p76}
\end{figure}

\subsection{Comparison of the HYDJET++ model with other theoretical models}

\begin{figure}[htbp]
\centering

\includegraphics[width=\textwidth]{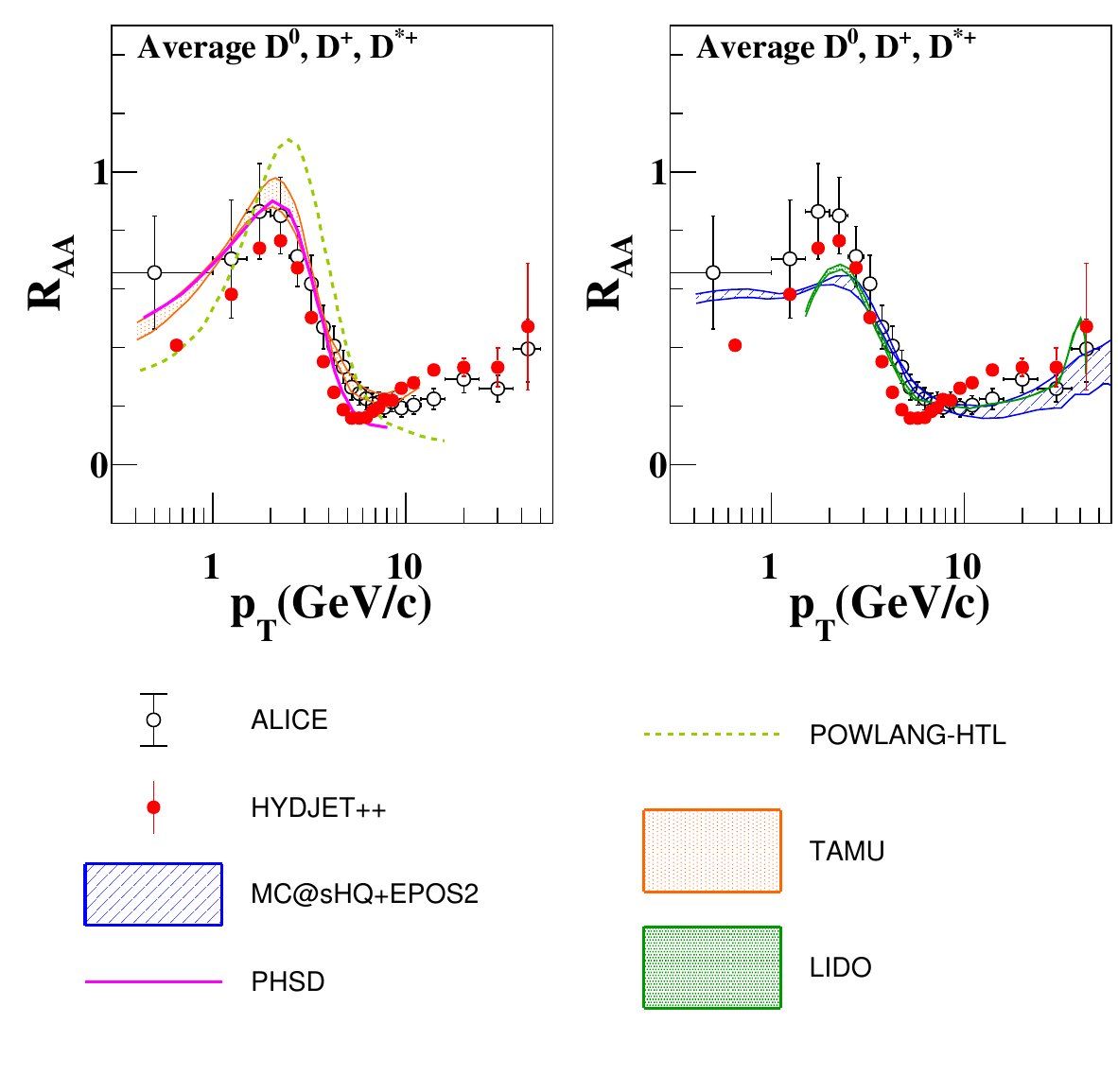}

\caption{Average nuclear modification factor ($R_{AA}$) of $D^{0}$, $D^{+}$, and $D^{*+}$ mesons in the 0--10 \% centrality class of Pb+Pb collisions at $\sqrt{s_{NN}}=5.02$ TeV. Open markers represent measurements from the ALICE Collaboration \cite{ALICE:2021rxa}, while the lines, filled bands, and closed markers denote theoretical model calculations, including the HYDJET++ predictions.}
\label{fig:comp_RAA_5p02}
\end{figure}
Figures \ref{fig:comp_RAA_2p76} and \ref{fig:comp_v2_2p76} show the average $R_{AA}$ of $D^{0}$, $D^{+}$, and $D^{*+}$ mesons for the 0--10\% centrality class and their average $v_{2}$ for the 30--50\% centrality class, respectively, in Pb+Pb collisions at $\sqrt{s_{NN}}=2.76$ TeV. The present HYDJET++ results are compared with experimental measurements \cite{ALICE:2015vxz} and a broad set of theoretical models. Most of these models employ perturbative-QCD-based approaches, such as NLO or FONLL calculations, for the initial heavy-quark production, while Cao-Qin-Bass \cite{Cao:2013ita} and HYDJET++ \cite{Lokhtin:2008xi} use PYTHIA 6. The subsequent in-medium evolution is described either within an expanding hydrodynamic medium (CUJET3.0 \cite{Xu:2014tda, Xu:2015bbz}, MC@sHQ+EPOS \cite{Nahrgang:2013xaa}, POWLANG \cite{Alberico:2011zy, Beraudo:2014boa}, TAMU \cite{He:2014cla}, PHSD \cite{Song:2015ykw}, BAMPS \cite{Uphoff:2011ad, Fochler:2011en, Uphoff:2012gb}, LIDO \cite{Ke:2018jem}, and Cao–Qin–Bass \cite{Cao:2013ita}) or using medium descriptions based on Glauber geometry without radial expansion (Djordjevic \cite{Djordjevic:2014tka}, WHDG \cite{Wicks:2005gt, Horowitz:2011gd, Horowitz:2011wm}, and Vitev \cite{Sharma:2009hn}). In contrast, HYDJET++ \cite{Lokhtin:2008xi} employs a Glauber-based initial geometry together with radial expansion to describe the medium evolution. Heavy-quark energy loss is modeled through both collisional and radiative processes in several approaches (Djordjevic \cite{Djordjevic:2014tka}, WHDG \cite{Wicks:2005gt, Horowitz:2011gd, Horowitz:2011wm}, CUJET3.0 \cite{Xu:2014tda, Xu:2015bbz}, MC@sHQ+EPOS \cite{Nahrgang:2013xaa}, LIDO \cite{Ke:2018jem}, Cao-Qin-Bass \cite{Cao:2013ita}, and HYDJET++ \cite{Lokhtin:2008xi}), whereas POWLANG \cite{Alberico:2011zy, Beraudo:2014boa}, TAMU \cite{He:2014cla}, and PHSD \cite{Song:2015ykw} primarily include collisional interactions. BAMPS \cite{Uphoff:2011ad, Fochler:2011en, Uphoff:2012gb} model uses different implementations, either collisional energy loss only or collisional loss together with radiative energy loss. The Vitev model \cite{Sharma:2009hn} incorporates radiative energy loss together with the dissociation of heavy-flavour hadrons in the medium. Fragmentation constitutes the dominant hadronization mechanism at high $p_{T}$, while coalescence is incorporated in MC@sHQ+EPOS \cite{Nahrgang:2013xaa}, POWLANG \cite{Alberico:2011zy, Beraudo:2014boa}, TAMU \cite{He:2014cla}, PHSD \cite{Song:2015ykw}, LIDO \cite{Ke:2018jem}, and Cao–Qin–Bass \cite{Cao:2013ita} to describe hadron formation in the low- and intermediate-$p_T$ regions. In addition, TAMU \cite{He:2014cla} and PHSD \cite{Song:2015ykw} include hadronic rescattering effects. In contrast, HYDJET++ \cite{Lokhtin:2008xi} combines statistical hadronization in the soft sector with fragmentation in the hard sector, providing a unified framework for describing open charm-hadron production over a broad range of transverse momentum.

\begin{figure}[htbp]
\centering

\includegraphics[width=\textwidth]{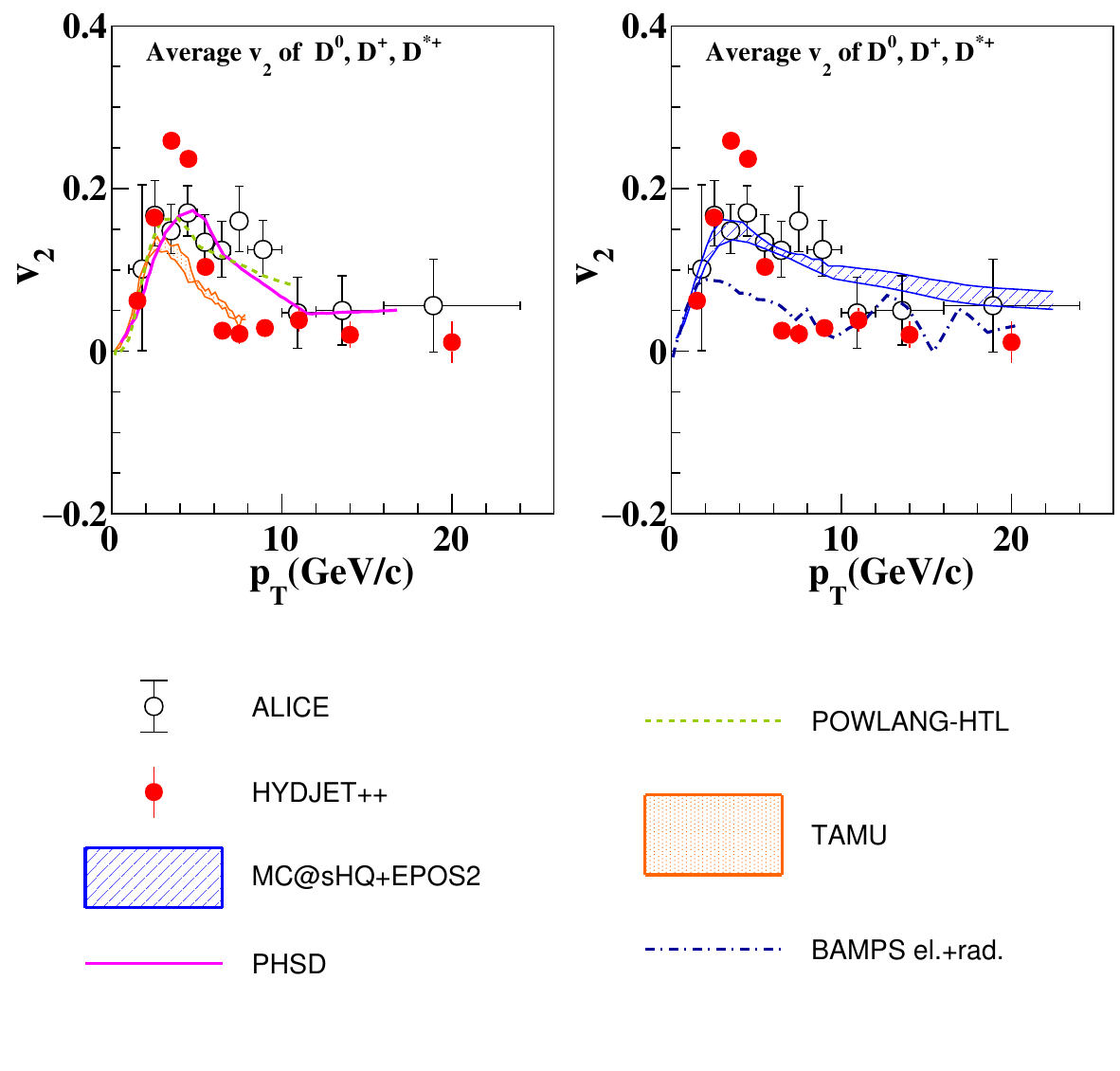}

\caption{Average elliptic flow coefficient ($v_{2}$) of $D^{0}$, $D^{+}$, and $D^{*+}$ mesons in the 30--50 \% centrality class of Pb+Pb collisions at $\sqrt{s_{NN}}=5.02$ TeV. Open markers represent measurements from the ALICE Collaboration \cite{ALICE:2017pbx}, while lines, filled bands, and closed markers denote predictions from theoretical models, including HYDJET++.}
\label{fig:comp_v2_5p02}
\end{figure}

\begin{figure}[htbp]
\centering

\includegraphics[width=\textwidth]{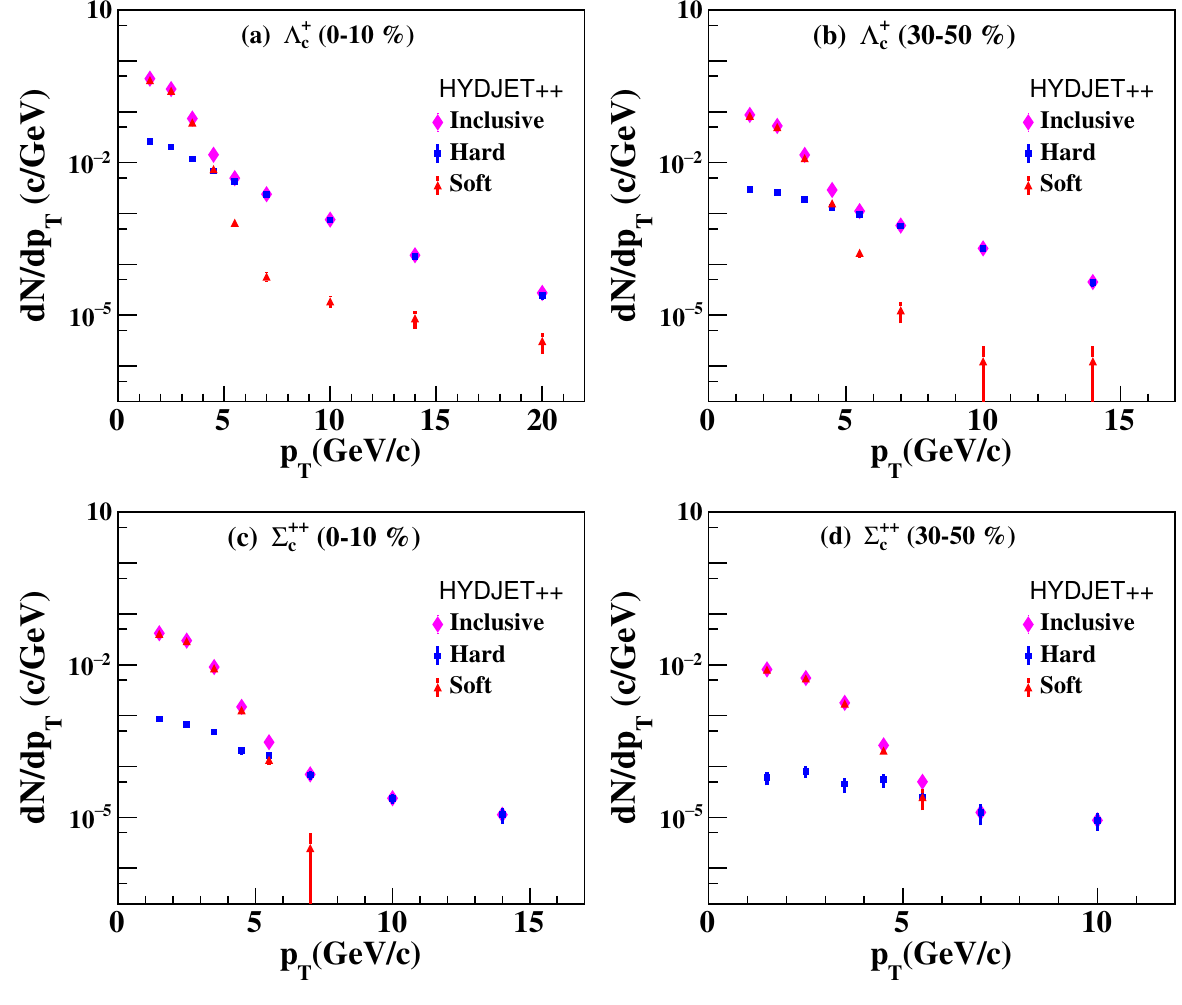}

\caption{$p_{T}$ spectra of (a) $\Lambda_{c}^{+}$ (0--10 \%), (b) $\Lambda_{c}^{+}$ (30--50 \%), (c) $\Sigma_{c}^{++}$ (0--10 \%), and (d) $\Sigma_{c}^{++}$ (30--50 \%) at midrapidity ($|y|<0.5$) in Pb+Pb collisions at $\sqrt{s_{NN}}=2.76$ TeV. Closed markers denote the jet, hydro, and hydro+jet contributions predicted by the HYDJET++ model.}
\label{fig:pt_spectra_p_2p76}
\end{figure}
The Djordjevic model \cite{Djordjevic:2014tka} provides a reasonable description of the measured $R_{AA}$ in the range $5<p_{T}<28$ GeV/c. The WHDG model reproduces the observed $R_{AA}$ for $p_{T}>3$ GeV/c but underestimates the measured $v_{2}$. CUJET3.0 \cite{Xu:2014tda, Xu:2015bbz} shows good agreement with the $R_{AA}$ data at high transverse momentum ($p_{T}>8$ GeV/c). The MC@sHQ+EPOS framework \cite{Nahrgang:2013xaa} reproduces the low-$p_{T}$ ($p_{T}<4$ GeV/c) and high-$p_{T}$ ($10<p_{T}<20$ GeV/c) regions of the $R_{AA}$ distribution, but overestimates the data in the intermediate-$p_{T}$ region. For the elliptic flow coefficient, MC@sHQ+EPOS agrees reasonably well with the measurements at $p_{T}<3$ GeV/c and $p_{T}>6$ GeV/c, while underestimating the data in the range $3<p_{T}<6$ GeV/c. POWLANG \cite{Alberico:2011zy, Beraudo:2014boa} provides a reasonable description of $R_{AA}$ at low transverse momentum ($p_{T}<6$ GeV/c), but underestimates the suppression at higher $p_{T}$. In contrast, it reproduces the measured $v_{2}$ reasonably well for $p_{T}>6$ GeV/c while underestimating the measured $v_{2}$ in the low-$p_{T}$ region. The TAMU model \cite{He:2014cla} describes $R_{AA}$ for $p_{T}<6$ GeV/c and $v_{2}$ for $p_{T}<4$ GeV/c, but show deviations at higher transverse momentum. The Vitev model \cite{Sharma:2009hn} provides a reasonable description of $R_{AA}$ in the intervals $4<p_{T}<6$ GeV/c and $p_{T}>14$ GeV/c. The Cao–Qin–Bass model \cite{Cao:2013ita} reproduces the measured $R_{AA}$ over a broad $p_{T}$ range, although it generally underestimates the observed $v_{2}$. BAMPS \cite{Uphoff:2011ad, Fochler:2011en, Uphoff:2012gb} captures the main features of the $R_{AA}$ distribution for $p_{T}<2$ GeV/c, $p_{T}>4$ GeV/c, and also provides a reasonable description of the elliptic flow. PHSD \cite{Song:2015ykw} reproduces the overall behavior of the measured $R_{AA}$. UrQMD \cite{Lang:2012nqy, Lang:2012vv} provides a reasonable description of $v_{2}$ in the regions $p_{T}<4$ GeV/c and $6<p_{T}<8$ GeV/c.
Overall, no single model provides a simultaneous description of both $R_{AA}$ and $v_{2}$ over the entire transverse-momentum range, reflecting the complexity of modeling heavy-quark interactions, energy loss, and hadronization processes in the QGP medium.

The HYDJET++ model \cite{Lokhtin:2008xi} provides a reasonable description of the measured $R_{AA}$ for $p_{T}<6$ GeV/c and of the $v_{2}$ coefficient for $p_{T}<4$ GeV/c. This agreement indicates that the statistical hadronization approach implemented in the soft sector, together with the collective expansion of the medium, provides a reasonable description of open charm-hadron production and anisotropic flow in the low-$p_{T}$ region. At higher transverse momentum, the HYDJET++ predictions exhibit trends similar to those obtained with the TAMU model \cite{He:2014cla} for $R_{AA}$ and with the TAMU \cite{He:2014cla}, WHDG \cite{Wicks:2005gt, Horowitz:2011gd, Horowitz:2011wm}, and Cao–Qin–Bass \cite{Cao:2013ita} models for $v_{2}$. Overall, the comparison indicates that the HYDJET++ framework reproduces some relevant experimental features with a level of agreement comparable to that achieved by several theoretical approaches.

\begin{figure}[htbp]
\centering

\includegraphics[width=\textwidth]{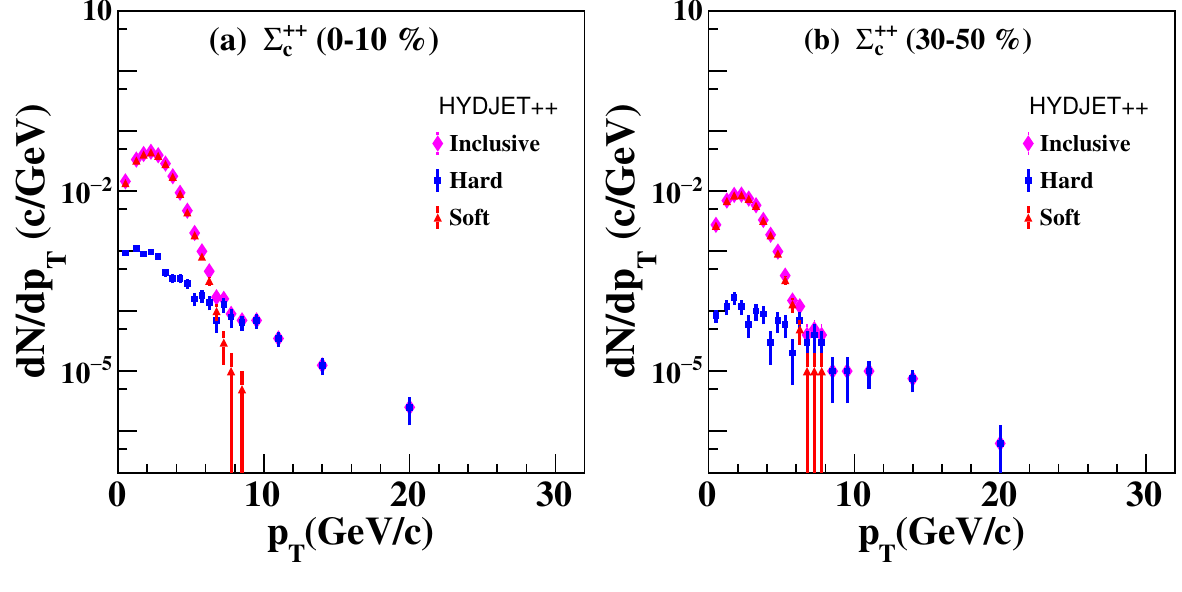}

\caption{$p_{T}$ spectra of (a) $\Sigma_{c}^{++}$ (0--10 \%), and (b) $\Sigma_{c}^{++}$ (30--50 \%) at midrapidity ($|y|<0.5$) in Pb+Pb collisions at $\sqrt{s_{NN}}=5.02$ TeV. Closed markers denote the jet, hydro, and hydro+jet contributions predicted by the HYDJET++ model.}
\label{fig:pt_spectra_p_5p02}
\end{figure}

Figures \ref{fig:comp_RAA_5p02} and \ref{fig:comp_v2_5p02} show the average $R_{AA}$ of $D^{0}$, $D^{+}$, and $D^{*+}$ mesons for the 0--10\% centrality class and their average $v_{2}$ for the 30--50\% centrality class, respectively, in Pb+Pb collisions at $\sqrt{s_{NN}}=5.02$ TeV. The MC@sHQ+EPOS model \cite{Nahrgang:2013xaa} underestimates the experimental data of $R_{AA}$ in the range of 1.5 $<p_{T}<$ 2.5 GeV/c, while predicting the observed $v_{2}$ reasonably well. The PHSD model \cite{Song:2015ykw} provides a reasonable description of the measured $R_{AA}$ up to $p_{T}=4$ GeV/c and reproduces the observed $v_{2}$ up to $p_{T}=18$ GeV/c. The POWLANG model \cite{Alberico:2011zy, Beraudo:2014boa} underestimates the measured $R_{AA}$ below $p_{T}=$ 1.5 GeV/c and above $p_{T}$= 6 GeV/c, while overestimating it in the interval $2<p_{T}<5$ GeV/c. The POWLANG model \cite{Alberico:2011zy, Beraudo:2014boa} also provides reasonable agreement with the observed $v_{2}$ up to $p_{T}$ = 10 GeV/c. The TAMU model \cite{He:2014cla} provides a reasonable description of the $R_{AA}$ data up to $p_{T}=10$ GeV/c, while underestimating the measured $v_{2}$ above $p_{T}=4$ GeV/c. The LIDO model \cite{Ke:2018jem} prediction is consistent with the $R_{AA}$ data for $p_{T}>$ 2.5 GeV/c. The BAMPS model \cite{Uphoff:2011ad, Fochler:2011en, Uphoff:2012gb} underestimates the measured $v_{2}$ in the range of 2 $<p_{T}<$ 10 GeV/c. 
\begin{figure}[htbp]
\centering

\includegraphics[width=\textwidth]{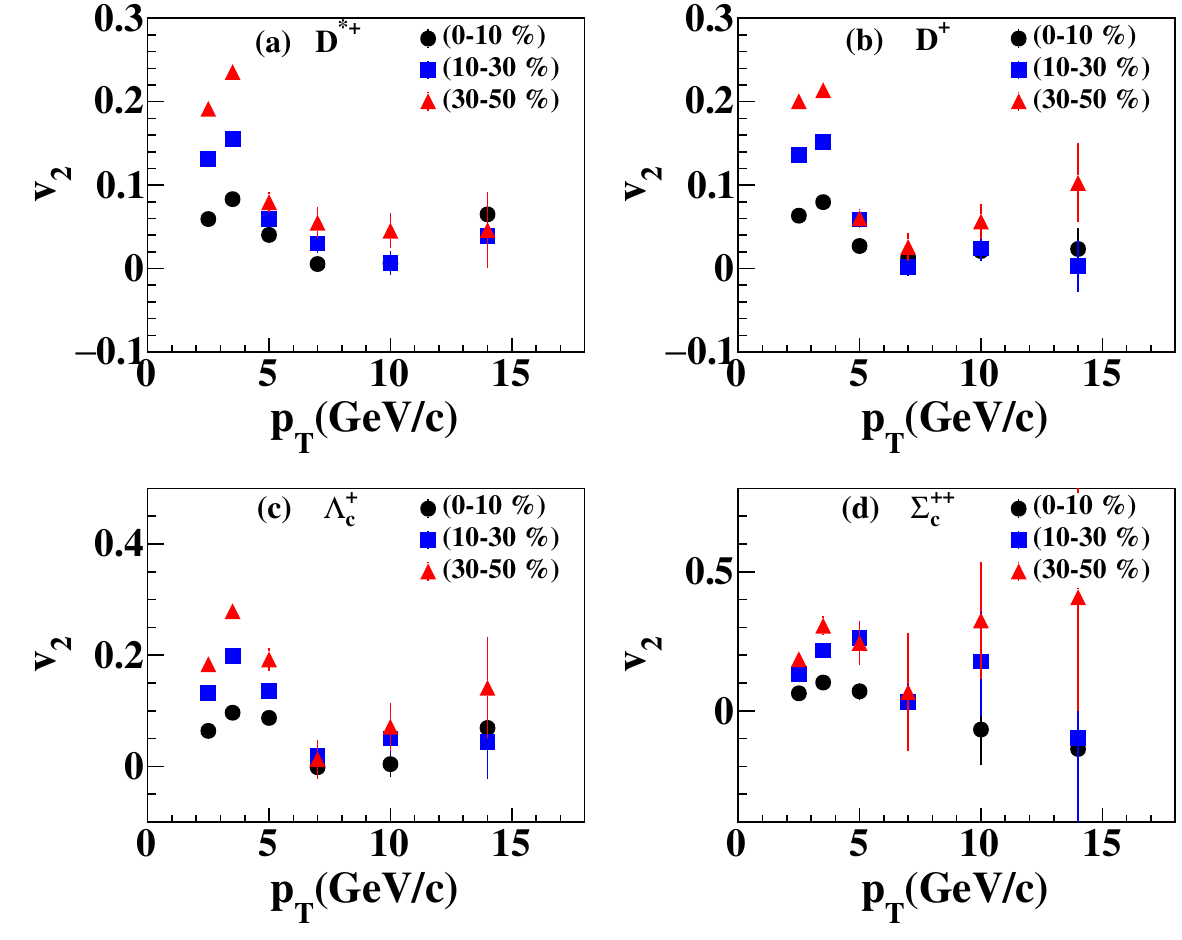}

\caption{Elliptic flow coefficients ($v_{2}$) as a function of $p_{T}$ for (a) $D^{*+}$, (b) $D^{+}$, (c) $\Lambda_{c}^{+}$, and (d) $\Sigma_{c}^{++}$ in Pb+Pb collisions at $\sqrt{s_{NN}}=2.76$ TeV for the 0--10 \%, 10--30 \%, and 30--50 \% centrality classes. Closed markers denote the HYDJET++ predictions.}
\label{fig:v2_p_2p76}
\end{figure}

The HYDJET++ model \cite{Lokhtin:2008xi} provides a reasonable description of the experimental $R_{AA}$ in the ranges 1 $<p_{T}<$ 3.5 GeV/c and $p_{T}>$ 20 GeV/c. For $v_{2}$, the model predictions are consistent with the data up to $p_{T}=3$ GeV/c and above $p_{T}=10$ GeV/c. The overestimation of $R_{AA}$ in the range of 8 $<p_{T}<$ 20 GeV/c and underestimation of $v_{2}$ in the range of 6 $<p_{T}<$ 10 GeV/c may be related to limitations in the current implementation of energy loss, particularly at high transverse momentum, where radiative energy loss becomes dominant. In contrast, the underestimation of $R_{AA}$ in the range of 3.5 $<p_{T}<$ 7 GeV/c may indicate the importance of hadronization mechanisms such as coalescence. Furthermore, the overestimation of $v_{2}$ in the range of 3 $<p_{T}<$ 5 GeV/c suggests the need for improvement in the treatment of charm quark interaction with the medium and hadronization.

Despite these deviations, the HYDJET++ model \cite{Lokhtin:2008xi} reproduces the overall trends of the measured $R_{AA}$ and $v_{2}$ distributions over a broad transverse-momentum range at both $\sqrt{s_{NN}}=2.76$ TeV and 5.02 TeV. The comparison with other theoretical approaches suggests that hadronization mechanisms beyond statistical hadronization, particularly charm-quark coalescence, may contribute significantly to the intermediate-$p_{T}$ region, where some of the largest deviations between the model and experimental data are observed. Nevertheless, the statistical hadronization approach implemented in HYDJET++ provides a reasonable description of the several measured $D$-meson observables at both collision energies.

\begin{figure}[htbp]
\centering

\includegraphics[width=\textwidth]{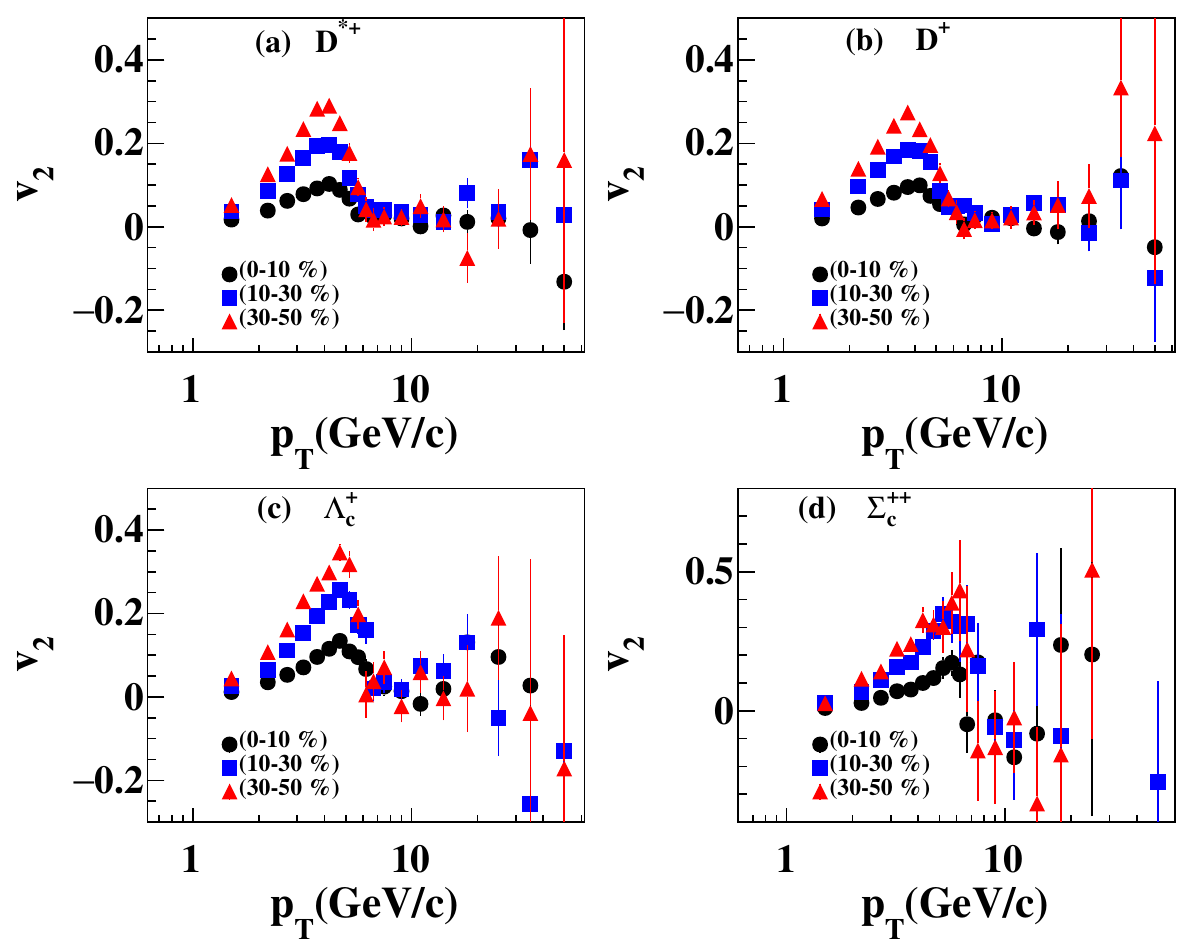}

\caption{Elliptic flow coefficients ($v_{2}$) as a function of $p_{T}$ for (a) $D^{*+}$, (b) $D^{+}$, (c) $\Lambda_{c}^{+}$, and (d) $\Sigma_{c}^{++}$ in Pb+Pb collisions at $\sqrt{s_{NN}}=5.02$ TeV for the 0--10 \%, 10--30 \%, and 30--50 \% centrality classes.}
\label{fig:v2_p_5p02}
\end{figure}

\subsection{Predictions of the HYDJET++ model}

\subsubsection{\texorpdfstring{$p_{T}$}{pT}-differential yields of open-charm baryons}

Figures \ref{fig:pt_spectra_p_2p76} and \ref{fig:pt_spectra_p_5p02} present the predicted $p_{T}$-differential yields of $\Lambda_{c}^{+}$ baryons at $\sqrt{s_{NN}}=2.76$ TeV and $\Sigma_{c}^{++}$ baryons at $\sqrt{s_{NN}}=2.76$ TeV and 5.02 TeV for the 0--10 \% and 30--50 \% centrality classes. For $\Lambda_{c}^{+}$ baryons, the soft component dominates the production up to $p_{T}\approx4.5$ GeV/c, while the hard component becomes dominant at higher transverse momentum. Similarly, the soft contribution to $\Sigma_{c}^{++}$ production remains dominant up to $p_{T}\approx4.5$ GeV/c at $\sqrt{s_{NN}}=2.76$ TeV and up to $p_{T}\approx7$ GeV/c at $\sqrt{s_{NN}}=5.02$ TeV, beyond which the hard component provides the major contribution. 
\begin{figure}[htbp]
\centering

\includegraphics[width=\textwidth]{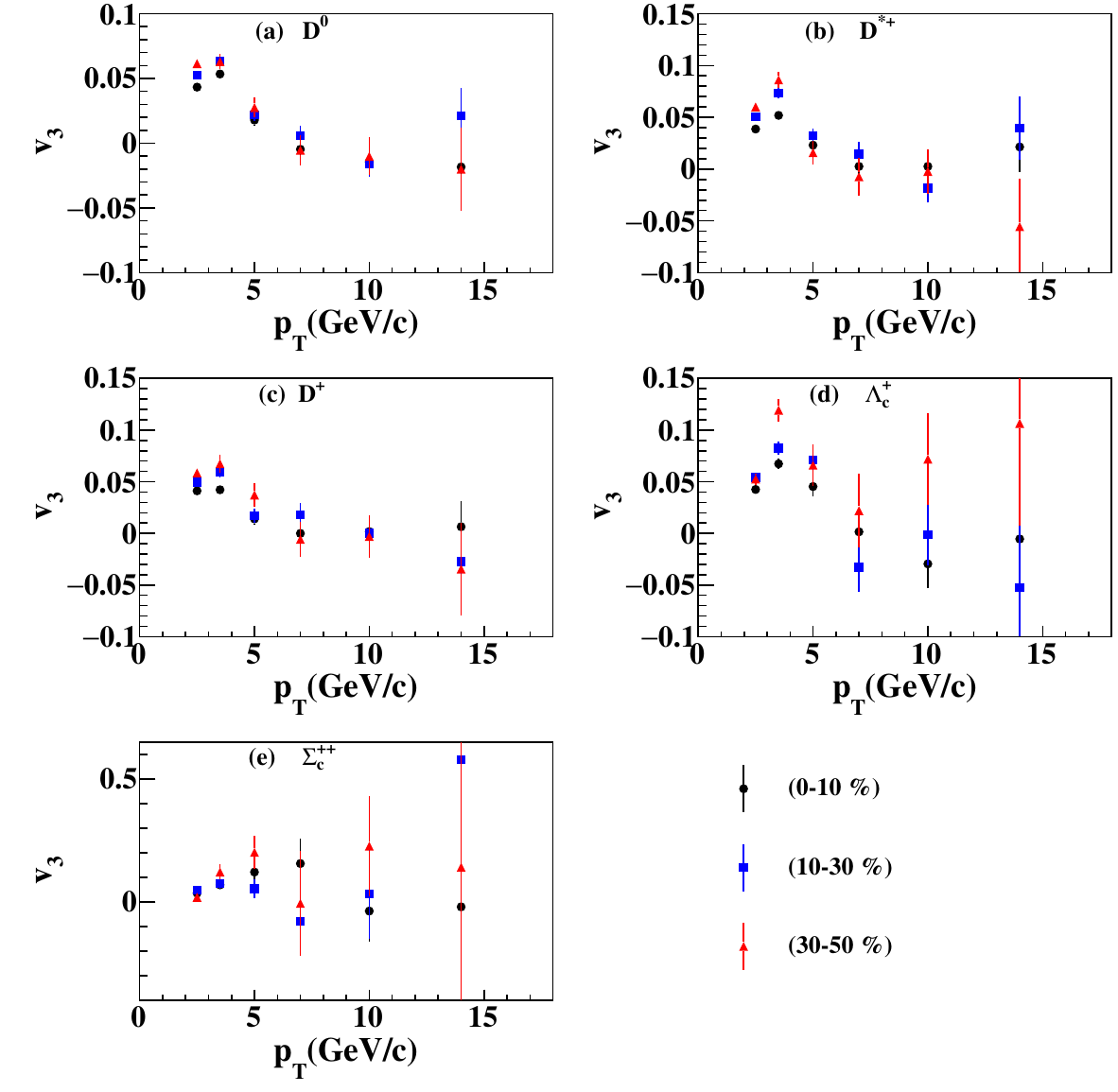}

\caption{Triangular flow coefficients ($v_{3}$) as a function of $p_{T}$ for (a) $D^{0}$, (b) $D^{*+}$, (c) $D^{+}$, (d) $\Lambda_{c}^{+}$, and (e) $\Sigma_{c}^{++}$ in Pb+Pb collisions at $\sqrt{s_{NN}}=2.76$ TeV for the 0--10 \%, 10--30 \%, and 30--50 \% centrality classes.}
\label{fig:v3_p_2p76}
\end{figure}

Both $\Lambda_{c}^{+}$ and $\Sigma_{c}^{++}$ baryons exhibit a centrality dependence similar to that observed for the $D$ mesons \cite{ALICE:2015vxz, ALICE:2021rxa}, with higher yields obtained in more central collisions.

\begin{figure}[htbp]
\centering

\includegraphics[width=\textwidth]{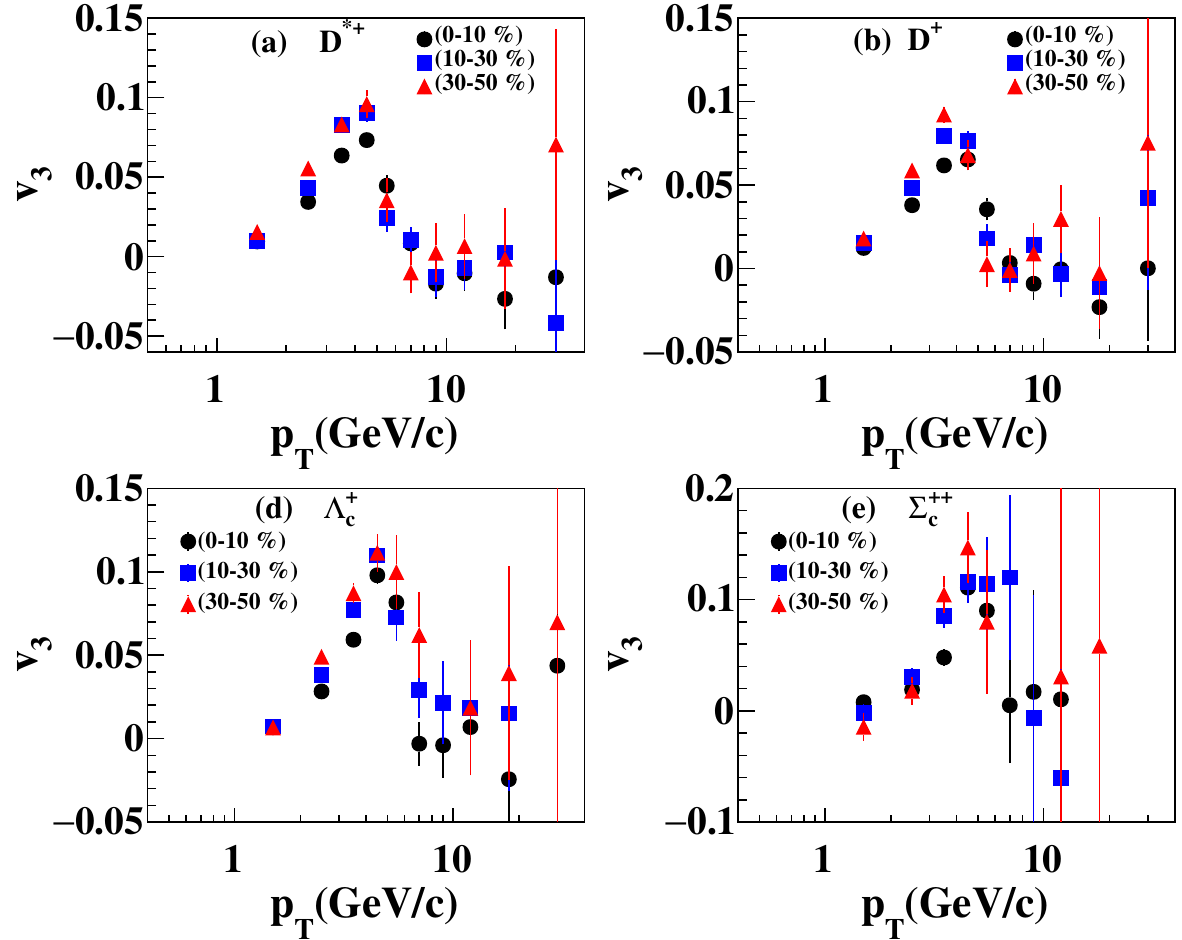}

\caption{Triangular flow coefficients ($v_{3}$) as a function of $p_{T}$ for (a) $D^{*+}$, (b) $D^{+}$, (c) $\Lambda_{c}^{+}$, and (d) $\Sigma_{c}^{++}$ in Pb+Pb collisions at $\sqrt{s_{NN}}=5.02$ TeV for the 0--10 \%, 10--30 \%, and 30--50 \% centrality classes.}
\label{fig:v3_p_5p02}
\end{figure}

\subsubsection{Centrality and \texorpdfstring{$p_{T}$}{pT} dependence of elliptic flow, triangular flow, and quadrangular flow coefficients}

Figures \ref{fig:v2_p_2p76} and \ref{fig:v2_p_5p02} present the predicted elliptic flow coefficient ($v_{2}$) for $D^{*+}$, $D^{+}$, $\Lambda_{c}^{+}$, and $\Sigma_{c}^{++}$ hadrons in Pb+Pb collisions at $\sqrt{s_{NN}}$= 2.76 TeV and 5.02 TeV for the 0--10 \%, 10--30 \%, and 30--50 \% centrality classes. For all particle species, the predicted $v_{2}$ exhibits a $p_{T}$ dependence similar to that observed experimentally for the $D^{0}$ meson \cite{ALICE:2013olq, ALICE:2014qvj, ALICE:2017pbx, CMS:2020bnz}, with a rise at low and intermediate $p_{T}$ followed by a gradual decrease at higher $p_{T}$. The magnitude of $v_{2}$ increases from central to more peripheral collisions, reflecting the larger initial spatial eccentricity of the overlap region in peripheral events \cite{Hong:2025dfj}.

Figures \ref{fig:v3_p_2p76} and \ref{fig:v3_p_5p02} show the predicted triangular flow coefficient ($v_{3}$) for $D^{0}$, $D^{*+}$, $D^{+}$, $\Lambda_{c}^{+}$, and $\Sigma_{c}^{++}$ hadrons at $\sqrt{s_{NN}}$= 2.76 TeV, and for $D^{*+}$, $D^{+}$, $\Lambda_{c}^{+}$, and $\Sigma_{c}^{++}$ hadrons at $\sqrt{s_{NN}}$= 5.02 TeV, for the 0--10 \%, 10--30 \%, and 30--50 \% centrality intervals. At both energies, all particle species exhibit a similar $p_{T}$ dependence to that observed for the $v_{2}$, with the magnitude of $v_{3}$ remaining smaller than that of $v_{2}$. Furthermore, the predicted $v_{3}$ values for all open-charm hadrons show a comparable behavior, with a weaker dependence on collision centrality, similar to the trend observed experimentally for the $D^{0}$ meson \cite{CMS:2020bnz}.

\begin{figure}[htbp]
\centering

\includegraphics[width=\textwidth]{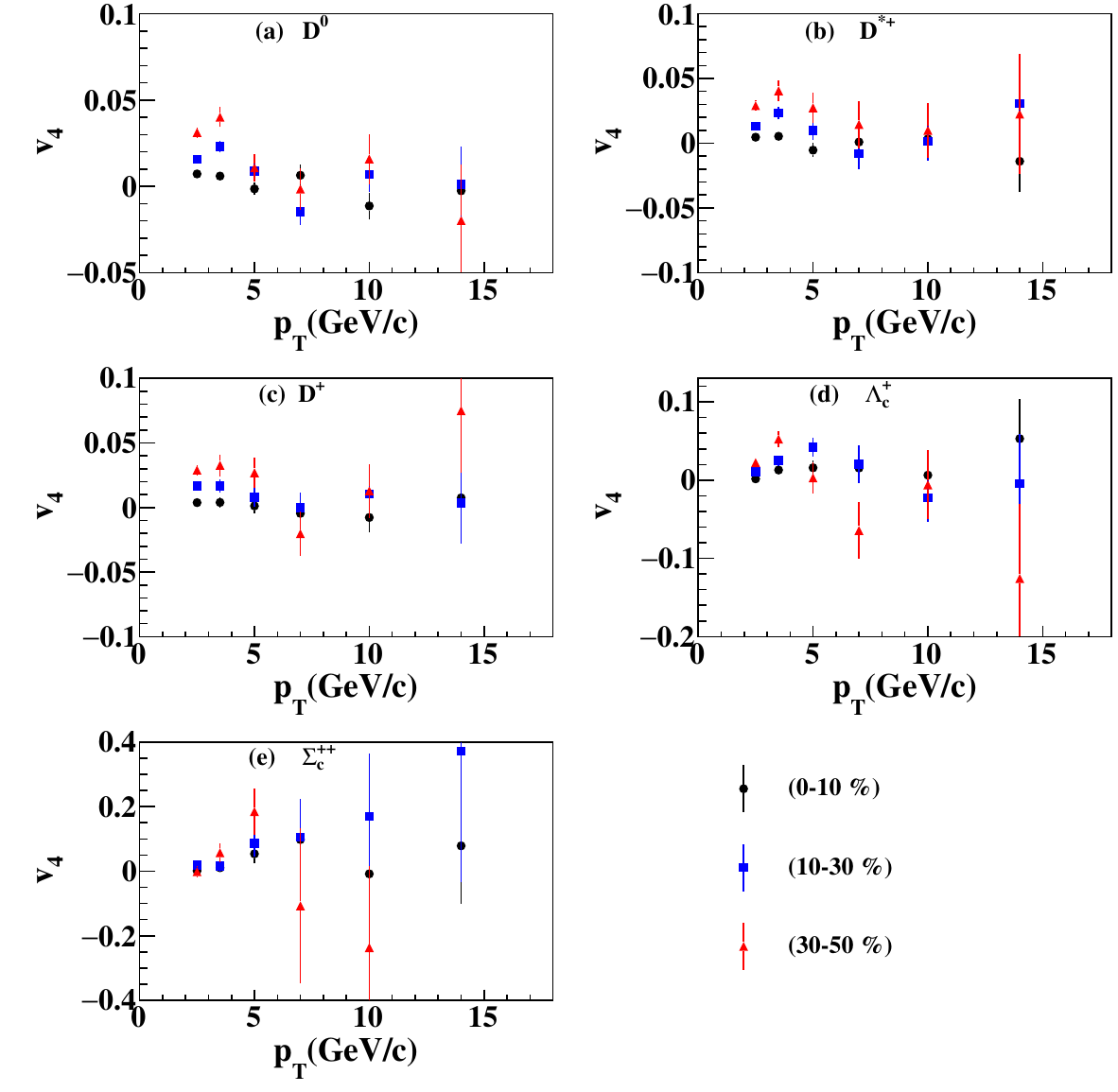}

\caption{Quadrangular flow coefficients ($v_{4}$) as a function of $p_{T}$ for (a) $D^{0}$, (b) $D^{*+}$, (c) $D^{+}$, (d) $\Lambda_{c}^{+}$, and (e) $\Sigma_{c}^{++}$ in Pb+Pb collisions at $\sqrt{s_{NN}}=2.76$ TeV for the 0--10 \%, 10--30 \%, and 30--50 \% centrality classes.}
\label{fig:v4_p_2p76}
\end{figure}

\begin{figure}[htbp]
\centering

\includegraphics[width=\textwidth]{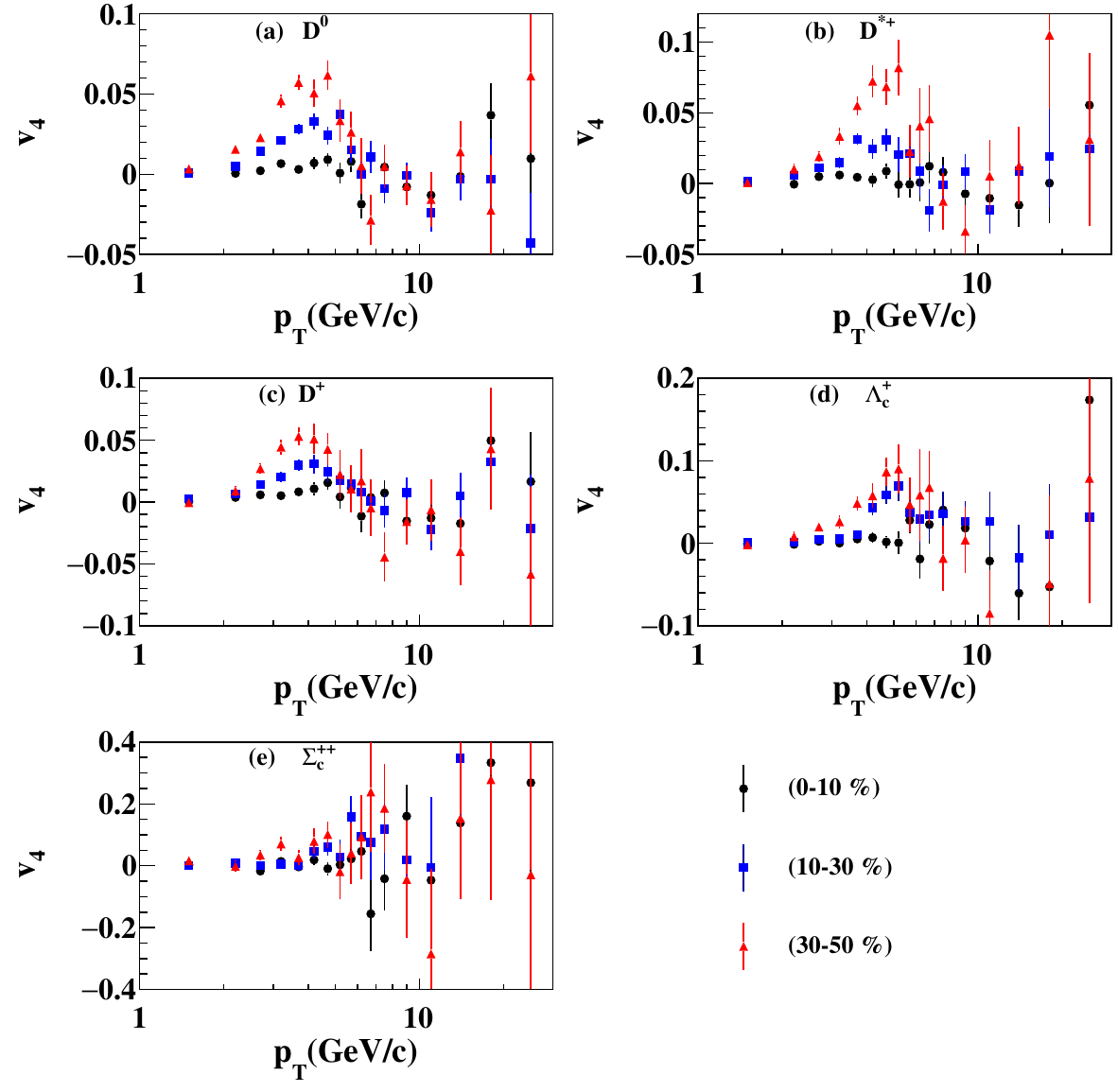}

\caption{Quadrangular flow coefficients ($v_{4}$) as a function of $p_{T}$ for (a) $D^{0}$, (b) $D^{*+}$, (c) $D^{+}$, (d) $\Lambda_{c}^{+}$, and (e) $\Sigma_{c}^{++}$ in Pb+Pb collisions at $\sqrt{s_{NN}}=5.02$ TeV for the 0--10 \%, 10--30 \%, and 30--50 \% centrality classes.}
\label{fig:v4_p_5p02}
\end{figure}

Figures \ref{fig:v4_p_2p76} and \ref{fig:v4_p_5p02} present the predicted quadrangular flow coefficient ($v_{4}$) for $D^{0}$, $D^{*+}$, $D^{+}$, $\Lambda_{c}^{+}$, and $\Sigma_{c}^{++}$ at $\sqrt{s_{NN}}$= 2.76 TeV and 5.02 TeV for 0--10 \%, 10--30 \%, and 30--50 \% centrality classes. The predicted $v_{4}$ coefficients exhibit qualitative trends similar to those observed for the lower-order flow harmonics ($v_{2}$ and $v_{3}$), showing a characteristic $p_{T}$ dependence and an increase in magnitude from central to peripheral collisions \cite{Hong:2025dfj}. 

\subsubsection{Mass ordering in open-charm hadrons}

\begin{figure}[htbp]
\centering

\includegraphics[width=\textwidth]{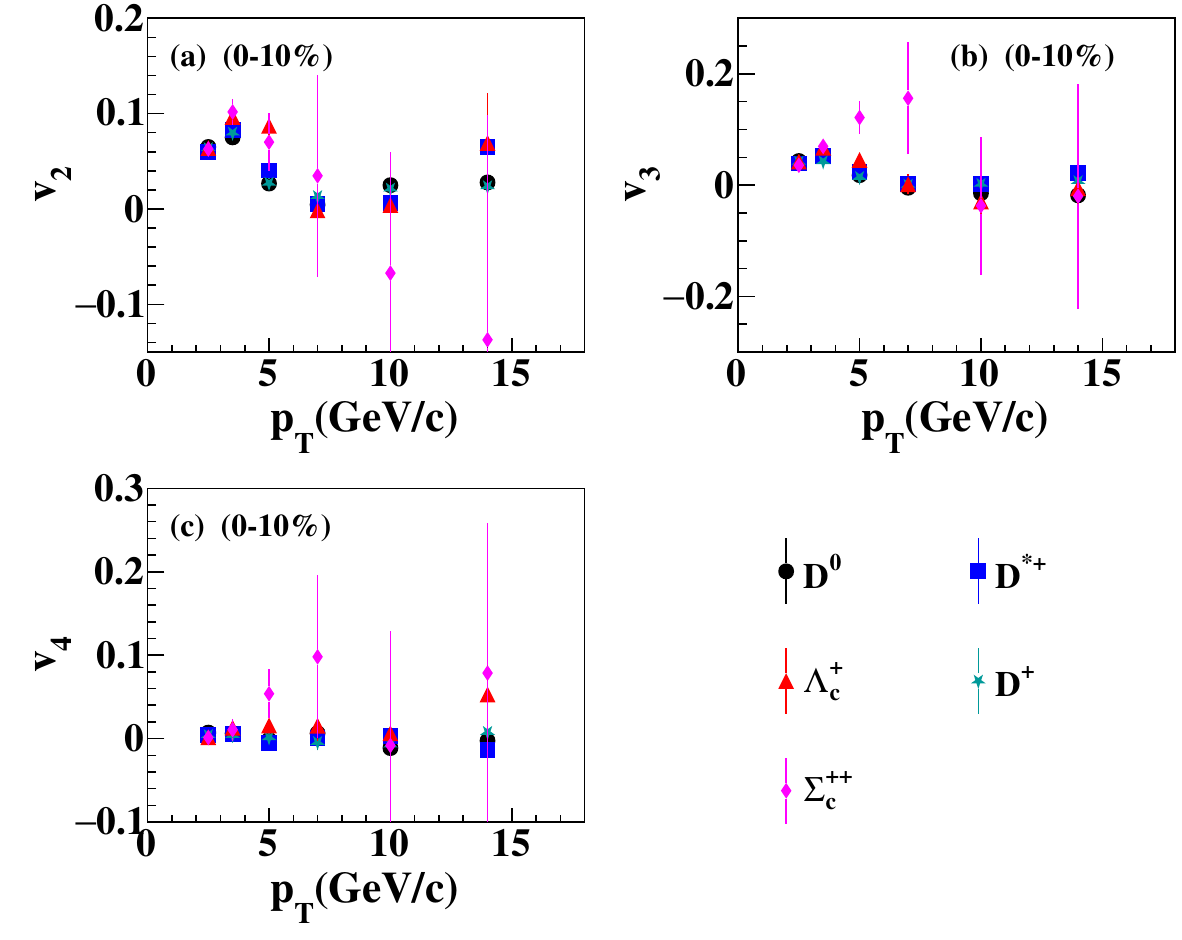}

\caption{(a) Elliptic flow coefficient ($v_{2}$), (b) triangular flow coefficient ($v_{3}$), and (c) quadrangular flow coefficient ($v_{4}$) as a function of $p_{T}$ for $D^{0}$, $D^{*+}$, $D^{+}$, $\Lambda_{c}^{+}$, and $\Sigma_{c}^{++}$ in Pb+Pb collisions at $\sqrt{s_{NN}}=2.76$ TeV for the 0--10 \% centrality class.}
\label{fig:vn_p_2p76}
\end{figure}

\begin{figure}[htbp]
\centering

\includegraphics[width=\textwidth]{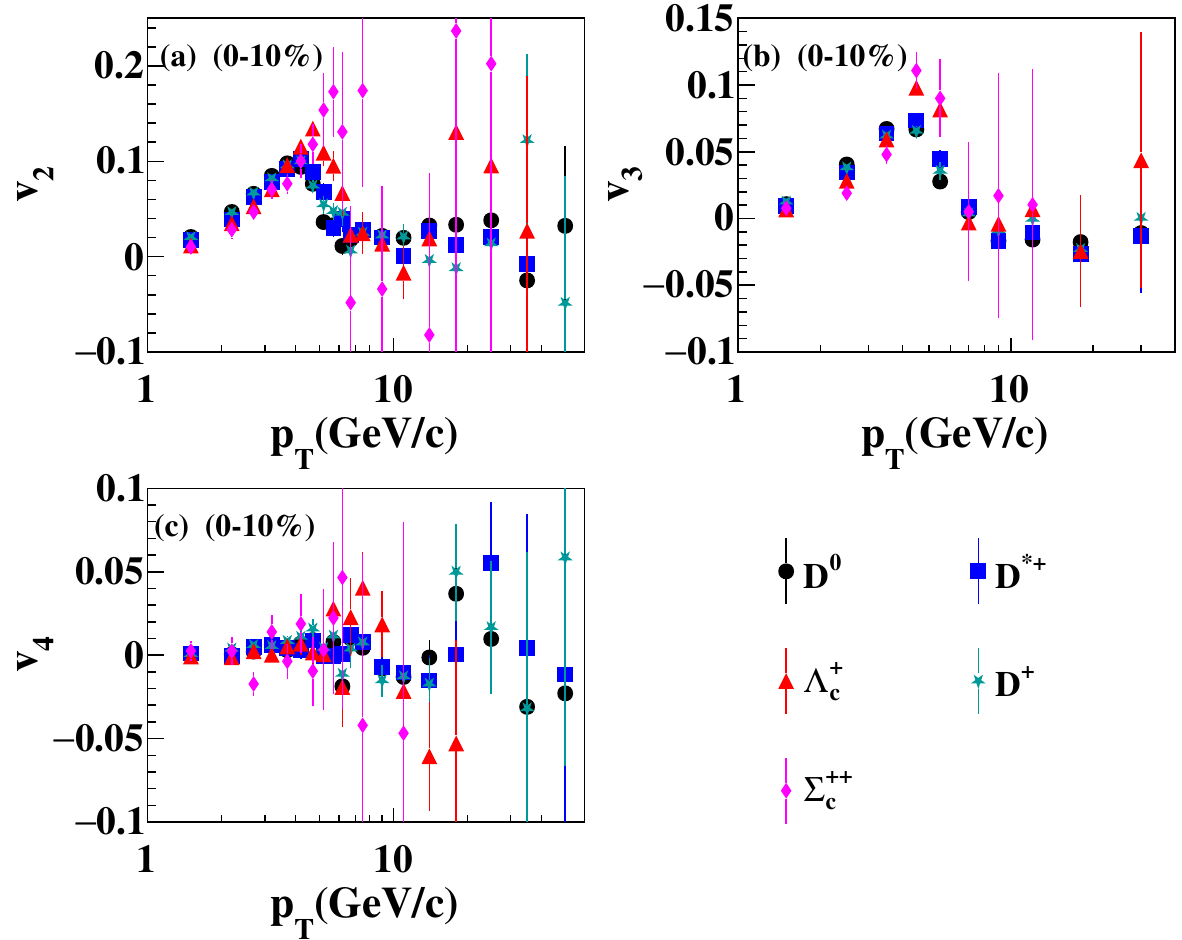}

\caption{(a) Elliptic flow coefficient ($v_{2}$), (b) triangular flow coefficient ($v_{3}$), and (c) quadrangular flow coefficient ($v_{4}$) as a function of $p_{T}$ for $D^{0}$, $D^{*+}$, $D^{+}$, $\Lambda_{c}^{+}$, and $\Sigma_{c}^{++}$ in Pb+Pb collisions at $\sqrt{s_{NN}}=5.02$ TeV for the 0--10 \% centrality class.}
\label{fig:vn_p_5p02}
\end{figure}

Figures \ref{fig:vn_p_2p76} and \ref{fig:vn_p_5p02} show the predicted anisotropic flow coefficients of open-charm hadrons in Pb+Pb collisions at $\sqrt{s_{NN}}=2.76$ TeV and 5.02 TeV for the 0--10 \% centrality class. The $v_{2}$ coefficient exhibits a clear mass-dependent ordering such that $(v_{2})_{\Sigma_{c}^{+
+}}\approx(v_{2})_{\Lambda_{c}^{+}}>(v_{2})_{D^{*+}}\approx(v_{2})_{D^{+}}\approx(v_{2})_{D^{0}}$ in the range $3<p_{T}<6$ GeV/c at $\sqrt{s_{NN}}=2.76$ TeV and $4.5<p_{T}<6$ GeV/c at $\sqrt{s_{NN}}=5.02$ TeV. Such an ordering is commonly associated with the enhanced collective flow of open charm baryons relative to open charm mesons and is often interpreted as a manifestation of charm-quark recombination with flowing light quarks. Although HYDJET++ does not explicitly implement a coalescence mechanism, the statistical hadronization treatment together with collective flow effects reproduces the qualitative mass-ordering behavior. In contrast, the flow of open charm baryons is smaller than that of open charm mesons, $(v_{2})_{\Sigma_{c}^{++}}\approx(v_{2})_{\Lambda_{c}^{+}}<(v_{2})_{D^{*+}}\approx(v_{2})_{D^{+}}\approx(v_{2})_{D^{0}}$, in the range $1<p_{T}<4.5$ GeV/c at $\sqrt{s_{NN}}=5.02$ TeV. This behavior may be attributed to the radial flow effect, which shifts heavier hadrons toward higher transverse momentum, resulting in smaller $v_{2}$ values for open charm baryons at low $p_{T}$. The $v_{3}$ coefficient exhibits a similar mass-ordering pattern at both collision energies. The $v_{4}$ coefficient shows larger values for open charm baryons than for open charm mesons in the range $4<p_{T}<8$ GeV/c at $\sqrt{s_{NN}}=2.76$ TeV, while at $\sqrt{s_{NN}}=5.02$ TeV the ordering becomes less pronounced. Similar mass-ordering patterns have also been predicted in anisotropic-flow studies at RHIC energies using HYDJET++ \cite{Saxena:2026fkz}.

\subsubsection{Average anisotropic flow of open-charm hadrons}

\begin{figure}[htbp]
\centering

\includegraphics[width=\textwidth]{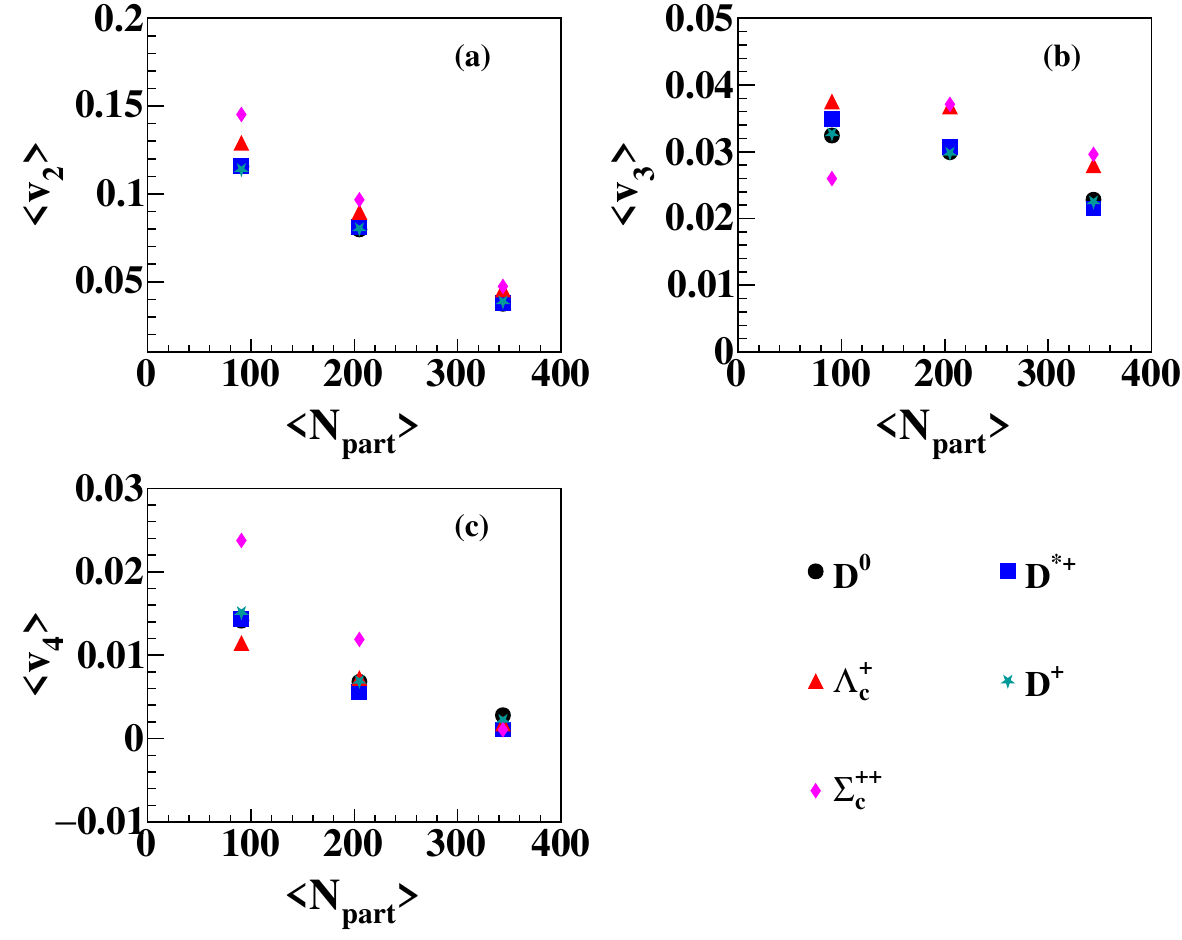}

\caption{The average anisotropic flow coefficients (a) $\langle v_{2}\rangle$, (b) $\langle v_{3}\rangle$, and (c) $\langle v_{4}\rangle$ as a function of $\langle N_{\rm part}\rangle$ for $D^{0}$, $D^{*+}$, $D^{+}$, $\Lambda_{c}^{+}$, and $\Sigma_{c}^{++}$ in Pb+Pb collisions at $\sqrt{s_{NN}}=2.76$ TeV.}
\label{fig:avg_p_2p76}
\end{figure}

\begin{figure}[htbp]
\centering

\includegraphics[width=\textwidth]{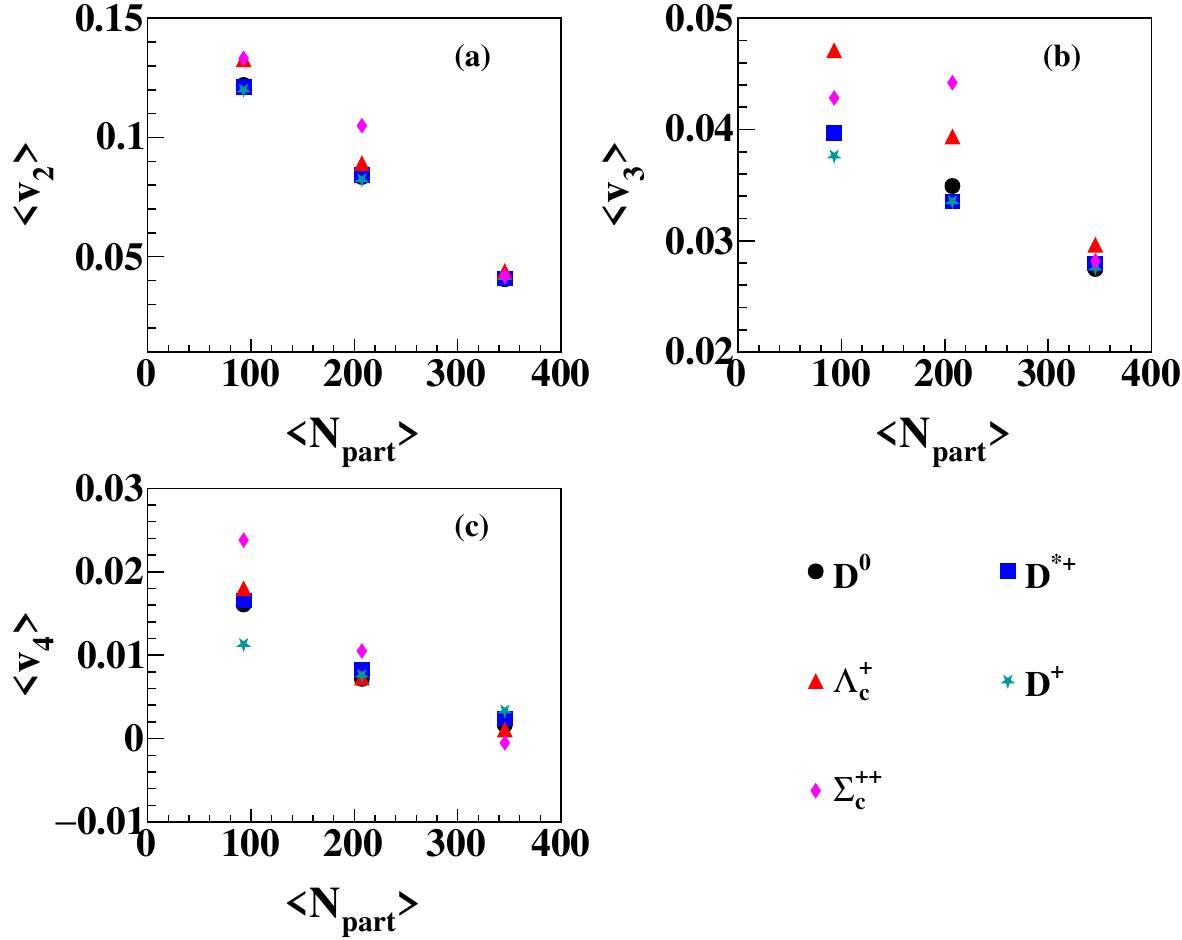}

\caption{The average anisotropic flow coefficients (a) $\langle v_{2}\rangle$, (b) $\langle v_{3}\rangle$, and (c) $\langle v_{4}\rangle$ as a function of $\langle N_{\rm part}\rangle$ for $D^{0}$, $D^{*+}$, $D^{+}$, $\Lambda_{c}^{+}$, and $\Sigma_{c}^{++}$ in Pb+Pb collisions at $\sqrt{s_{NN}}=5.02$ TeV.}
\label{fig:avg_p_5p02}
\end{figure}

Figures \ref{fig:avg_p_2p76} and \ref{fig:avg_p_5p02} present the average anisotropic flow coefficients (integrated over $p_{T}$ range) of open-charm hadrons ($D^{0}$, $D^{+}$, $D^{*+}$, $\Lambda_{c}^{+}$, and $\Sigma_{c}^{++}$) as a function of the average number of participants ($\langle N_{\rm part}\rangle$) in Pb+Pb collisions at $\sqrt{s_{NN}}=$ 2.76 TeV and 5.02 TeV. The average elliptic and quadrangular flow coefficients ($\langle v_{2}\rangle$ and $\langle v_{4}\rangle$) decrease with increasing $\langle N_{\rm part}\rangle$ at both collision energies, reflecting the larger initial spatial anisotropy of more peripheral collisions \cite{Hong:2025dfj}. A clear separation between open charm baryons and open charm mesons is observed in $\langle v_{2}\rangle$, indicating a baryon-meson grouping pattern at both collision energies. A similar grouping is observed for $\langle v_{3}\rangle$ over the full $\langle N_{\rm part}\rangle$ range at $\sqrt{s_{NN}}=$ 5.02 TeV, whereas at $\sqrt{s_{NN}}=$ 2.76 TeV the grouping is mainly visible in the central and mid-central collision classes.

\subsubsection{Number of constituent quark scaling in open-charm hadrons}

\begin{figure}[htbp]
\centering

\includegraphics[width=\textwidth]{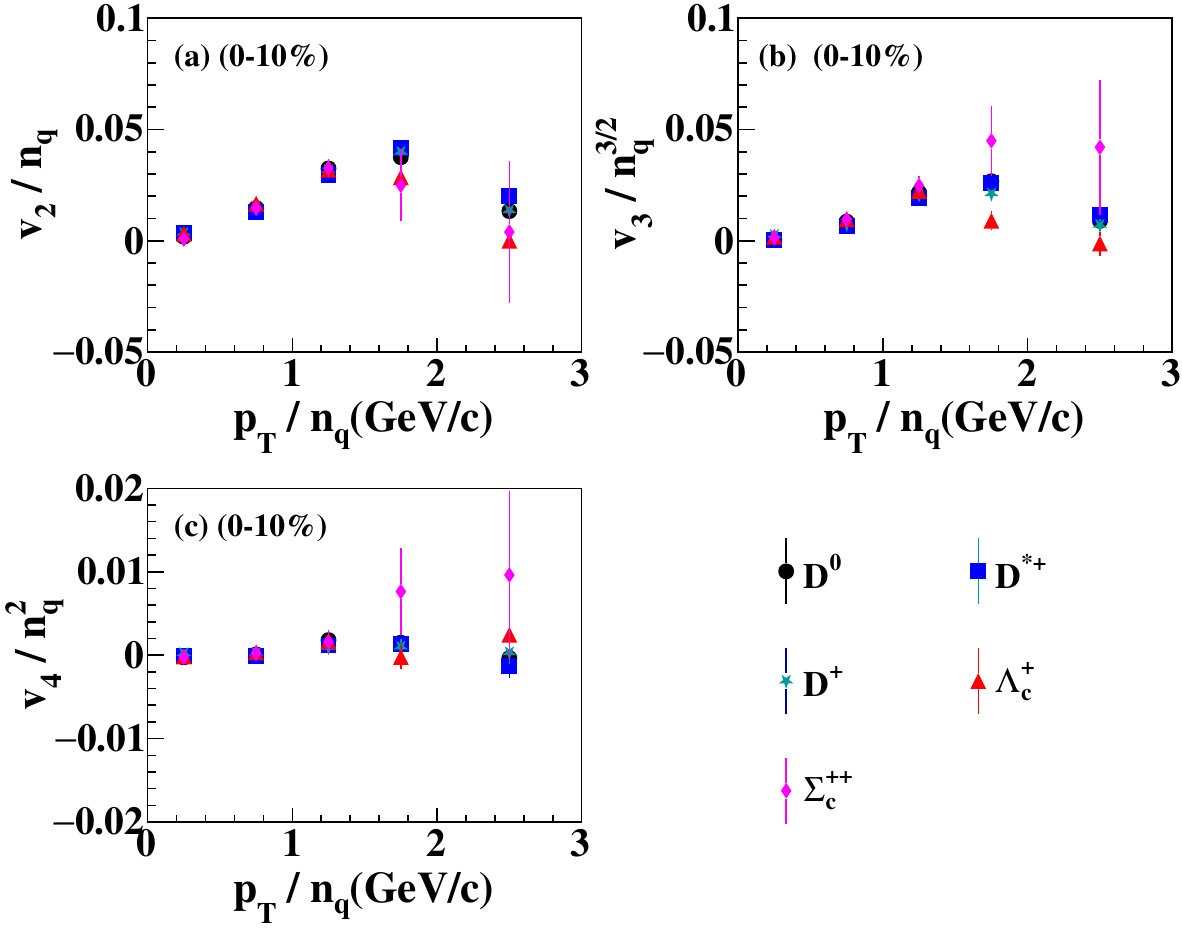}

\caption{The NCQ-scaled anisotropic flow coefficients (a) $v_{2}/n_q$, (b) $v_{3}/n_q^{3/2}$, and (c) $v_{4}/n_q^{2}$ as a function of $p_{T}/n_q$ for $D^{0}$, $D^{*+}$, $D^{+}$, $\Lambda_{c}^{+}$, and $\Sigma_{c}^{++}$ in Pb+Pb collisions at $\sqrt{s_{NN}}=2.76$ TeV for the 0--10 \% centrality class.}
\label{fig:NCQ_p_2p76}
\end{figure}

\begin{figure}[htbp]
\centering

\includegraphics[width=\textwidth]{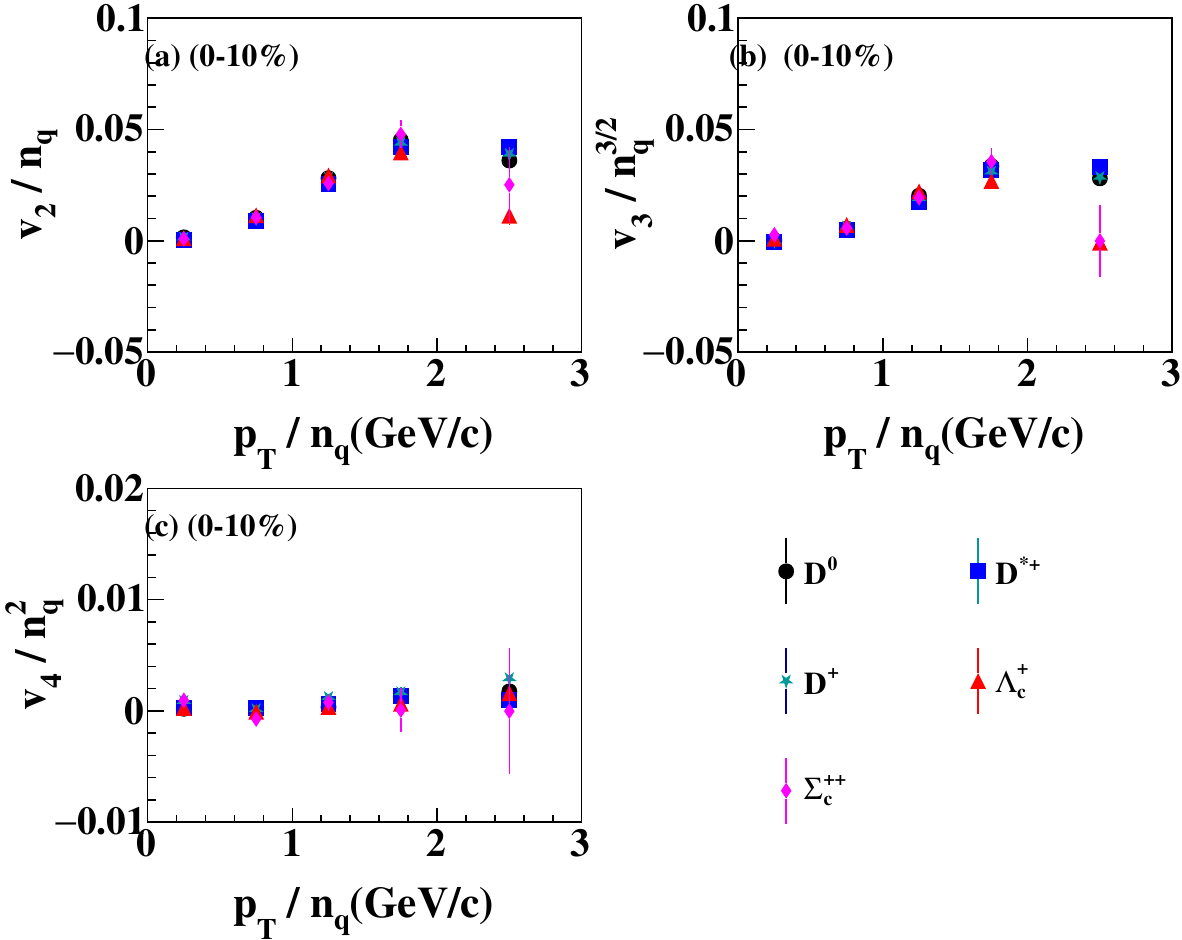}

\caption{The NCQ-scaled anisotropic flow coefficients (a) $v_{2}/n_q$, (b) $v_{3}/n_q^{3/2}$, and (c) $v_{4}/n_q^{2}$ as a function of $p_{T}/n_q$ for $D^{0}$, $D^{*+}$, $D^{+}$, $\Lambda_{c}^{+}$, and $\Sigma_{c}^{++}$ in Pb+Pb collisions at $\sqrt{s_{NN}}=5.02$ TeV for the 0--10 \% centrality class.}
\label{fig:NCQ_p_5p02}
\end{figure}

Figures \ref{fig:NCQ_p_2p76} and \ref{fig:NCQ_p_5p02} present the number-of-constituent-quark (NCQ) scaling of the anisotropic flow coefficients in the most central Pb+Pb collisions at $\sqrt{s_{NN}}=$ 2.76 TeV and 5.02 TeV. In some theoretical approaches, the scaling factor for the $n^{\rm th}$-order flow harmonic is taken as $n_q^{\,n/2}$, where $n_q$ denotes the number of constituent quarks in the hadron \cite{Lacey:2011av, STAR:2022ncy}. The scaled flow coefficients, $v_{2}/n_q$, $v_{3}/n_q^{3/2}$, and $v_{4}/n_q^{2}$, for all open-charm hadrons are found to lie on a common curve up to $p_T \approx 1.5$ GeV/c at both collision energies. Such behavior is consistent with collective dynamics at the partonic level \cite{Jia:2006vj} and reflects a common medium response for different open charm-hadron species. The scaling gradually breaks down above $p_T \approx 1.5$ GeV/c, where non-collective production mechanisms and fragmentation processes may become increasingly important.

\section{Summary and future outlook}
\label{sec:summ}

In this work, the production and collective dynamics of open charm hadrons ($D^{0}$, $D^{+}$, $D^{*+}$, $\Lambda_{c}^{+}$, and $\Sigma_{c}^{++}$) have been investigated in Pb+Pb collisions at $\sqrt{s_{NN}}=$ 2.76 TeV and 5.02 TeV using the HYDJET++ model. The validation of the model results has been presented through the $p_{T}$-differential yields, nuclear modification factors, particle-yield ratios, and anisotropic flow coefficients over a broad range of collision centralities. The results have been compared with available measurements from the ALICE and CMS collaborations. 

The HYDJET++ model provides a reasonable description of the measured $p_{T}$-differential yields of open-charm mesons in the low-$p_{T}$ region, where the effects of collective expansion and soft-component charm production are expected to be most significant. Fluctuations observed at intermediate transverse momentum, particularly at $\sqrt{s_{NN}}=5.02$ TeV, may indicate the importance of additional hadronization mechanisms, such as charm-quark coalescence, which are not explicitly incorporated in the present implementation of the model. At higher transverse momentum, the model tends to overestimate the measured yields, suggesting that further refinement of the treatment of heavy-quark energy loss may be required. 

The model reproduces several important features of the measured nuclear modification factors and anisotropic flow coefficients. In particular, the suppression of open charm-hadron production at high transverse momentum and the enhancement at low and intermediate transverse momentum are qualitatively described. The agreement with the measured $R_{AA}$ at low $p_{T}$ and the overall reproduction of the observed flow patterns indicate that the model captures the important effects of charm-quark interactions with the QGP medium. The remaining discrepancies at intermediate and high transverse momentum point to possible limitations in the current implementation of radiative energy loss and hadronization dynamics. The particle-yield ratios $D^{+}/D^{0}$ and $D^{*+}/D^{0}$ are reproduced reasonably well, whereas the underestimation of the measured $\Lambda_{c}/D^{0}$ ratio may indicate the importance of charm-quark coalescence in open charm-baryon production.

A comparison with several theoretical approaches shows that, although no single model provides a complete description of all heavy-flavor observables over the full transverse-momentum range, the HYDJET++ framework reproduces the main trends of the measured $R_{AA}$ and $v_{2}$ with a level of agreement comparable to that achieved by several heavy-flavor transport and energy-loss models. This comparison shows that the combination of statistical hadronization, collective expansion, and medium-induced energy loss incorporated in HYDJET++ captures several essential features of open charm-hadron production in heavy-ion collisions.

In addition to the comparison with existing measurements, the HYDJET++ model has been used to provide predictions for open charm-baryon production and higher-order anisotropic flow coefficients. The predicted production of $\Lambda_{c}^{+}$ and $\Sigma_{c}^{++}$ baryons exhibits a transition from a soft-component-dominated regime to a hard-scattering-dominated regime with increasing transverse momentum and exhibits a centrality dependence similar to that experimentally observed for other open-charm mesons. The predicted $v_{2}$, $v_{3}$, and $v_{4}$ coefficients exhibit characteristic transverse-momentum and centrality dependence similar to experimental observations for other open-charm mesons. The model also predicts mass-ordering patterns in the anisotropic flow coefficients, baryon-meson grouping in the average flow observables, and approximate number-of-constituent-quark scaling at low transverse momentum. These features are consistent with the presence of collective dynamics at the partonic level and provide additional observables that can be tested in future experimental measurements.

Future developments of the model may include an improved treatment of charm-quark energy loss, the implementation of charm-quark coalescence mechanisms, and a more detailed description of the medium evolution. Such developments could help to reduce the remaining discrepancies with experimental data and improve the predictive power of the model for heavy-flavor observables. The framework can also be extended to investigate charm-strange hadron production, charmonium observables, and higher-order flow harmonics over a wide range of collision energies from RHIC to the LHC. These studies could provide further insight into heavy-quark transport in the QGP medium, the associated collisional and radiative energy-loss mechanisms, and the subsequent hadronization of charm quarks into heavy hadrons, thereby improving our understanding of the properties of the quark-gluon plasma.


\acknowledgments

AK sincerely acknowledges financial support from the Institution of Eminence
(IoE), BHU grant - 6031. SS and RG acknowledge the financial support from UGC under the research fellowship scheme at central universities.



\begin{thebibliography}{99}

\bibitem{Karsch:2006xs}
F.~Karsch,
Lattice simulations of the thermodynamics of strongly interacting elementary particles and the exploration of new phases of matter in relativistic heavy ion collisions,
J. Phys. Conf. Ser. \textbf{46} (2006), 122-131
doi:10.1088/1742-6596/46/1/017

\bibitem{Busza:2018rrf}
W.~Busza, K.~Rajagopal and W.~van der Schee,
Heavy Ion Collisions: The Big Picture, and the Big Questions,
Ann. Rev. Nucl. Part. Sci. \textbf{68} (2018), 339-376
doi:10.1146/annurev-nucl-101917-020852

\bibitem{BRAHMS:2004adc}
I.~Arsene \textit{et al.} [BRAHMS],
Quark gluon plasma and color glass condensate at RHIC? The Perspective from the BRAHMS experiment,
Nucl. Phys. A \textbf{757} (2005), 1-27
doi:10.1016/j.nuclphysa.2005.02.130

\bibitem{Muller:2012zq}
B.~Muller, J.~Schukraft and B.~Wyslouch,
First Results from Pb+Pb collisions at the LHC,
Ann. Rev. Nucl. Part. Sci. \textbf{62} (2012), 361-386
doi:10.1146/annurev-nucl-102711-094910

\bibitem{Sharma:2021vvu}
R.~Sharma,
Eur. Phys. J. ST \textbf{230} (2021) no.3, 697-718
doi:10.1140/epjs/s11734-021-00025-z

\bibitem{Lin:1994xma}
Z.~W.~Lin and M.~Gyulassy,
Open charm as a probe of preequilibrium dynamics in nuclear collisions,
Phys. Rev. C \textbf{51} (1995), 2177-2187
[erratum: Phys. Rev. C \textbf{52} (1995), 440]
doi:10.1103/PhysRevC.52.440

\bibitem{Zhu:2006er}
X.~Zhu, M.~Bleicher, S.~L.~Huang, K.~Schweda, H.~Stoecker, N.~Xu and P.~Zhuang,
D anti-D correlations as a sensitive probe for thermalization in high-energy nuclear collisions,
Phys. Lett. B \textbf{647} (2007), 366-370
doi:10.1016/j.physletb.2007.01.072

\bibitem{ALICE:2015vxz}
J.~Adam \textit{et al.} [ALICE],
Transverse momentum dependence of D-meson production in Pb-Pb collisions at $ \sqrt{{\mathrm{s}}_{\mathrm{NN}}}=$ 2.76  TeV,
JHEP \textbf{03} (2016), 081
doi:10.1007/JHEP03(2016)081

\bibitem{Liu:2012ax}
F.~M.~Liu and S.~X.~Liu,
Quark-gluon plasma formation time and direct photons from heavy ion collisions,
Phys. Rev. C \textbf{89} (2014) no.3, 034906
doi:10.1103/PhysRevC.89.034906

\bibitem{Braaten:1991we}
E.~Braaten and M.~H.~Thoma,
Energy loss of a heavy quark in the quark - gluon plasma,
Phys. Rev. D \textbf{44} (1991) no.9, R2625
doi:10.1103/PhysRevD.44.R2625

\bibitem{Saraswat:2015ena}
K.~Saraswat, P.~Shukla and V.~Singh,
``Constraining heavy quark energy loss using $B$ and $D$ meson measurements in heavy ion collision at RHIC and LHC energies,''
Nucl. Phys. A \textbf{943} (2015), 83-100
doi:10.1016/j.nuclphysa.2015.08.005

\bibitem{Baier:1996sk}
R.~Baier, Y.~L.~Dokshitzer, A.~H.~Mueller, S.~Peigne and D.~Schiff,
Radiative energy loss and $p_{T}$ broadening of high-energy partons in nuclei,
Nucl. Phys. B \textbf{484} (1997), 265-282
doi:10.1016/S0550-3213(96)00581-0

\bibitem{Gyulassy:1990ye}
M.~Gyulassy and M.~Plumer,
Jet Quenching in Dense Matter,
Phys. Lett. B \textbf{243} (1990), 432-438
doi:10.1016/0370-2693(90)91409-5

\bibitem{Beraudo:2014boa}
A.~Beraudo \textit{et al.}
Heavy flavors in heavy-ion collisions: quenching, flow and correlations,
Eur. Phys. J. C \textbf{75} (2015) no.3, 121
doi:10.1140/epjc/s10052-015-3336-6

\bibitem{Ollitrault:1992bk}
J.~Y.~Ollitrault,
Anisotropy as a signature of transverse collective flow,
Phys. Rev. D \textbf{46} (1992), 229-245
doi:10.1103/PhysRevD.46.229

\bibitem{Qin:2010pf}
G.~Y.~Qin, H.~Petersen, S.~A.~Bass and B.~Muller,
Translation of collision geometry fluctuations into momentum anisotropies in relativistic heavy-ion collisions,
Phys. Rev. C \textbf{82} (2010), 064903
doi:10.1103/PhysRevC.82.064903

\bibitem{Voloshin:2008dg}
S.~A.~Voloshin, A.~M.~Poskanzer and R.~Snellings,
Collective phenomena in non-central nuclear collisions,
Landolt-Bornstein \textbf{23} (2010), 293-333
doi:10.1007/978-3-642-01539-7{\_}10

\bibitem{Voloshin:1994mz}
S.~Voloshin and Y.~Zhang,
Flow study in relativistic nuclear collisions by Fourier expansion of Azimuthal particle distributions,
Z. Phys. C \textbf{70} (1996), 665-672
doi:10.1007/s002880050141

\bibitem{ALICE:2018rtz}
S.~Acharya \textit{et al.} [ALICE],
``Energy dependence and fluctuations of anisotropic flow in Pb-Pb collisions at $ \sqrt{s_{\mathrm{NN}}}=5.02 $ and 2.76 TeV,''
JHEP \textbf{07} (2018), 103
doi:10.1007/JHEP07(2018)103

\bibitem{Kolb:2003zi}
P.~F.~Kolb,
v(4): A Small, but sensitive observable for heavy-ion collisions,
Phys. Rev. C \textbf{68} (2003), 031902
doi:10.1103/PhysRevC.68.031902

\bibitem{ALICE:2012ab}
B.~Abelev \textit{et al.} [ALICE],
Suppression of high transverse momentum D mesons in central Pb-Pb collisions at $\sqrt{s_{NN}}=2.76$ TeV,
JHEP \textbf{09} (2012), 112
doi:10.1007/JHEP09(2012)112

\bibitem{ALICE:2018lyv}
S.~Acharya \textit{et al.} [ALICE],
Measurement of D$^{0}$, D$^{+}$, D$^{*+}$ and D$_{s}^{+}$ production in Pb-Pb collisions at $ \sqrt{{\mathrm{s}}_{\mathrm{NN}}}=5.02 $ TeV,
JHEP \textbf{10} (2018), 174
doi:10.1007/JHEP10(2018)174


\bibitem{ALICE:2021rxa}
S.~Acharya \textit{et al.} [ALICE],
Prompt D$^{0}$, D$^{+}$, and D$^{*+}$ production in Pb{\textendash}Pb collisions at $ \sqrt{s_{\mathrm{NN}}} $ = 5.02 TeV,
JHEP \textbf{01} (2022), 174
doi:10.1007/JHEP01(2022)174

\bibitem{ALICE:2018hbc}
S.~Acharya \textit{et al.} [ALICE],
$\Lambda_\mathrm{c}^+$ production in Pb-Pb collisions at $\sqrt{s_{\rm NN}} = 5.02$ TeV,
Phys. Lett. B \textbf{793} (2019), 212-223
doi:10.1016/j.physletb.2019.04.046

\bibitem{ALICE:2021bib}
S.~Acharya \textit{et al.} [ALICE],
Constraining hadronization mechanisms with {\ensuremath{\Lambda}}c+/D0 production ratios in Pb{\textendash}Pb collisions at sNN=5.02 TeV,
Phys. Lett. B \textbf{839} (2023), 137796
doi:10.1016/j.physletb.2023.137796

\bibitem{CMS:2023frs}
A.~Tumasyan \textit{et al.} [CMS],
Study of charm hadronization with prompt $ {\Lambda}_{\textrm{c}}^{+} $ baryons in proton-proton and lead-lead collisions at $ \sqrt{s_{\textrm{NN}}} $ = 5.02 TeV,
JHEP \textbf{01} (2024), 128
doi:10.1007/JHEP01(2024)128



\bibitem{ALICE:2013olq}
B.~Abelev \textit{et al.} [ALICE],
D meson elliptic flow in non-central Pb-Pb collisions at $\sqrt{s_{\rm NN}}$ = 2.76 TeV,
Phys. Rev. Lett. \textbf{111} (2013), 102301
doi:10.1103/PhysRevLett.111.102301

\bibitem{ALICE:2014qvj}
B.~B.~Abelev \textit{et al.} [ALICE],
Azimuthal anisotropy of D meson production in Pb-Pb collisions at $\sqrt{s_{\rm NN}} = 2.76$ TeV,
Phys. Rev. C \textbf{90} (2014) no.3, 034904
doi:10.1103/PhysRevC.90.034904

\bibitem{ALICE:2017pbx}
S.~Acharya \textit{et al.} [ALICE],
$D$-meson azimuthal anisotropy in midcentral Pb-Pb collisions at $\mathbf{\sqrt{s_{\rm NN}}=5.02}$ TeV,
Phys. Rev. Lett. \textbf{120} (2018) no.10, 102301
doi:10.1103/PhysRevLett.120.102301

\bibitem{CMS:2020bnz}
A.~M.~Sirunyan \textit{et al.} [CMS],
Measurement of prompt ${\mathrm{D^0}}$ and ${\mathrm{\overline{D}}{}^0}$ meson azimuthal anisotropy and search for strong electric fields in PbPb collisions at $\sqrt{s_\mathrm{NN}} =$  5.02 TeV,
Phys. Lett. B \textbf{816} (2021), 136253
doi:10.1016/j.physletb.2021.136253

\bibitem{Djordjevic:2014tka}
M.~Djordjevic, M.~Djordjevic and B.~Blagojevic,
RHIC and LHC jet suppression in non-central collisions,
Phys. Lett. B \textbf{737} (2014), 298-302
doi:10.1016/j.physletb.2014.08.063

\bibitem{Wicks:2005gt}
S.~Wicks, W.~Horowitz, M.~Djordjevic and M.~Gyulassy,
Elastic, inelastic, and path length fluctuations in jet tomography,
Nucl. Phys. A \textbf{784} (2007), 426-442
doi:10.1016/j.nuclphysa.2006.12.048

\bibitem{Horowitz:2011gd}
W.~A.~Horowitz and M.~Gyulassy,
The Surprising Transparency of the sQGP at LHC,
Nucl. Phys. A \textbf{872} (2011), 265-285
doi:10.1016/j.nuclphysa.2011.09.018

\bibitem{Horowitz:2011wm}
W.~A.~Horowitz,
Testing pQCD and AdS/CFT Energy Loss at RHIC and LHC,
AIP Conf. Proc. \textbf{1441} (2012) no.1, 889-891
doi:10.1063/1.3700710

\bibitem{Sharma:2009hn}
R.~Sharma, I.~Vitev and B.~W.~Zhang,
Light-cone wave function approach to open heavy flavor dynamics in QCD matter,
Phys. Rev. C \textbf{80} (2009), 054902
doi:10.1103/PhysRevC.80.054902

\bibitem{Xu:2014tda}
J.~Xu, J.~Liao and M.~Gyulassy,
Consistency of Perfect Fluidity and Jet Quenching in semi-Quark-Gluon Monopole Plasmas,
Chin. Phys. Lett. \textbf{32} (2015) no.9, 092501
doi:10.1088/0256-307X/32/9/092501

\bibitem{Xu:2015bbz}
J.~Xu, J.~Liao and M.~Gyulassy,
Bridging Soft-Hard Transport Properties of Quark-Gluon Plasmas with CUJET3.0,
JHEP \textbf{02} (2016), 169
doi:10.1007/JHEP02(2016)169

\bibitem{He:2014cla}
M.~He, R.~J.~Fries and R.~Rapp,
Heavy Flavor at the Large Hadron Collider in a Strong Coupling Approach,
Phys. Lett. B \textbf{735} (2014), 445-450
doi:10.1016/j.physletb.2014.05.050

\bibitem{Nahrgang:2013xaa}
M.~Nahrgang, J.~Aichelin, P.~B.~Gossiaux and K.~Werner,
Influence of hadronic bound states above $T_c$ on heavy-quark observables in Pb+Pb collisions at the CERN Large Hadron Collider,
Phys. Rev. C \textbf{89} (2014) no.1, 014905
doi:10.1103/PhysRevC.89.014905

\bibitem{Alberico:2011zy}
W.~M.~Alberico \textit{et al.}
Heavy-flavour spectra in high-energy nucleus-nucleus collisions,
Eur. Phys. J. C \textbf{71} (2011), 1666
doi:10.1140/epjc/s10052-011-1666-6

\bibitem{Uphoff:2011ad}
J.~Uphoff, O.~Fochler, Z.~Xu and C.~Greiner,
Elliptic Flow and Energy Loss of Heavy Quarks in Ultra-Relativistic heavy Ion Collisions,
Phys. Rev. C \textbf{84} (2011), 024908
doi:10.1103/PhysRevC.84.024908

\bibitem{Fochler:2011en}
O.~Fochler, J.~Uphoff, Z.~Xu and C.~Greiner,
Jet quenching and elliptic flow at RHIC and LHC within a pQCD-based partonic transport model,
J. Phys. G \textbf{38} (2011), 124152
doi:10.1088/0954-3899/38/12/124152

\bibitem{Uphoff:2012gb}
J.~Uphoff, O.~Fochler, Z.~Xu and C.~Greiner,
Open Heavy Flavor in Pb+Pb Collisions at $\sqrt{s}=2.76$ TeV within a Transport Model,
Phys. Lett. B \textbf{717} (2012), 430-435
doi:10.1016/j.physletb.2012.09.069

\bibitem{Song:2015ykw}
T.~Song \textit{et al.}
Charm production in Pb+Pb collisions at energies available at the CERN Large Hadron Collider,
Phys. Rev. C \textbf{93} (2016) no.3, 034906
doi:10.1103/PhysRevC.93.034906

\bibitem{Lang:2012nqy}
T.~Lang \textit{et al.}
Heavy quark transport in heavy ion collisions at energies available at the BNL Relativistic Heavy Ion Collider and at the CERN Large Hadron Collider within the UrQMD hybrid model,
Phys. Rev. C \textbf{93} (2016) no.1, 014901
doi:10.1103/PhysRevC.93.014901

\bibitem{Lang:2012vv}
T.~Lang \textit{et al.}
Heavy quark transport at RHIC and LHC,
J. Phys. Conf. Ser. \textbf{426} (2013), 012032
doi:10.1088/1742-6596/426/1/012032

\bibitem{Ke:2018jem}
W.~Ke, Y.~Xu and S.~A.~Bass,
Modified Boltzmann approach for modeling the splitting vertices induced by the hot QCD medium in the deep Landau-Pomeranchuk-Migdal region,
Phys. Rev. C \textbf{100} (2019) no.6, 064911
doi:10.1103/PhysRevC.100.064911

\bibitem{Cao:2013ita}
S.~Cao, G.~Y.~Qin and S.~A.~Bass,
Heavy-quark dynamics and hadronization in ultrarelativistic heavy-ion collisions: Collisional versus radiative energy loss,
Phys. Rev. C \textbf{88} (2013), 044907
doi:10.1103/PhysRevC.88.044907

\bibitem{Lokhtin:2008xi}
I.~P.~Lokhtin \textit{et al.}
Heavy ion event generator HYDJET++ (HYDrodynamics plus JETs),
Comput. Phys. Commun. \textbf{180} (2009), 779-799
doi:10.1016/j.cpc.2008.11.015

\bibitem{Devi:2023wih}
G.~Devi, A.~Singh, S.~Pandey and B.~K.~Singh,
Higher flow harmonics of strange hadrons in Au+Au collisions at $\sqrt {s_{{{\text{NN}}}} }$ = 200 GeV and Pb+Pb collisions at $\sqrt {s_{{{\text{NN}}}} }$ = 2.76 TeV with HYDJET++ model,
Eur. Phys. J. Plus \textbf{138} (2023) no.10, 921
doi:10.1140/epjp/s13360-023-04544-7

\bibitem{Devi:2024uis}
G.~Devi, A.~Singh and B.~K.~Singh,
p $_{T}$-spectra, nuclear modification factors (R $_{AA}$, and R $_{CP}$) of (multi-) strange hadrons in Au+Au collisions at $\sqrt s_{NN}$= 200 GeV with HYDJET++,
J. Phys. G \textbf{51} (2024) no.9, 095203
doi:10.1088/1361-6471/ad63c0

\bibitem{Saxena:2025sys}
S.~Saxena, R.~Gupta, G.~Devi and A.~Kumar,
Heavy hadron production in Au+Au collisions at a center-of-mass energy of $\sqrt {s_{{{\text{NN}}}} }$ = 200 GeV,
Phys. Rev. C \textbf{113} (2026) no.1, 014905
doi:10.1103/fj5b-fgv9

\bibitem{Saxena:2026fkz}
S.~Saxena, G.~Devi, R.~Gupta and A.~Kumar,
Anisotropic flow of heavy hadrons in Au + Au collisions at $\sqrt{s_{NN}} =$ 200 GeV using HYDJET++ framework,
Eur. Phys. J. Plus \textbf{141} (2026) no.5, 599
doi:10.1140/epjp/s13360-026-07813-3

\bibitem{Lokhtin:2016xnl}
I.~P.~Lokhtin \textit{et al.}
Charmed meson and charmonium production in PbPb collisions at the LHC,
J. Phys. G \textbf{43} (2016) no.12, 125104
doi:10.1088/0954-3899/43/12/125104

\bibitem{Lokhtin:2017rvj}
I.~P.~Lokhtin \textit{et al.}
On the possibility of thermalization of heavy mesons in ultrarelativistic nuclear collisions,''
J. Exp. Theor. Phys. \textbf{124} (2017) no.2, 244-250
doi:10.1134/S1063776117010149

\bibitem{Amelin:2006qe}
N.~S.~Amelin \textit{et al.}
A Fast hadron freeze-out generator,
Phys. Rev. C \textbf{74} (2006), 064901
doi:10.1103/PhysRevC.74.064901

\bibitem{Amelin:2007ic}
N.~S.~Amelin \textit{et al.}
Fast hadron freeze-out generator. Part II. Noncentral collisions,
Phys. Rev. C \textbf{77} (2008), 014903
doi:10.1103/PhysRevC.77.014903

\bibitem{Akkelin:2005ms}
S.~V.~Akkelin and Y.~M.~Sinyukov,
HBT search for new states of matter in A+A collisions,
Phys. Rev. C \textbf{73} (2006), 034908
doi:10.1103/PhysRevC.73.034908

\bibitem{Torrieri:2004zz}
G.~Torrieri \textit{et al.},
SHARE: Statistical hadronization with resonances,
Comput. Phys. Commun. \textbf{167} (2005), 229-251
doi:10.1016/j.cpc.2005.01.004

\bibitem{Andronic:2003zv}
A.~Andronic \textit{et al.},
Statistical hadronization of charm in heavy ion collisions at SPS, RHIC, and LHC,
Phys. Lett. B \textbf{571} (2003), 36-44
doi:10.1016/j.physletb.2003.07.066

\bibitem{Andronic:2006ky}
A.~Andronic \textit{et al.},
Statistical hadronization of heavy quarks in ultra-relativistic nucleus-nucleus collisions,
Nucl. Phys. A \textbf{789} (2007), 334-356
doi:10.1016/j.nuclphysa.2007.02.013

\bibitem{Lokhtin:2005px}
I.~P.~Lokhtin and A.~M.~Snigirev,
A Model of jet quenching in ultrarelativistic heavy ion collisions and high-p(T) hadron spectra at RHIC,
Eur. Phys. J. C \textbf{45} (2006), 211-217
doi:10.1140/epjc/s2005-02426-3

\bibitem{Sjostrand:2006za}
T.~Sjostrand, S.~Mrenna and P.~Z.~Skands,
PYTHIA 6.4 Physics and Manual,
JHEP \textbf{05} (2006), 026
doi:10.1088/1126-6708/2006/05/026

\bibitem{Loizides:2017ack}
C.~Loizides, J.~Kamin and D.~d'Enterria,
Improved Monte Carlo Glauber predictions at present and future nuclear colliders,
Phys. Rev. C \textbf{97} (2018) no.5, 054910; \textbf{99} (2019) no.1, 019901,
doi:10.1103/PhysRevC.97.054910

\bibitem{Lokhtin:2014vda}
I.~P.~Lokhtin, A.~A.~Alkin and A.~M.~Snigirev,
On jet structure in heavy ion collisions,
Eur. Phys. J. C \textbf{75} (2015) no.9, 452
doi:10.1140/epjc/s10052-015-3594-3

\bibitem{Braaten:1991jj}
E.~Braaten and M.~H.~Thoma,
Energy loss of a heavy fermion in a hot plasma,
Phys. Rev. D \textbf{44} (1991), 1298-1310
doi:10.1103/PhysRevD.44.1298

\bibitem{Baier:1999ds}
R.~Baier, Y.~L.~Dokshitzer, A.~H.~Mueller and D.~Schiff,
Angular dependence of the radiative gluon spectrum and the energy loss of hard jets in QCD media,
Phys. Rev. C \textbf{60} (1999), 064902
doi:10.1103/PhysRevC.60.064902


\bibitem{Baier:2001qw}
R.~Baier, Y.~L.~Dokshitzer, A.~H.~Mueller and D.~Schiff,
On the angular dependence of the radiative gluon spectrum,
Phys. Rev. C \textbf{64} (2001), 057902
doi:10.1103/PhysRevC.64.057902

\bibitem{Gribov:1968jf}
V.~N.~Gribov,
Glauber Corrections and the Interaction between High-energy Hadrons and Nuclei,
Sov. Phys. JETP \textbf{29} (1969), 483-487

\bibitem{Andersson:1997xwk}
B.~Andersson,
The Lund Model,
Camb. Monogr. Part. Phys. Nucl. Phys. Cosmol. \textbf{7} (1997), 1-471
Cambridge University Press, 1998,

\bibitem{Wiedemann:1997cr}
U.~A.~Wiedemann,
Two particle interferometry for noncentral heavy ion collisions,
Phys. Rev. C \textbf{57} (1998), 266-279
doi:10.1103/PhysRevC.57.266

\bibitem{Bravina:2013xla}
L.~V.~Bravina \textit{et al.},
Higher harmonics of azimuthal anisotropy in relativistic heavy ion collisions in HYDJET++ model,
Eur. Phys. J. C \textbf{74} (2014) no.3, 2807
doi:10.1140/epjc/s10052-014-2807-5


\bibitem{Bugaev:2001sj}
K.~A.~Bugaev, M.~Gazdzicki and M.~I.~Gorenstein,
Transverse momentum spectra of J /$\psi$ and $\psi^{'}$ mesons from quark gluon plasma hadronization in nuclear collisions,
Phys. Lett. B \textbf{523} (2001), 255-259
doi:10.1016/S0370-2693(01)01341-7


\bibitem{Bierlich:2022pfr}
C.~Bierlich \textit{et al.}
A comprehensive guide to the physics and usage of PYTHIA 8.3,
SciPost Phys. Codeb. \textbf{2022} (2022), 8
doi:10.21468/SciPostPhysCodeb.8

\bibitem{Skands:2014pea}
P.~Skands, S.~Carrazza and J.~Rojo,
Tuning PYTHIA 8.1: the Monash 2013 Tune,
Eur. Phys. J. C \textbf{74} (2014) no.8, 3024
doi:10.1140/epjc/s10052-014-3024-y

\bibitem{Christiansen:2015yqa}
J.~R.~Christiansen and P.~Z.~Skands,
String Formation Beyond Leading Colour,
JHEP \textbf{08} (2015), 003
doi:10.1007/JHEP08(2015)003

\bibitem{ALICE:2012inj}
B.~Abelev \textit{et al.} [ALICE],
Measurement of charm production at central rapidity in proton-proton collisions at $\sqrt{s}=2.76$ TeV,
JHEP \textbf{07} (2012), 191
doi:10.1007/JHEP07(2012)191

\bibitem{ALICE:2019nxm}
S.~Acharya \textit{et al.} [ALICE],
Measurement of ${{\mathrm{D}}^0}$ , ${{\mathrm{D}}^+}$ , ${{\mathrm{D}}^{*+}}$ and ${{\mathrm{D}}^+_{\mathrm{s}}}$ production in pp collisions at ${\sqrt{{\textit{s}}}~=~5.02~{\text {TeV}}}$ with ALICE,''
Eur. Phys. J. C \textbf{79} (2019) no.5, 388
doi:10.1140/epjc/s10052-019-6873-6

\bibitem{Li:2020umn}
S.~Li, W.~Xiong and R.~Wan,
Eur. Phys. J. C \textbf{80} (2020) no.12, 1113
doi:10.1140/epjc/s10052-020-08708-y

\bibitem{Hong:2025dfj}
J.~Hong,
Heavy-quark suppression and anisotropic flow at intermediate momentum,
Phys. Rev. C \textbf{111} (2025) no.4, 044910
doi:10.1103/PhysRevC.111.044910

\bibitem{Lacey:2011av}
R.~Lacey [PHENIX],
PHENIX Measurements of Higher-order Flow Harmonics in Au+Au collisions at $\sqrt{s_{NN}}$ = 200 GeV,
J. Phys. G \textbf{38} (2011), 124048
doi:10.1088/0954-3899/38/12/124048

\bibitem{STAR:2022ncy}
M.~Abdallah \textit{et al.} [STAR],
Centrality and transverse momentum dependence of higher-order flow harmonics of identified hadrons in Au+Au collisions at $\sqrt{s_{NN}}$ = 200 GeV,
Phys. Rev. C \textbf{105} (2022) no.6, 064911
doi:10.1103/PhysRevC.105.064911

\bibitem{Jia:2006vj}
J.~Jia and C.~Zhang,
Quark number scaling of v(2) in transverse kinetic energy and it's implications for coalescence models,
Phys. Rev. C \textbf{75} (2007), 031901
doi:10.1103/PhysRevC.75.031901


\end{thebibliography}
\end{document}